\documentclass[aoas]{imsart}

\RequirePackage{amsthm,amsmath,amsfonts,amssymb}
\RequirePackage[authoryear]{natbib}
\RequirePackage{bibunits}
\RequirePackage[colorlinks,citecolor=blue,urlcolor=blue]{hyperref}
\RequirePackage{graphicx}
\RequirePackage{mathtools}
\mathtoolsset{showonlyrefs}
\RequirePackage[english]{babel}
\RequirePackage[utf8]{inputenc}
\RequirePackage{amstext}
\RequirePackage{latexsym}
\RequirePackage{dsfont}
\RequirePackage{mathrsfs}
\RequirePackage[table]{xcolor}
\RequirePackage{booktabs}
\RequirePackage{wrapfig}
\RequirePackage[ruled,vlined]{algorithm2e}
\SetKwComment{Comment}{\#{} }{}

\makeatletter
\newcommand*{\bibunitsnatbibcite}[2]{%
  \global\@namedef{b@#1\@extra@binfo}{#2}%
}
\AddToHook{begindocument/end}{%
  
}
\makeatother
\startlocaldefs

\newcommand{\E}{{\mathbb E}}

\renewcommand{\P}{{\mathbb P}}

\newcommand{\DD}{{\mathcal{D}}}

\newcommand{\FF}{{\mathcal{F}}}

\renewcommand{\SS}{{\mathcal{S}}}

\newcommand{\bsX}{\boldsymbol X}

\newcommand{\bsZ}{\boldsymbol Z}

\newcommand{\bszero}{\boldsymbol 0}

\newcommand{\ov}\overline

\newtheorem{theorem}{Theorem}[section]

\newtheorem{proposition}[theorem]{Proposition}
\newtheorem{assumption}{Assumption}[section]
\newtheorem{example}{Example}[section]

\definecolor{darkred}{rgb}{0.55, 0, 0}
\definecolor{darkcyan}{rgb}{0.0, 0.55, 0.55}
\definecolor{darkpurple}{rgb}{0.55, 0, 0.55}
\definecolor{darkblue}{rgb}{0, 0, 0.55}
\definecolor{darkgreen}{rgb}{0, 0.55, 0}

\newcommand{\LJ}{\textcolor{darkpurple}}

\endlocaldefs

\begin{document}
\begin{frontmatter}
\title{Comparing effects in additive models with applications to electricity prices}
\runtitle{Comparing effects in additive models}

\begin{aug}
\author[A]{\fnms{Lujia}~\snm{Bai}}
\author[B]{\fnms{Monika}~\snm{Zimmermann}}
\author[C]{\fnms{Antonia}~\snm{Arsova}}
\author[A]{\fnms{Holger}~\snm{Dette}}
\author[B]{\fnms{Florian}~\snm{Ziel}}
\address[A]{Ruhr University Bochum}
\address[B]{University of Duisburg--Essen}
\address[C]{TU Dortmund University}
\end{aug}

\begin{abstract}
Wind and solar power generation tend to reduce electricity prices through the merit-order effect. We investigate whether the price effects of wind and solar generation forecasts coincide in the German day-ahead market after adjusting both forecasts for trend
and seasonality. This question motivates simultaneous inference for the difference $d=f_1-f_2$ between two centered smooth components of an additive regression model. A key distinction from classical two-sample curve comparisons is that the two functions $f_1$ and $f_2$ are estimated jointly from the same responses, and the covariates may exhibit contemporaneous and serial dependence. We propose a wild block multiplier bootstrap
to approximate the distribution of the maximum absolute deviation of the estimated difference $\hat d=\hat f_1-\hat f_2$ from the true function $d$ over an interior interval of the common support. Under suitable regularity conditions allowing for weak serial dependence, we establish the validity of the bootstrap.
The resulting global test of the hypothesis $H_0:d\equiv 0$
is asymptotically exact at level $\alpha$ and consistent against fixed alternatives, and the corresponding simultaneous confidence
band for $d$ has asymptotic coverage $1-\alpha$. We verify the required conditions for kernel smooth backfitting and extend  the procedure to partially linear additive models. Simulation studies investigate finite-sample size and power under independent, covariate-adjusted, and serially dependent designs. In a second  application, we compare the associations of fetal abdominal and
head circumferences with birthweight.
\end{abstract}

\end{frontmatter}
\begin{bibunit}[spr-ims-nameyear]
\section{Introduction}\label{sec:introduction}
\renewcommand{\theequation}{\thesection.\arabic{equation}}
   \setcounter{equation}{0}

Understanding how renewable energy production impacts electricity prices is central to modelling and forecasting in liberalized markets \citep{rinne2024estimating,uniejewski2026role}. The 
supply stack model based on the merit-order principle provides an economic explanation: wind and solar generation supply electricity at low marginal operating costs and can displace more expensive conventional production. This leads to a well-known price reducing effect of wind and solar power generation, the so-called merit-order effect \citep{liebl2013modeling,kolb2020impact,Ghelasi2025}.
Despite their similar marginal cost structures of wind and solar, they differ in their spatio-temporal production profiles, forecast uncertainty and exposure to curtailment \citep{hirth2026wind}. These differences may produce distinct conditional impacts on electricity prices. Determining whether these impacts differ therefore requires more than an examination of the estimated price effect curves.

\begin{figure}[t]
  \centering
  \includegraphics[width=0.49\textwidth]{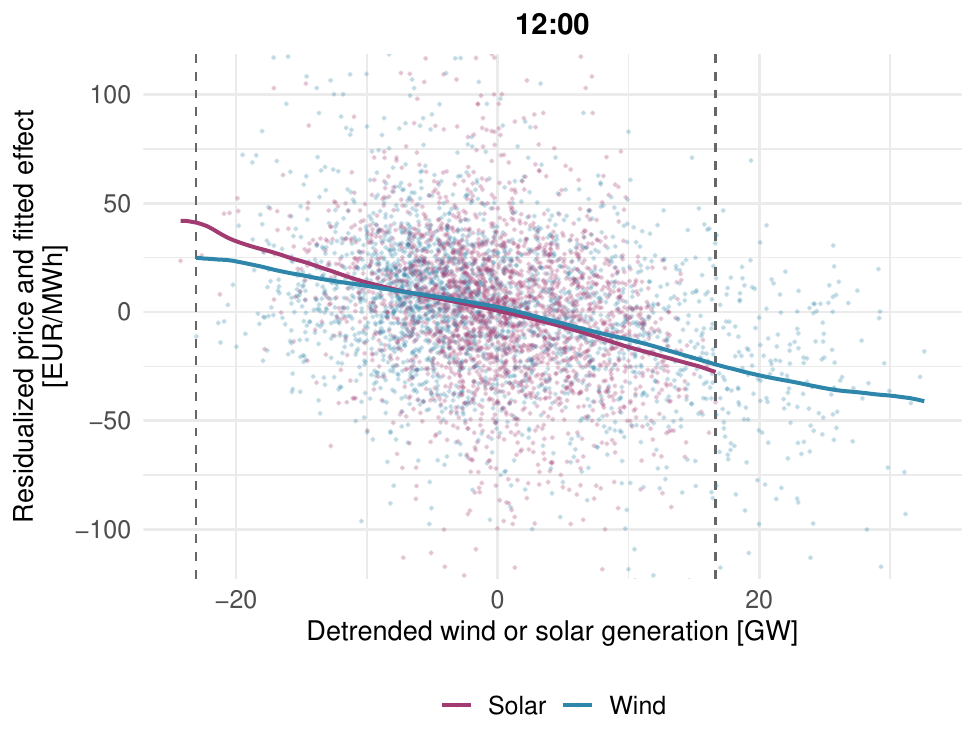}\hfill
  \includegraphics[width=0.49\textwidth]{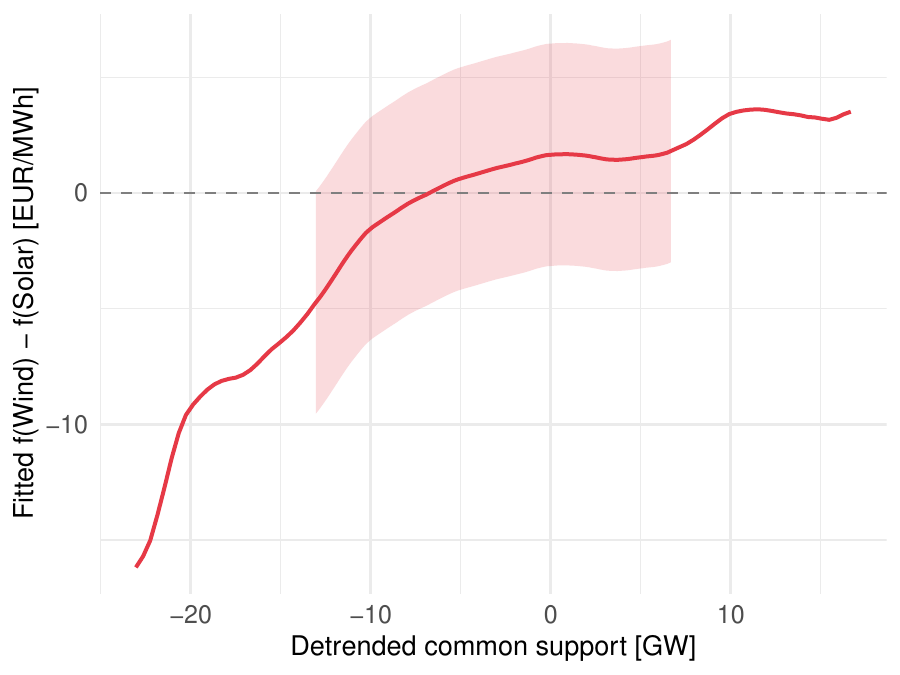}
  \caption{Left: Estimated price effects of detrended wind and solar generation at 12:00 in model~\eqref{eq:expert}, with price residuals after profiling out the parametric controls as described in Algorithm~\ref{alg:TECC}. Dashed vertical lines mark the boundaries of the common support. Right: the estimated difference $\hat d=\hat f_1-\hat f_2$ (Wind minus Solar), with a nominal 90\% simultaneous bootstrap confidence band on the tested interior grid.}
  \label{fig:intro-wind-solar}
\end{figure}

The German\footnote{More precisely, we consider the
German--Luxembourgish bidding zone.} day-ahead electricity
market provides a suitable motivating example. The left panel of Figure~\ref{fig:intro-wind-solar} shows the price effects of wind and solar generation forecasts for delivery at noon, jointly estimated in an additive price model. The forecasts are adjusted for trend and seasonality. The two fitted curves decrease and are close over much of their common support. \citet{trebbien2023understanding} identify load, wind and solar generation as the most important predictors of electricity prices, but report a greater predictive importance for wind than for solar. However, differences in predictive importance may simply reflect differences in the variability of the covariates. We therefore ask whether the two price effects coincide throughout the comparison interval. Answering this question requires simultaneous inference for the difference
between the two curves, which cannot be achieved by testing
the significance of each additive component separately.

The same inferential question appears in many other applications. In fetal ultrasound data, for example, abdominal and head circumference are both used to predict birthweight \citep{Stirnemann2017,Salomon2019, Stasinopoulos2024}, and one may wish to compare their nonlinear associations with birthweight after adjustment for other characteristics. In both applications, the objective is not only to estimate two impact curves in a regression model, but to determine whether any estimated differences are statistically supported. 
Therefore, we introduce a general inference framework in which two functions are components of an additive regression model. In its simplest form (more advanced models will be discussed in Section \ref{sec:backfitting-theory}), the model is of the form
\begin{equation}
Y_i
=
c+f_1(X_{i,1})+f_2(X_{i,2})+\varepsilon_i,
\qquad i=1,\ldots,n,
\label{eq:model-intro}
\end{equation}
where $\mathbb{E}(\varepsilon_i\mid X_{i,1},X_{i,2})=0$ and  
$f_1$ and $f_2$ are smooth functions of the covariates $X_{i,1}$ and $X_{i,2}$ defined on a common domain. The two covariates must be measured on a common scale such that evaluating both functions at the same argument is scientifically meaningful. Under standard centering constraints that identify the additive components and intercept, i.e. $
\E(f_1(X_{i,1})) = \E(f_2(X_{i,2}))= 0$, our target of interest is the contrast function
\[
x \to  d(x):=f_1(x)-f_2(x).
\]
More specifically, we construct a simultaneous confidence band for $d$ and a test for the global hypothesis
\begin{equation}
H_0:d(x)=0\ \text{for all }x\in\mathcal I
\qquad\text{against}\qquad
H_1:d(x)\neq0\ \text{for some }x\in\mathcal I,
\label{eq:h0-intro}
\end{equation}
where $\mathcal I$ is an interior region shared by the supports of the two covariates $X_{i,1}$ and $X_{i,2}$. Note that pointwise confidence intervals do not provide this simultaneous uncertainty assessment. 
The right panel of Figure~\ref{fig:intro-wind-solar} illustrates the resulting inference for the wind-minus-solar example discussed. It shows a simultaneous confidence band for the difference $d$ between the two curves, which will be developed in this paper. For delivery at noon, the zero function lies within the nominal $90\%$ simultaneous band. Thus, equality of the two effects is not rejected at the $10\%$ level.

The need to account for joint estimation distinguishes this setting from many classical two-sample curve comparisons, which study regression functions fitted to separate groups or samples, typically in models of the form $Y_{i,j}=f_j(X_{i,j})+\varepsilon_{i,j}$ for $j=1,2$; see, among others, \citet{fan1998test,Zhang2000,neumeyer2003nonparametric, behseta2005testing, melas2015optimal, Nores2016}. In \eqref{eq:model-intro}, both functions are jointly estimated from the same responses, and their estimation errors can be dependent even when observations are independent across $i$. 
	Moreover, the dependence structure between the two covariates $X_{i,1}$ and $X_{i,2}$ can affect the underlying distribution of the estimated difference $\hat d$.
 In many time series applications, the additional serial dependence across observations is another model property that must be addressed.

Existing significance tests for individual smooth components address a different question. Such tests commonly assess whether a smooth component equals zero, lies in a penalty-null space, or has a specified parametric form
\citep[see, for example,][]{Crainiceanu2005,Greven2008,Wood2013,Cavazzutti2024}. However, two additive components may both be nonzero and yet coincide. Consequently, testing each component separately does
not answer the question of whether the two unknown functions in the same model are equal on a common region. \citet{SongYang2010} construct simultaneous confidence bands for individual components in nonlinear additive autoregression models. More recently, \citet{KimChoi2026} derive such bands using bias-corrected smooth backfitting estimators. In our setting, we are interested in a simultaneous confidence band for the difference between two jointly estimated components.
Its construction requires accounting for the dependence between the two estimators as well as possible serial dependence in
the data.


To address the inference problem we develop a wild block multiplier bootstrap method. The procedure approximates the fluctuations of the estimated contrast over the comparison region. Bootstrap quantiles of a supremum statistic then provide critical values for the global test and simultaneous confidence bands for $d$. We formulate the approach for a general class of estimators admitting a suitable uniform linearization and verify these conditions  for kernel smooth backfitting \citep{mammen1999,mammenpark2006}. This method estimates an additive regression by projecting a multivariate nonparametric fit onto the additive function space. It retains one-dimensional smoothing for each component and provides explicit componentwise stochastic expansions.
These expansions expose both the dependence between the fitted components and the smoothing contributions to their contrast, making rigorous supremum inference possible. Our theoretical analysis is conducted under stationary temporal dependence formalized through absolute regularity conditions.

Our main contributions are as follows:
\begin{enumerate}
    \item We formulate a general bootstrap inference procedure for contrasts of jointly estimated additive components. The procedure provides a global test of functional equality as well as a simultaneous confidence band for the difference function.

    \item We establish the theoretical validity of a wild block multiplier bootstrap under stationary, weakly dependent observations. The resulting test has asymptotic level $\alpha$, is consistent against fixed alternatives, and the corresponding confidence band has asymptotic simultaneous coverage $1-\alpha$.

    \item We prove that kernel smooth backfitting satisfies the conditions required for the proposed inference procedure by sharpening the uniform remainder bound in the stochastic expansion of \cite{mammen1999}.

    \item We extend the procedure to partially linear additive models
with additional deterministic and stochastic regressors, including stationary and integrated covariates. We impose the stationarity and dependence conditions on the joint process of the response adjusted for the true linear part and the two covariates of interest. We show that both the test and the simultaneous confidence band remain asymptotically valid when the linear part is estimated and removed prior to
smooth backfitting.

    \item We examine the finite-sample properties of the procedure under independent, covariate-adjusted, serially dependent, and integrated-regressor designs in simulation studies. 
    \item We apply the method to nonlinear price effects in the German day-ahead electricity market and  to fetal biometric measurements and birthweight, illustrating the same inferential problem in both time-series and cross-sectional settings.
\end{enumerate}

The remainder of the paper is organized as follows. Section~\ref{sec:problem-formulation} introduces the general inference framework and the multiplier-bootstrap algorithm. Section~\ref{sec:backfitting-theory} specializes the procedure to smooth backfitting, establishes its theoretical properties, and develops the extension with additional covariates. Section~\ref{sec:sim} reports the simulation study. The empirical applications follow thereafter, and the proofs are collected in the Appendix.

\section{A general inference  procedure}\label{sec:problem-formulation}
\renewcommand{\theequation}{\thesection.\arabic{equation}}
   \setcounter{equation}{0}

\subsection{Model and methodology}
In this section, we describe a general approach for statistical inference regarding the difference between regression functions in an additive model. To simplify notation, we consider a model with two predictors. A 
general model with other linear deterministic or stochastic predictors, which is more appropriate for the analysis of the price effects of wind and solar generation, is discussed in Section \ref{sec32}. More specifically, let 
 $(X_{i,1},X_{i,2},\varepsilon_i)_{i=1}^n$ be a multivariate (strictly stationary) time series  
 and consider the  additive component model 
\begin{equation}
Y_i = c + f_1(X_{i,1}) + f_2(X_{i,2}) + \varepsilon_i,
\label{eq:model-formal}
\end{equation}
where $X_i=(X_{i,1},X_{i,2})^\top$ and
$\mathbb{E}(\varepsilon_i\mid X_i)=0$. We assume that the
additive decomposition of the regression function is unique
up to additive constants and impose the centering constraints
\begin{equation}\label{eq:centering}
    \E[f_1(X_{i,1})] = 0,\qquad \E[f_2(X_{i,2})]=0.
\end{equation}
Moreover, we assume that the predictors  $X_{i,1}$ and $X_{i,2}$ take values in the interval $\mathcal{I} = [0,1]$.

We develop inference tools for the difference of the functions $f_1-f_2 $. One of the key inference problems in this context is to test whether the two functions $f_1$ and $f_2$ coincide, which can be addressed by testing the hypotheses\footnote{\label{fn:centering}The constraints \eqref{eq:centering} center each component with respect to the distribution of its own covariate. If the two covariates are distributed differently, components with the same shape can therefore differ by a constant. Hypothesis \eqref{eq:hypothesis-formal} requires equality in shape and in level, so a rejection can reflect either.} 
\begin{equation}
H_0: f_1 =f_2   \quad \text{against} \quad H_1:
f_1 \not =f_2. 
\label{eq:hypothesis-formal}
\end{equation}
We also construct a simultaneous confidence band for
$d=f_1-f_2$ to assess where the two functions differ and
by how much. Both the test and the confidence band are based on the estimated contrast $\hat d=\hat f_1-\hat f_2$.
 We therefore formulate the estimation of  $f_1$ and $f_2$ in a general optimization framework and provide conditions under which valid inference for their difference can be developed. In Section \ref{sec:backfitting-theory} we study smooth backfitting \citep[see, for example][]{mammenpark2006} as a concrete estimation method.
More specifically, let $\mathcal H_n \subseteq  \{ f=(f_1,f_2)  : [0,1] \to \mathbb R^2 \} $ denote a possibly data-dependent class of functions used for estimation. For a possibly $n$-dependent  loss contribution $L_{n,i}(\mu,f_1,f_2)$ associated with  the $i$th observation $(X_{i,1},X_{i,2},Y_i)$  define the empirical risk 
\begin{align}
   \mathcal Q_n(\mu,f_1,f_2):=n^{-1}\sum_{i=1}^n L_{n,i}(\mu,f_1,f_2), 
   \label{eq:empirical-risk}
\end{align}
where $\mu \in \mathbb R$ , $(f_1,f_2) \in {\cal H}_n$.
The estimators of the intercept and the two component functions in the additive model \eqref{eq:model-formal} are  then defined by
\begin{align}
   (\hat c,\hat f_1,\hat f_2)
   \in
\text{argmin}_{\mu\in\mathbb R,\;(f_1,f_2) \in\mathcal H_n}
   \mathcal Q_n(\mu,f_1,f_2).
   \label{eq:min}
\end{align}
In the following, we give  some examples of  estimators for the functions in the additive model which  can be obtained by minimizing a criterion of the form \eqref{eq:min}.


\begin{example}  \label{ex1}
{\rm 
~~~

\begin{itemize}
    \item[(a)] Backfitting is a popular estimation method for the additive  components in model \eqref{eq:model-formal};   see, for example,  \cite{ANTONCZYK202096} and  \cite{yang2024online}, \cite{han2018errors} and the references therein. 
As pointed out by \cite{mammenpark2006}, local-constant smooth backfitting can be interpreted as  an optimization problem of the form \eqref{eq:min}, where 
the loss function is the integrated product-kernel criterion 
\begin{align}
 L_{n,i}^{\mathrm{loc}}(\mu,f_1,f_2)
& :=\int_0^1\!\int_0^1
 \{Y_i-\mu-f_1(u)-f_2(v)\}^2 \nonumber 
 \\
 & ~~~~~~~~~~~~~~~~~~~~~~~~~~~~~~~~~~~~~~~~~~~~~~~\times
 K_h^{\text{nor}}(u,X_{i,1})K^{\text{nor}}_h(v,X_{i,2})\,du\,dv,
 \label{eq:local-loss}
\end{align}
\begin{align}
\label{knorm}
 K_h^{\mathrm{nor}}(x,u)=
 \frac{K_h(x,u)}{\int_0^1 K_h(v,u)\,dv} ~~,~x,u\in[0,1],
\end{align}
is the normalized version of the kernel $K_h(x,u) =h^{-1} K\big ( (u-x)/h\big )$  and $h$ is a bandwidth. 
If $\hat p_j(x):=n^{-1}\sum_{i=1}^n K^{\text{nor}}_h(x,X_{i,j})$ denotes  the kernel density estimator of the $j$th marginal,  we identify the additive components for this criterion by the smooth-backfitting constraints
\begin{align}
\label{det1}
  \int_0^1 f_j(x)\hat p_j(x)\,dx=0,
  \qquad j=1,2.
\end{align}
 \citep[see equation (2.3) in][]{mammenpark2006}. Thus, considering the function class $\mathcal H_n=\{(f_1,f_2)\in C([0,1])^2
\mid f_j \text{ satisfies \eqref{det1}},\ j=1,2\}$
and the loss function $L_{n,i}=L_{n,i}^{\mathrm{loc}}$ in \eqref{eq:min}  yields the local-constant smooth-backfitting estimator. 


\item[(b)] A broad class of spline estimators is obtained by representing $f_j(x)=b_j(x)^\top\beta_j, $ where \(b_j\) is a spline basis, $j=1,2$, and estimating coefficients by minimizing the penalized least-squares criterion
\begin{align}
\mathcal Q_n(\mu,\beta_1,\beta_2)
=
\frac{1}{n}\sum_{i=1}^n
\left\{
Y_i-\mu
-b_1(X_{i,1})^\top\beta_1
-b_2(X_{i,2})^\top\beta_2
\right\}^2+
\lambda_1\beta_1^\top S_1\beta_1
+
\lambda_2\beta_2^\top S_2\beta_2,
\label{eq:spline-loss}
\end{align}
subject to centering constraints, where $S_1$ and $S_2$ are suitable penalty matrices. Regression splines arise under a fixed finite-dimensional basis and \(\lambda_1=\lambda_2=0\), with smoothness controlled through the dimension and knots of the finite basis  \citep{Boor1978}. Penalized regression splines combine such a finite basis with a roughness penalty \citep{Ruppert2003,Wand2008, wood2017generalized}. Classical smoothing splines use the same penalized-basis representation but with a full-rank natural-spline basis with knots at the distinct observed covariate values \citep{Green1993,Wahba1990}.

\item[(c)] Piecewise-constant tree bases provide another example of estimators that can be represented in the form \eqref{eq:min};
see, among others, \cite{breiman1984classification,caruana2015intelligible}. For given  partitions $\mathcal P_1$ and $\mathcal P_2$ of $[0,1]$,  let $b_{\mathcal P_j}(x)$ collect the centered indicators of the leaves in $\mathcal P_j$.  The corresponding  loss is given by  
\begin{align}
 L_i^{\mathrm{tree}}
 (\mu,\beta_1,\beta_2\mid\mathcal P_1,\mathcal P_2)
 :=
 \left\{
 Y_i-\mu
 -b_{\mathcal P_1}(X_{i,1})^\top\beta_1
 -b_{\mathcal P_2}(X_{i,2})^\top\beta_2
 \right\}^2,
 \label{eq:tree-loss}
\end{align}
see also Section 2.2 of \cite{NeufeldGaoWitten2022}.
    \end{itemize}
    The examples illustrate the scope of the optimization
problem \eqref{eq:min}. The validity of the bootstrap requires
additional conditions, which we verify for the smooth backfitting estimator
in Example~\ref{ex1}(a).
}
\end{example}

The choice between the available smoothers introduced in Example \ref{ex1} determines the centering and covariance structure of the fitted contrast, $\hat{f_1}- \hat{f_2}$, and therefore the appropriate inference procedure. Standard tests for penalized regression splines adopt a Bayesian view of smoothing and construct a quadratic Wald-type test from the approximate Gaussian distribution of the penalized spline coefficients, or equivalently of the evaluated smooths, using the Bayesian covariance matrix and further adjustments to account for smoothing \citep{Wood2013}. Such a statistic \emph{aggregates} deviations in covariance-weighted quadratic norm. Related approaches use likelihood-ratio or restricted-likelihood-ratio statistics under a mixed-model view \citep{Crainiceanu2005,Greven2008}. These methods test whether a single smooth is zero or belongs to a lower-dimensional null space. Although these tests can be adapted to contrasts of spline
coefficients, their critical values do not directly apply
to the maximum absolute difference between two jointly
estimated smooth components.

A second difficulty with penalized spline estimation becomes apparent if one tries to avoid a parametric quadratic test and instead constructs a residual- or multiplier-based resampling procedure. 
For penalized splines, the smoothing bias of the two
estimators may differ even under the null hypothesis.
A bootstrap that reproduces only the stochastic part of
the estimated difference therefore requires the bias of
the contrast to be negligible or appropriately corrected.
For a detailed discussion of this problem in penalized semiparametric regression, we refer to \cite{Ferraccioli2023,Cavazzutti2024}. In addition, penalized-spline inference is often conditional on estimated smoothing parameters. Ignoring this uncertainty can distort covariance approximations \citep{Wood2013}.


 The main challenge in constructing simultaneous inference for the difference between two additive components is to account for their joint estimation uncertainty over the entire comparison interval. Since both components are estimated from the same observations, their estimation errors are generally dependent, and this dependence must be reflected in the uncertainty of their difference. Moreover, inference over an entire interval requires controlling the largest estimation error rather than the error at individual points. We address these challenges by approximating the joint fluctuations of the estimated difference through a wild block multiplier bootstrap. The procedure preserves the joint structure of the estimated difference across evaluation points and accommodates temporal dependence by applying common random multipliers to blocks of consecutive observations.

To describe our methodology in detail, we introduce a linearization property for the estimator defined in \eqref{eq:min}, which can be 
interpreted as a  functional analogue of the usual linear influence-function representation for an $M$-estimator. 
More specifically, we assume 
that there exists an increasing sequence of intervals  ${A_n=[a_n, b_n]} \subset [0,1]$  with $a_n\to0$
and $b_n\to1$,  
 a sequence of measurable  functions $g_n: [0,1]\times[0,1]^2 \times\mathbb{R} \to \mathbb{R} $ and a deterministic sequence $Q_n >0 $  such that the estimators defined by \eqref{eq:min}  satisfy 
\begin{align}
\nonumber 
  &  \max_{j/N \in  A_n} \Big | \hat {f}_1(j/N) -   \hat {f}_2(j/N) -  ({f}_1(j/N) -    {f}_2(j/N))-n^{-1}\sum_{i=1}^n g_n(j/N, X_{i},   \varepsilon_i)\Big | \\
  \label{hol1a} & ~~~~~~~~~~~~~~~~~~~~~~~~~~~~~~
  ~~~~~~~~~~~~~~~~~~~~~~~~~~~~~~
  ~~~~~~~~~~~~~~~~~~~~~~~~~~~~~~~~~~~~~~= o_p\Big (\frac{Q_n}{\sqrt{\log N}}\Big ) , 
\end{align}
where $N$ is the number of grid points $\{1/N, \ldots, (N-1)/N,1\}$, which diverges to infinity as $n \to \infty$ (here $Q_n$ denotes the order of the pointwise standard deviation of the leading term, see Assumption \ref{ass:gn}). 
\medskip

The representation in \eqref{hol1a} provides the basis for the bootstrap approximation. It expresses the estimation error of the contrast as a sum of observation-level contributions, up to an asymptotically negligible remainder. Rather than repeatedly estimating the two functions from bootstrap samples, we approximate the fluctuations of these leading contributions directly.
More details, in particular on the rate in  this assumption, will be given in  Appendix  \ref{ap:ass} of the online supplement.  More specifically, a precise rate version of \eqref{hol1a}, required for bootstrap validity, is stated in Assumption \ref{ass:gn}. Whether this condition holds depends on the estimator under consideration and its tuning parameters, and  in Section \ref{sec:backfitting-theory} we verify it for 
 the smooth backfitting   considered 
in Example \ref{ex1}(a). Here, the function $g_n$ is given by  
    \begin{align}
 g_n(x,X_i,\varepsilon_i)
 =
 \left\{
 \frac{K_h(x,X_{i,1})}{p_{1}(x)}
 -\frac{K_h(x,X_{i,2})}{p_{2}(x)}
 \right\}\varepsilon_i,
 \label{eq:local-population-influence}
\end{align}
where $
 p_{j}(x)$  denotes the marginal density of \(X_{i,j}\)
; see Section~\ref{sec:backfitting-theory} for more details.

Based on the representation \eqref{hol1a}, 
 Algorithm \ref{alg:IEC} provides a generic inference procedure for the contrast $d=f_1-f_2$. It first computes the fitted contrast $\hat d = \hat f_1 - \hat f_2$ on a fine grid and the corresponding residuals $\hat\varepsilon_i = Y_i -\hat c -  \hat f_1(X_{i,1}) - \hat f_2(X_{i,2})$ in model \eqref{eq:model-formal}. For each observation and grid point, we use   
 \begin{align}
     \label{hol1aa}
 \hat Z_{i,j}=\hat g_n(j/N,X_i,\hat\varepsilon_i)
 \end{align}
 to estimate the leading terms in the stochastic expansion   \eqref{hol1a}, where  \(\hat g_n\) denotes a feasible plug-in version of \(g_n\). To account for temporal dependence, we group consecutive observations into blocks separated by gaps. For each block, we draw an independent standard normal multiplier and apply it to the block sums at all grid points. Repeating this procedure $B$ times, Algorithm~\ref{alg:IEC} computes the empirical $(1-\alpha)$-quantile $c_{\alpha,B}^*$ of the bootstrap maxima over the grid points in $A_n$.

Under Assumption~\ref{ass:equicontinuity}(i), the discretization error is asymptotically negligible, and the same quantile also provides an asymptotically valid critical value for the supremum of the absolute estimation error over the entire interval $A_n$, that is,
\[
\|\hat d-d\|_{n,\infty}
:= \sup_{x \in A_n} |\hat d(x)-d(x)|.
\]
Under the null hypothesis of equality, the estimated difference
should remain sufficiently close to zero throughout the
comparison interval. We therefore propose to reject the null
hypothesis in \eqref{eq:hypothesis-formal} whenever
\begin{align}
\label{testboot}
    T_n:= \max_{1\le j\le N,\ j/N\in A_n}    |\hat d(j/N)| > c_{\alpha,B}^*.
\end{align}
The same critical value yields a simultaneous confidence band for the difference $d=f_1-f_2$ given by
\begin{align}
\label{band}
{\cal C}_{n,1-\alpha}
= \{f: A_n\to \mathbb R~|~
\hat d(x)-c_{\alpha,B}^* \leq f(x) \leq
\hat d(x)+c_{\alpha,B}^*
~~\text{for all } x \in A_n\}.
\end{align}
In addition to the global assessment of equality, the band
allows us to identify regions where the two functions differ significantly and to assess the magnitude and direction of these differences.

\begin{algorithm}[t]
\caption{Bootstrap quantile for inference on the difference of curves.  \\
G-TEC($\{Y_i,X_{i,1},X_{i,2},i=1,\ldots,n\}$).}
\KwData{$\{Y_i,X_{i,1},X_{i,2},i=1,\ldots,n\}$, and an interval $A_n$.
Tuning parameters $q_n=\lfloor n^{1/3}\rfloor$, 
$r_n=\lfloor q_n^{1/2}\rfloor$, grid size $N$, bootstrap size $B$.}
\KwResult{Quantile for the distribution of $\hat T_n = \sup_{j/N \in A_n} |\hat d(j/N) -d(j/N) |$.}

Compute estimates $\hat f_1(j/N),\hat f_2(j/N)$, $j=1,\ldots,N$ and   $\hat f_1(X_{i,1}),\hat f_2(X_{i,2})$, $i=1,\ldots,n$, via \eqref{eq:min} \\
Compute residuals   $\hat\varepsilon_i = Y_i -\hat c -  \hat f_1(X_{i,1}) - \hat f_2(X_{i,2})$, $i=1,\ldots,n$\; 

$\hat d(j/N)\gets \hat f_1(j/N)-\hat f_2(j/N)$\;


$\hat Z_{i,j}\gets \hat g_n(j/N,X_i,\hat\varepsilon_i)$,
$i=1,\ldots,n$, $j=1,\ldots,N$\;

$m\gets \lfloor n/(q_n+r_n)\rfloor$,\quad
$I_\ell\gets\{(\ell-1)(q_n+r_n)+1,\ldots,(\ell-1)(q_n+r_n)+q_n\}$,
$\ell=1,\ldots,m$\;

\For{$r\gets1$ \KwTo $B$}{
$\eta_\ell^{(r)}\stackrel{i.i.d.}{\sim}N(0,1)$, $\ell=1,\ldots,m$\;

$T_{\mathrm{boot}}^{(r)}
\gets
\displaystyle
\max_{1\le j\le N,\ j/N\in A_n}
\left| 
\sqrt{\frac{1}{nmq_n}}
\sum_{\ell=1}^{m}
\eta_\ell^{(r)}
\sum_{k\in I_\ell}\hat Z_{k,j}
\right|$\;
}

$c_{\alpha,B}^*\gets  $ empirical $(1-\alpha)$-th quantile of 
$\{T_{\mathrm{boot}}^{(r)},~r=1,\ldots,B\} $\;

\label{alg:IEC}
\end{algorithm}

\subsection{Theoretical guarantees} 
 
In Appendix \ref{ap:ass} of the online supplement, we state five high-level assumptions required to establish statistical guarantees for the test \eqref{testboot}
 and the confidence band \eqref{band}   of Algorithm \ref{alg:IEC}. Our first result shows that these 
 procedures are valid tools for statistical inference. 
\begin{theorem} 
    Define  $\FF_n = \sigma \big ( \{ (Y_i, X_{i,1}, X_{i,2})^\top \}_{i=1}^n \big)$ and let  Assumptions \ref{ass:gn} -- \ref{ass:equicontinuity} in Appendix \ref{ap:ass} of the online supplement be satisfied.  
     \begin{itemize}
     \item[(i)] The test \eqref{testboot} has asymptotic level $\alpha$ and is consistent. More specifically, under $H_0: f_1 = f_2$, we have $\P( T_n > c^*_{\alpha, B}) \to \alpha$, while, under  every fixed alternative $H_1: f_1 \neq f_2$, we have $\P( T_n >  c^*_{\alpha, B}) \to 1$ as $n\to \infty$ and \(B=B_n\to\infty\). 
         \item[(ii)] The set ${\cal C}_{n,1-\alpha}$ in \eqref{band} defines an asymptotic simultaneous $(1-\alpha)$ confidence band for the difference $d=f_1-f_2$. More specifically,  as $n\to \infty$ and \(B=B_n\to\infty\) , we have 
     $$
    \mathbb P( d  \in \mathcal C_{n, 1-\alpha}) \to  1-\alpha.
     $$  
      \end{itemize}
     \label{thm:IEC}
\end{theorem}

Verification of the assumptions in Theorem~\ref{thm:IEC} is estimator-specific and has to be carried out separately for each estimation method.  In the following Section \ref{sec:backfitting-theory}, we will investigate these assumptions more carefully for smooth backfitting.

\section{Smooth backfitting and more general additive models} \label{sec:backfitting-theory}
\renewcommand{\theequation}{\thesection.\arabic{equation}}
   \setcounter{equation}{0}

 In this section, we investigate the backfitting algorithm mentioned as a special case of the general Algorithm \ref{alg:IEC}.  We first consider the model \eqref{eq:model-intro} with a two-dimensional predictor and then continue with a more general model with other linear deterministic or stochastic predictors, which is more appropriate for many applications in real data, in particular for the problem of the  price effects of wind and solar generation. Throughout this
section, we use the interval $A_n=[2h,1-2h]$ and the grid
$\{j/N:1\le j\le N,\ j/N\in A_n\}.$
 
\begin{algorithm}[H]
\caption{Smooth-backfitting inference for equality of curves. 
TEC($\{Y_i,X_{i,1},X_{i,2},i=1,\ldots,n\}$).   
}
\KwData{$\{Y_i,X_{i,1},X_{i,2},i=1,\ldots,n\}$. 
Tuning parameters $h=c n^{-1/5}$ with constant $c>0$, $q_n=\lfloor n^{1/3}\rfloor$, 
$r_n=\lfloor q_n^{1/2}\rfloor$, grid size $N$, bootstrap size $B$,  $A_n=[2h,1-2h]$.}
\KwResult{Quantile for the distribution of $\hat T_n = \sup_{j/N \in A_n} |\hat d(j/N) -d(j/N) |$.}

Compute $\hat f_1(j/N),\hat f_2(j/N)$, $j=1,\ldots,N$,  and   $\hat f_1(X_{i,1}),\hat f_2(X_{i,2})$, $i=1,\ldots,n$, by smooth backfitting;

$\hat d(j/N)\gets \hat f_1(j/N)-\hat f_2(j/N)$\;

  $\hat \varepsilon_i \gets  Y_i - \hat c - \hat f_1 (X_{i,1}) - \hat f_2 (X_{i,2})$  \;


$\hat p_\nu(j/N)\gets n^{-1}\sum_{i=1}^n K_h(j/N,X_{i,\nu})$,
$\nu=1,2$\;

$\hat Z_{i,j}\gets
\left\{
\frac{K_h(j/N,X_{i,1})}{\hat p_1(j/N)}
-
\frac{K_h(j/N,X_{i,2})}{\hat p_2(j/N)}
\right\}\hat\varepsilon_i$,
$i=1,\ldots,n$, $j=1,\ldots,N$\;

$m\gets\lfloor n/(q_n+r_n)\rfloor$,\quad
$I_\ell\gets\{(\ell-1)(q_n+r_n)+1,\ldots,(\ell-1)(q_n+r_n)+q_n\}$,
$\ell=1,\ldots,m$\;

\For{$r\gets1$ \KwTo $B$}{
$\eta_\ell^{(r)}\stackrel{i.i.d.}{\sim}N(0,1)$, $\ell=1,\ldots,m$\;

$T_{\mathrm{boot}}^{(r)}
\gets
\displaystyle
\max_{1\le j\le N,\ j/N\in A_n}
\left|
\sqrt{\frac{1}{nmq_n}}
\sum_{\ell=1}^{m}
\eta_\ell^{(r)}
\sum_{k\in I_\ell}\hat Z_{k,j}
\right|$\;
}

$c_{\alpha,B}^*\gets  $ empirical $(1-\alpha)$-th quantile of 
$\{T_{\mathrm{boot}}^{(r)},~r=1,\ldots,B\} $\;
\label{alg:TEC}
\end{algorithm}

 \subsection{Smooth backfitting} 
 
 Backfitting has been  used for the estimation in additive regression models for the past $30$ years, see \cite{masryuniform1996}, \cite{mammenpark2006}, \cite{Vogt2012} and \cite{park2023} among others. Smooth backfitting refines the idea of backfitting via directly projecting the multivariate regression function onto the additive function space by iteratively estimating each component by partialing out the effect of the other components.  Under the assumptions below, the minimizer of the criterion
in  \eqref{eq:min} with loss  \eqref{eq:local-loss} and constraints \eqref{det1}  is unique
with probability tending to one. The fitted components
satisfy
\begin{equation} \label{backfit}
\hat f_j(x_j)
=
\widetilde{f}_j(x_j)
-
\sum_{k\neq j}
\int_{[0,1]}
\hat f_k(x_k)
\hat {\pi}_{jk}(x_j,x_k)\,dx_k,
\qquad
j=1,2,
\end{equation}
where 
\[
 \widetilde f_j(x)
 =\frac{\sum_{i=1}^n K_h^{\rm nor}(x,X_{i,j})(Y_i-\bar Y)}
        {\sum_{i=1}^n K_h^{\rm nor}(x,X_{i,j})}, \quad \bar Y = n^{-1}\sum_{i=1}^n Y_i
\]
is the  normalized  Nadaraya--Watson estimate of the centered
marginal regression function
$\mathbb{E}[Y_i\mid X_{i,j}=x]-\mathbb{E}[Y_i]$  and
\[
 \widehat\pi_{jk}(x,u)
 =\frac{\sum_{i=1}^n K_h^{\rm nor}(x,X_{i,j})K_h^{\rm nor}(u,X_{i,k})}
        {\sum_{i=1}^n K_h^{\rm nor}(x,X_{i,j})}
\]
is an estimator of the conditional density of \(X_{i,k}\) given \(X_{i,j}=x_j\). The estimation procedure  achieves the ``oracle property" means that the error bounds for any specific component function match the accuracy level that would be achieved if all other additive components were already known.

We show that the quantiles produced by Algorithm \ref{alg:TEC} yield a valid statistical test  for the hypotheses \eqref{eq:hypothesis-formal} and a valid  confidence band for the difference $f_1-f_2$, if they are used in \eqref{testboot} and \eqref{band}, respectively. For this purpose,  we require the following assumptions, which are used for a  more detailed analysis  of the leading stochastic term  $g_n$  in the linear approximation \eqref{hol1a} for smooth backfitting such that the  high-level assumptions in Theorem \ref{thm:IEC} are satisfied. Recall the notation  $K_h(x,u):= h^{-1}K((u-x)/h)$. Throughout this section, we take $A_n=[2h,1-2h]$.

\begin{assumption}[Assumptions for smooth backfitting]  
~~

\begin{itemize}
\item[(1)]  $\{(Y_i, X_{i,1}, X_{i,2})^\top \}_{ i=1,\ldots, n} $  is a jointly stationary process, where 
the distribution of the predictor $(X_{i,1}, X_{i,2})^\top$
is supported  on the unit square $[0,1]^2$ with non-zero marginal densities $p_1(\cdot)$ and $p_2(\cdot)$. 
\item [(2)] The kernel function $K$ for the smooth backfitting is a Lipschitz continuous function, symmetric about zero, has compact support say $[-1, 1]$ and $\int K(u) du =1$, $\int u^2 K(u) du =0$. Moreover, there exists a constant \(c_K>0\) such that, for all sufficiently small \(h\),
$
\inf_{v\in[0,1]}
\int_0^1K_h(w-v)\,dw\ge c_K$,
$\inf_{x\in[0,1]}
\int_0^1K_h^{\mathrm{nor}}(x,u)\,du\ge c_K$,
where  the normalized kernel  $K_h^{\mathrm{nor}}$
is defined in \eqref{knorm}.
    \item [(3)] The density $q_0$ of $(X_{i,1}, X_{i,2})$ and the  densities  $\{q_{0,l}\}_{l=1,2,\ldots}$ of $\{(X_{i,1}, X_{i,2})^{\top}, \allowbreak    (X_{i+l,1}, X_{i+l,2})^{\top}\}_{l=1,2, \ldots}$  are uniformly bounded.  The density  $q_0$ is bounded away from zero. The first derivatives of $q_0$ exist and are Lipschitz continuous.
    \item [(4)] The functions $f_1$ and $f_2$  
    are twice differentiable on the interval $[0,1]$ with 
  Lipschitz continuous second order derivatives.
    \item[(5)] The conditional densities of $X_i$ given $Y_i$ and of
$(X_i,X_{i+\ell})$ given $(Y_i,Y_{i+\ell})$ exist and
are uniformly bounded over their arguments and
$\ell\geq 1$.
    \item[(6)] The process   $\{Y_i, X_{i,1}, X_{i,2}\}_{i=1}^n$  is $\beta$-mixing with coefficients $\beta(k) \leq A \chi^{k}$, where $A < \infty$ and $\chi \in (0,1)$.
    \item[(7)] $n^{1/5} h \to c$ for some constant $c \in(0,\infty)$.
\end{itemize} 
\label{ass:sbf}
\end{assumption}
Assumption \ref{ass:sbf} is standard in the analysis of smooth backfitting, see, for example, Theorem 4 of \cite{mammen1999}.   For the Epanechnikov kernel $\widetilde K$, the kernel
$K(u)=2\sqrt{2}\widetilde K(\sqrt{2}u)-\widetilde K(u)$
satisfies condition~(2). We use the normalized kernel
$K_h^{\rm nor}$ for smooth backfitting. For $x\in A_n$,
the kernel $K_h(x,u)$ can be nonzero only if
$u\in[h,1-h]$, in which case
$\int_0^1 K_h(v,u)\,dv=1$.
Consequently, $K_h^{\rm nor}(x,u)=K_h(x,u)$ for all
$x\in A_n$ and $u\in[0,1]$, which  explains the use of
$K_h$ in the bootstrap step of Algorithm~\ref{alg:TEC}.
Moreover, we consider a distribution for $(X_{i,1}, X_{i,2}) , $ supported on  $[0,1]^2$ for simplicity.
Condition (6) assumes that the serial dependence of the process  $\{Y_i, X_{i,1}, X_{i,2}, i=1,\ldots, n\}$ decays at a geometric rate. 
Condition~(6) requires geometric absolute regularity of
the joint process. For sufficient conditions ensuring
this property for a class of nonlinear autoregressive
processes, see Theorem~3.4 in \citet{Vogt2012}.

\begin{assumption}~~
~~
    \begin{itemize}
    \item[(1)] 
    There exists a finite constant $D>0$ such that
$|\varepsilon_i|\leq D$ almost surely.
          \item[(2)] 
          The conditional variances  $\sigma_{11}( x_1) = \mathrm{var}[\varepsilon_i| X_{i,1}  =x_1]$, $\sigma_{22}( x_2) = \mathrm{var}[\varepsilon_i| X_{i,2}  =x_2]$, and $\sigma_{12}(x_1, x_2) = \mathrm{var}[\varepsilon_i|X_{i,1}  =x_1, X_{i,2}  =x_2]$  are continuous on $[0,1]$, $[0,1]$ and $[0,1]^2$, respectively,  such that \linebreak $\inf_{x \in [0,1]} \sigma_{11}(x) > 0$ and $\inf_{x \in [0,1]} \sigma_{22}( x ) > 0$.
          \item[(3)] The error process satisfies $\E(\varepsilon_i| X_{i,1}, X_{i,2}) = 0$. 
    \end{itemize}
    \label{ass:GA}
\end{assumption}
From conditions  (1), (4) of Assumption \ref{ass:sbf} and (1) of Assumption \ref{ass:GA}, we can ensure that for some constant $\theta > 2$, we have  $\E(|Y_i|^{\theta}) < \infty$, which yields condition (3) in the assumptions of Theorem 4 in \cite{mammen1999}. Condition (2) of Assumption \ref{ass:GA} 
ensures the non-degeneracy required for the leading stochastic terms.

\begin{assumption}
    There exists a constant $a \geq 2$ such that $N^{1/a}n^{-1/30}\log N\to0$, $n^{3/5} \sqrt{\log N} /N \to 0$. 
    \label{ass:grid}
\end{assumption}
Assumption \ref{ass:grid} gives the guidance for choosing the grid size $N$. For example, it is satisfied for the choice $N=\lfloor n^{4/5}\rfloor$
 for any fixed $a>24$, which is neither too small  to infer the continuous function nor too large for the distributional approximation. 

\begin{theorem}\label{thm:TEC}
Let $\alpha\in(0,1)$ and \(B=B_n\to\infty\). Suppose that  Assumptions \ref{ass:sbf} -- \ref{ass:grid} hold for model \eqref{eq:model-formal} with centering constraints \eqref{eq:centering}. Then the conclusions of  Theorem \ref{thm:IEC} hold for the smooth backfitting estimator \eqref{backfit} and the critical value
obtained from Algorithm~\ref{alg:TEC}. In particular, the test \eqref{testboot} is consistent and has an asymptotic level $\alpha$ and the set  \eqref{band} defines a simultaneous confidence band for the function $f_1-f_2$.
\end{theorem}

\subsection{The general setting} \label{sec32}

The general testing problem considered in this section extends the simplified model \eqref{eq:model-intro} introduced earlier. In particular, we allow the two curves of interest to be modeled jointly with additional deterministic and stochastic covariates. More precisely, we consider the regression model
\begin{equation}
Y_i
=
f_1(X_{i,1})
+
f_2(X_{i,2})
+
\sum_{k\in\mathcal{D}} \beta_k x_i^k
+
\sum_{s\in\mathcal{S}} \beta_s X_i^s
+
\varepsilon_i,
\label{eq_model3}
\end{equation}
where $\{ (X_{i,1},X_{i,2})\} _{i\in\mathbb{Z}}$ is a stationary process, $x_i^k$, for $k\in\mathcal{D}$, are deterministic covariates, and $X_i^s$  are stochastic covariates, which may include stationary or difference-stationary regressors as well as autoregressive terms such as \(Y_{i-1},\ldots,Y_{i-r}\). 
In model \eqref{eq_model3} we retain the centering constraints \eqref{eq:centering}   and an intercept can be included in the linear part by taking one of the deterministic regressors to be identically one.

 In Algorithm \ref{alg:TECC}, we provide a solution of inferring the difference of $f_1$ and $f_2$ for the general model \eqref{eq_model3}. It extends the smooth-backfitting procedure of Algorithm~\ref{alg:TEC} to the general model~\eqref{eq_model3}. In a preliminary profiling step, the coefficients of these covariates are estimated and Algorithm~\ref{alg:TEC} is then applied to the resulting residuals and the original covariates $X_{i,1}$ and $X_{i,2}$. Thus, Algorithm~\ref{alg:TECC} only adds a preprocessing step, while the construction of the bootstrap critical values remains unchanged.
\begin{algorithm}[t]
    \caption{Test for equality of curves with covariates (TECC) }
    \KwData{$\{Y_i,X_{i,1}, X_{i,2}, i=1,\ldots,n\}, \{x_i^k, i=1,\ldots,n, k\in \mathcal D\}, \{X_i^s, i=1,\ldots,n, s\in \mathcal S\}$}
     \KwResult{Quantile for the distribution of $\hat T_n = \sup_{j/N \in A_n} |\hat d(j/N) -d(j/N) |$ in model \eqref{eq_model3}.}
     $(\hat \beta_k, k\in \mathcal D \cup \mathcal S) \gets \arg \min_{ \beta_k,  k\in \mathcal D \cup \mathcal S}\sum_{i=1}^n (Y_i - 
\sum_{k\in \DD } \beta_{k} x_{i}^{k}- 
\sum_{k\in \SS} \beta_{k} X_{i}^{k})^2 $\;
$\tilde \varepsilon_i \gets Y_i- 
\sum_{k\in \DD }\hat  \beta_{k} x_{i}^{k}- 
\sum_{k\in \SS} \hat \beta_{k} X_{i}^{k}$\;

\label{alg:TECC}
TEC($\{\tilde \varepsilon_i, X_{i,1}, X_{i,2}, i=1,\ldots,n\}$).
\end{algorithm} 
In the following, we shall investigate the theoretical properties of  the methodology based on the quantiles of Algorithm \ref{alg:TECC}. For this purpose, we make the following assumption.
\begin{assumption}
The number of additional regressors is fixed.
Write $W_i^k=x_i^k$ for $k\in D$ and $W_i^k=X_i^k$
for $k\in S$. For every $k\in {\cal D} \cup {\cal S} $, let $\hat\beta_k $ denote the OLS estimator of $\beta_k$ and  assume
$
|\hat\beta_k-\beta_k|
\max_{1\le i\le n}|W_i^k|
=O_p(n^{-1/2}).$
   \label{ass:parametric}
\end{assumption}

Assumption \ref{ass:parametric} accounts for both the coefficient-estimation error
and the magnitude of the additional regressor. For bounded
stationary or deterministic regressors, it follows from
root-$n$ consistency of the coefficient estimator. For the OLS estimator in Algorithm \ref{alg:TECC}, it is sufficient to require orthogonality of the additional regressors to the composite regression error \(f_1(X_{i,1})+f_2(X_{i,2})+\varepsilon_i\), provided that the additional regressors and \((X_{i,1},X_{i,2},\varepsilon_i)\) are jointly geometrically \(\beta\)-mixing and the regressor second-moment matrix is nonsingular.  In particular, our framework accommodates certain
autoregressive models with exogenous covariates (ARX),
where the additional regressors include lagged responses
$Y_{i-1},\ldots,Y_{i-r}$, provided that
Assumption~\ref{ass:parametric} is satisfied.    For related results on the asymptotic properties of
least-squares estimators in dynamic regression models,
see \cite{LaiWei1982}.

For integrated regressors without drift, suppose that \(X_0^s=O_p(1)\) and that their stationary, zero-mean increments satisfy a functional central limit theorem. Then \(\max_{1\le i\le n}|X_i^s|=O_p(n^{1/2})\). Consequently, the coefficient-estimation rate \(|\hat\beta_s-\beta_s|=O_p(n^{-1})\) is sufficient for Assumption \ref{ass:parametric}. 
The latter rate reflects the well-known super-consistency of
cointegrating coefficient estimators under appropriate conditions;
see \cite{stock1987}. For the next statement we introduce the notations 
$$
Y_i^{\circ} =Y_i- 
\sum_{k\in \DD }  \beta_{k} x_{i}^{k}- 
\sum_{s\in \SS}  \beta_{s} X_{i}^{s}~, ~~
\tilde Y_i =Y_i- 
\sum_{k\in \DD } \hat \beta_{k} x_{i}^{k}- 
\sum_{s\in \SS}  \hat \beta_{s} X_{i}^{s}.
$$

\begin{theorem}
\label{cor:profiled_inference}
Suppose that the oracle process $
\bigl\{(Y_i^\circ,X_{i,1},X_{i,2})^\top\bigr\}_{i=1}^n$
satisfies  Assumptions \ref{ass:sbf} and \ref{ass:GA}, and  that Assumptions  \ref{ass:grid} and  \ref{ass:parametric}  hold for  model \eqref{eq_model3}. Let \(B=B_n\to\infty\).
Then the conclusions of Theorem~\ref{thm:IEC} hold for the smooth-backfitting procedure based on the profiled responses
\(\{\widetilde Y_i\}_{i=1}^n\).
In particular, the test in~\eqref{testboot} has asymptotic level
\(\alpha\) and is consistent against every
fixed alternative \(f_1\neq f_2\). Moreover, the set
\(\mathcal C_{n,1-\alpha}\) in~\eqref{band} defines an asymptotic simultaneous
\((1-\alpha)\)-confidence band for \(d=f_1-f_2\) on \(A_n\).
\end{theorem}

Theorem \ref{cor:profiled_inference}  therefore justifies both the global test and the simultaneous confidence band after profiling out the additional regressors. In particular, the coverage probability of the simultaneous  confidence band \(C_{n,1-\alpha}\) for \(f_1-f_2\) on the expanding interval \(A_n\uparrow[0,1]\) converges to \(1-\alpha\), allowing the band to identify regions where equality remains plausible.

\section{Simulation study}\label{sec:sim}
\renewcommand{\theequation}{\thesection.\arabic{equation}}
   \setcounter{equation}{0}

\subsection{Simulation designs}\label{sec:sim_design}

We assess finite-sample size and power of the proposed wild block multiplier bootstrap test
under four data-generating designs, which are denoted D1--D4 and given in Table \ref{tab:sim_design_grid}. In all designs, $X_{i,1}$ and $X_{i,2}$ are uniformly
distributed on $[0,1]$ and their joint distribution is
specified by a Gaussian copula with parameter $\rho$. 
\begin{wrapfigure}{r}{0.33\textwidth} 
  \centering
  \includegraphics[width=\linewidth]{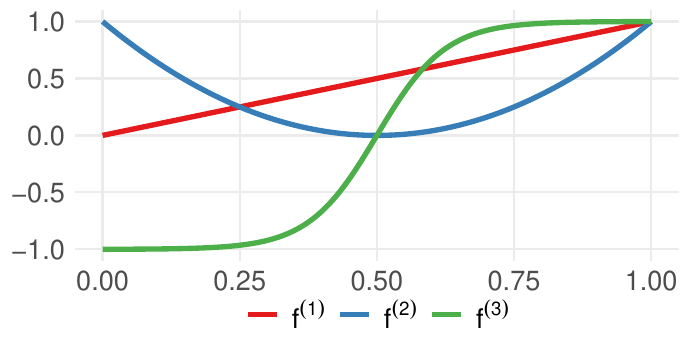}\par\vspace{2mm}
  \includegraphics[width=\linewidth]{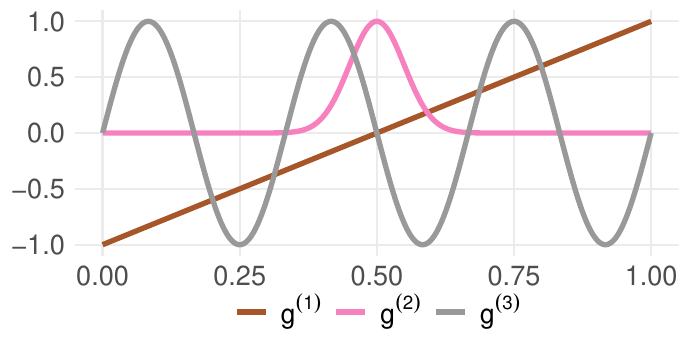}
  \caption{Normalized baseline functions $f^{(j)}$ (top)
and deviations $g^{(j)}$ (bottom) before centering.}
  \label{fig:func_sim}
\end{wrapfigure}
For D1--D2, the pairs are i.i.d.:
draw $\bsZ_i =(Z_{i,1},Z_{i,2})^\top \sim N(\bszero,\Sigma_\rho)$ independently, where
$\Sigma_\rho$ has unit diagonal and off-diagonal entries $\rho$, and set
$X_{i,j}=\Phi(Z_{i,j})$, $j=1,2$. For D3--D4, we use the same marginal copula but induce serial
dependence through a stationary latent Gaussian AR(1) process.

We test $H_0:f_1\equiv f_2$ vs.\ $H_1:f_1\not\equiv f_2$ on the interior region. Under $H_0$, we set $f_1=f_2=f$ and consider three normalized representative shapes on $[0,1]$:
\[
\begin{aligned}
f_0^{(1)}(x)=x, \,
f_0^{(2)}(x)=(x-\tfrac12)^2, \,
f_0^{(3)}(x)=\tanh\!\big(8(x-\tfrac12)\big)\,
\end{aligned}
\]
with  $f^{(i)}=f_0^{(i)}/\|f_0^{(i)}\|_\infty$. Under $H_1$, we assess deviations of the form
\[
f_2(x)=f_1(x)+\delta\,g(x),\, \|g\|_\infty:=\sup_{x\in[0,1]}|g(x)|=1,
\]
where $\delta$ controls the perturbation before centering. Since $X_{i,1}$ and $X_{i,2}$ both have uniform marginal distributions, both components are centered with respect to the same distribution. Under $H_0$ the centered components therefore coincide, and under $H_1$ the centered contrast is $d(x)=-\delta\{g(x)-\int_0^1 g(u)\,du\}$.

We consider three deviation shapes, $g^{(1)}$ a monotone increasing deviation, $g^{(2)}$ a localized bump, and $g^{(3)}$ an oscillating deviation:
\[
g^{(1)}(x)=2x-1,\,
g^{(2)}(x)=\exp\!\big(-200(x-0.5)^2\big),\,
g^{(3)}(x)=\sin(6\pi x).
\]
Note that $\|g^{(i)}\|_\infty=1$. Functions $f^{(i)}, g^{(i)}$ are illustrated in Figure \ref{fig:func_sim}.

\begin{table}[t]
\centering
\small
\setlength{\tabcolsep}{5pt}
\begin{tabular}{@{}lp{1.7cm}p{10.4cm}@{}}
\toprule
\textbf{Design} & \textbf{Name} & \textbf{Data-generating mechanism} \\
\midrule
D1 & i.i.d.\ additive &
$Y_i=f_1(X_{i,1})+f_2(X_{i,2})+\varepsilon_i$, \ $\varepsilon_i\stackrel{i.i.d.}{\sim}N(0,0.2^2)$, \ $\bsX_i$ i.i.d.\ from the copula with correlation $\rho$. \\[1mm]
D2 & covariates &
$Y_i=f_1(X_{i,1})+f_2(X_{i,2})+2x_{3}+1.5X_{i,4}+\varepsilon_i$, with $\varepsilon_i\stackrel{i.i.d.}{\sim}N(0,0.2^2)$.
 Here $x_{3}\sim N(0,0.5^2)$ is drawn once per simulated data set and is constant across $i$, so that $2x_3$ acts as an intercept shift,
and $X_{i,4}\stackrel{i.i.d.}{\sim}N(0,0.3^2)$, independent of $(X_{i,1},X_{i,2})^\top$ and $\varepsilon_i$. \\[1mm]
D3 & stationary covariates and MA(1) errors &
Same model as D2, but with serial dependence:
$\bsZ_i=\varphi\,\bsZ_{i-1}+\boldsymbol{\eta_i}$, \ $\boldsymbol{\eta_i}\stackrel{i.i.d.}{\sim}N(\bszero,(1-\varphi^2)\Sigma_\rho)$,
and $\bsX_i=\Phi(\bsZ_i)$.
For the innovations assume\ $\varepsilon_i=u_i+0.3u_{i-1}$ with $u_0=0$, $u_i\stackrel{i.i.d.}{\sim}N(0,\sigma_u^2)$ and $\sigma_u=0.2/\sqrt{1+0.3^2}$. \\[1mm]
D4 & cointegration &
Same as D3, but the regressor $X_{i,4}$ in D3 is replaced by the integrated regressor $
 X_{i,4}^{\circ}=\sum_{\ell=1}^i X_{\ell,4}$, 
$X_{0,4}^{\circ}=0.$\\
\midrule
\multicolumn{3}{@{}l@{}}{\textbf{Varied inputs:}}\\
\multicolumn{3}{@{}l@{}}{Scenario (i): $n\in\{600,1200\}$, $\rho=0.25$, $\varphi=0.3$ (D3--D4), $\delta=0$,
$f\in\{f^{(1)},f^{(2)},f^{(3)}\}$.}\\
\multicolumn{3}{@{}l@{}}{Scenario (ii): $n=1200$, $\rho=0.25$, $\varphi=0.3$ (D3--D4),
$\delta\in\{0.05,0.10,0.15,0.20\}$, $g\in\{g^{(1)},g^{(2)},g^{(3)}\}$.}\\
\multicolumn{3}{@{}l@{}}{Scenario (iii): $n=1200$, $f=f^{(1)}$, $\delta=0$,
$\rho\in\{-0.5,0,0.5\}$, $\varphi\in\{0.3,0.6\}$ (D3--D4).}\\
\bottomrule
\end{tabular}
\caption{Simulation designs (D1--D4) and varied inputs.}
\label{tab:sim_design_grid}
\end{table}

We keep the tuning parameters and resampling sizes fixed at
$h=0.5\,n^{-1/5}$ for $f^{(1)}$ and $f^{(2)}$,
$h=0.1\,n^{-1/5}$ for $f^{(3)}$, grid size $N=101$, bootstrap replications $B=1000$,
and simulations $M=1000$. 
Since the comparison interval $A_n$ depends on the
bandwidth $h$, the smaller bandwidth used for $f^{(3)}$
also results in a larger comparison interval. Both
aspects should be taken into account when comparing
the power of the test across the three baseline functions.
We use the same blocks in all designs and for both sample sizes: block length $q=9$ and gap length $r=1$, that is, $m=60$ and $m=120$ blocks for $n=600$ and $n=1200$.

We report rejection rates for the following scenarios and designs of Table~\ref{tab:sim_design_grid}:
\begin{itemize}
    \item 
scenario (i): for each design D1--D4, each $n$, each $\alpha$ and each $f\in\{f^{(1)},\dots,f^{(3)}\}$, setting $\rho=0.25$, $\varphi=0.3$ in D3--D4, $\delta=0$.
\item scenario (ii): for each design D1--D4, each $\alpha$, each $f$, each $g$, and each $\delta\in\{0.05,0.10,0.15,0.20\}$,
we fix $n=1200, \rho=0.25$, $\varphi=0.3$ in D3--D4.
\item scenario (iii): we additionally vary collinearity via $\rho$ and, in D3--D4 serial dependence via $\varphi$ at a fixed functional setting for \ $f=f^{(1)}$,  $\delta=0$ for $n=1200$.
\end{itemize}

The simulations also assess the performance of the
procedure beyond the sufficient conditions of Section~\ref{sec:backfitting-theory}.
In particular, the errors are Gaussian, and for
$\rho\ne0$ the Gaussian copula density does not satisfy
the uniform bounds in Assumption~\ref{ass:sbf}(3).

\subsection{Results}

\begin{table}[htbp]
\centering
\small
\setlength{\tabcolsep}{4.5pt}
\begin{tabular}{@{}ll*{9}{c}@{}}
\toprule
& & \multicolumn{3}{c}{$\alpha=10\%$}
    & \multicolumn{3}{c}{$\alpha=5\%$}
    & \multicolumn{3}{c}{$\alpha=1\%$} \\
\cmidrule(lr){3-5}
\cmidrule(lr){6-8}
\cmidrule(lr){9-11}
Design & $n$
& $f^{(1)}$ & $f^{(2)}$ & $f^{(3)}$
& $f^{(1)}$ & $f^{(2)}$ & $f^{(3)}$
& $f^{(1)}$ & $f^{(2)}$ & $f^{(3)}$ \\
\midrule
D1 & 600
& 7.0 & 13.9 & 10.0
& 3.8 & 7.3 & 6.0
& 1.0 & 2.3 & 0.7 \\
& 1200
& 5.1 & 10.2 & 8.0
& 2.2 & 5.0 & 4.1
& 0.3 & 1.0 & 1.1 \\
\addlinespace

D2 & 600
& 6.9 & 12.0 & 9.3
& 2.9 & 5.6 & 3.8
& 0.4 & 1.9 & 0.5 \\
& 1200
& 5.7 & 10.2 & 7.8
& 2.4 & 5.6 & 4.0
& 0.6 & 1.3 & 0.8 \\
\addlinespace

D3 & 600
& 12.1 & 14.1 & 15.4
& 6.2 & 7.9 & 8.2
& 1.7 & 1.6 & 2.6 \\
& 1200
& 10.5 & 11.4 & 12.9
& 5.5 & 5.7 & 7.7
& 1.0 & 1.2 & 1.9 \\
\addlinespace

D4 & 600
& 12.9 & 12.5 & 14.2
& 6.3 & 5.9 & 8.5
& 1.3 & 1.6 & 1.9 \\
& 1200
& 11.4 & 12.4 & 12.3
& 6.4 & 6.6 & 7.4
& 1.6 & 0.7 & 2.0 \\
\bottomrule
\end{tabular}
\caption{Empirical rejection rates (in \%) under $H_0$ in
scenario~(i), by design, sample size, common component function, and
nominal level. Fixed parameters are $\rho=0.25$, $\varphi=0.3$ for
D3--D4, $q=9$, $r=1$, $N=101$, $B=1000$, and $M=1000$. The bandwidth
multiplier is $c=0.5$ for $f^{(1)}$ and $f^{(2)}$ and $c=0.1$ for
$f^{(3)}$.}
\label{tab:sim_size}
\end{table}


Tables~\ref{tab:sim_size}--\ref{tab:sim_stress} report empirical rejection rates in percent, i.e.\ the share of the $M=1000$ simulated data sets in which $H_0$ is rejected at the nominal level $\alpha\in\{10\%,5\%,1\%\}$. If the rejection probability equals $\alpha$, the Monte
Carlo standard error  is
$100\sqrt{\alpha(1-\alpha)/M} ~\%$, which is approximately
$0.95\%$, $0.69\%$ and $0.31\%$, respectively.

Table~\ref{tab:sim_size} presents the empirical rejection rates under
the null hypothesis for scenario~(i). For the independent designs D1 and D2, we observe rejection rates for $f^{(2)}$ and $f^{(3)}$ that are mostly close to or below the nominal levels for $n=1200$: between 7.8\% and 10.2\% at $\alpha=10\%$, between 4.0\% and 5.6\% at $\alpha=5\%$, and between 0.8\% and 1.3\% at $\alpha=1\%$. For $n=600$, the rates for $f^{(2)}$ are higher (12.0\% and 13.9\% at $\alpha=10\%$). For the linear function $f^{(1)}$, the test is conservative, with rates of 2.2\%--3.8\% at the 5\% level. The results of both designs are very similar. Thus, profiling out the additional covariates in D2 seems to have only a minor impact on the finite-sample size. For the time-series designs D3 and D4, the test is moderately liberal: the rejection rates lie between 10.5\% and 15.4\% at the 10\% level and between 5.5\% and 8.5\% at the 5\% level. At $n=600$ the distortion is largest for $f^{(3)}$, which has the smallest bandwidth. For this function it decreases with the sample size (in D3 from 15.4\% to 12.9\% at $\alpha=10\%$). For $f^{(1)}$ and $f^{(2)}$, increasing $n$ from 600 to 1200 reduces the rejection rates only slightly, if at all. D4 behaves like D3, so profiling out the integrated regressor does not noticeably affect the size.

\begin{table}[htbp]
\centering
\tiny
\resizebox{0.99\linewidth}{!}{
\renewcommand{\arraystretch}{.8}
\begin{tabular}{@{}llll*{9}{c}@{}}
\toprule
 & & & & \multicolumn{3}{c}{$\alpha=10\%$} & \multicolumn{3}{c}{$\alpha=5\%$} & \multicolumn{3}{c}{$\alpha=1\%$} \\
\cmidrule(lr){5-7} \cmidrule(lr){8-10} \cmidrule(lr){11-13}
Design & $g$ & $\delta$ & & $f^{(1)}$ & $f^{(2)}$ & $f^{(3)}$ & $f^{(1)}$ & $f^{(2)}$ & $f^{(3)}$ & $f^{(1)}$ & $f^{(2)}$ & $f^{(3)}$ \\
\midrule
D1 & 1 & 0.05 &  & 46.1 & 54.2 & 18.3 & 32.4 & 39.4 & 10.1 & 12.8 & 19.1 & 2.2 \\
  & 1 & 0.1 &  & 97.9 & 98.6 & 61.7 & 95.2 & 96.1 & 46.8 & 84.6 & 85.5 & 19.7 \\
  & 1 & 0.15 &  & 100.0 & 100.0 & 96.7 & 100.0 & 100.0 & 89.0 & 100.0 & 99.9 & 61.4 \\
  & 1 & 0.2 &  & 100.0 & 100.0 & 100.0 & 100.0 & 100.0 & 99.9 & 100.0 & 100.0 & 96.2 \\
  & 2 & 0.05 &  & 14.9 & 18.2 & 13.3 & 8.1 & 11.0 & 7.5 & 1.9 & 2.9 & 1.3 \\
  & 2 & 0.1 &  & 53.1 & 55.2 & 27.3 & 40.8 & 42.7 & 16.1 & 20.4 & 20.7 & 5.5 \\
  & 2 & 0.15 &  & 90.6 & 90.8 & 56.1 & 84.6 & 82.6 & 43.1 & 66.7 & 63.4 & 22.3 \\
  & 2 & 0.2 &  & 99.7 & 99.4 & 84.7 & 98.7 & 97.7 & 74.3 & 94.8 & 93.4 & 49.2 \\
  & 3 & 0.05 &  & 39.9 & 43.0 & 26.3 & 24.3 & 29.2 & 16.7 & 7.7 & 9.1 & 4.9 \\
  & 3 & 0.1 &  & 97.2 & 98.3 & 82.0 & 92.0 & 94.2 & 68.8 & 65.6 & 70.1 & 32.1 \\
  & 3 & 0.15 &  & 100.0 & 100.0 & 99.9 & 100.0 & 100.0 & 98.8 & 99.6 & 99.4 & 86.9 \\
  & 3 & 0.2 &  & 100.0 & 100.0 & 100.0 & 100.0 & 100.0 & 100.0 & 100.0 & 100.0 & 100.0 \\
\addlinespace
D2 & 1 & 0.05 &  & 46.8 & 54.2 & 18.7 & 32.0 & 40.7 & 11.4 & 12.4 & 20.0 & 3.4 \\
  & 1 & 0.1 &  & 98.3 & 97.9 & 59.5 & 95.9 & 94.9 & 43.0 & 85.3 & 81.8 & 18.5 \\
  & 1 & 0.15 &  & 100.0 & 100.0 & 95.8 & 100.0 & 100.0 & 88.8 & 100.0 & 99.8 & 59.8 \\
  & 1 & 0.2 &  & 100.0 & 100.0 & 100.0 & 100.0 & 100.0 & 99.9 & 100.0 & 100.0 & 96.3 \\
  & 2 & 0.05 &  & 15.6 & 19.0 & 11.7 & 8.4 & 11.3 & 7.0 & 2.3 & 2.6 & 1.8 \\
  & 2 & 0.1 &  & 51.5 & 54.0 & 22.2 & 39.1 & 41.4 & 13.3 & 19.7 & 20.6 & 5.5 \\
  & 2 & 0.15 &  & 89.5 & 88.7 & 52.8 & 82.6 & 80.9 & 39.3 & 64.9 & 60.2 & 18.5 \\
  & 2 & 0.2 &  & 99.4 & 98.8 & 82.0 & 98.3 & 98.2 & 71.7 & 95.8 & 94.1 & 48.6 \\
  & 3 & 0.05 &  & 34.4 & 47.4 & 24.5 & 22.0 & 31.3 & 13.5 & 7.5 & 11.3 & 3.8 \\
  & 3 & 0.1 &  & 97.2 & 97.9 & 76.6 & 90.7 & 93.4 & 59.2 & 65.1 & 69.3 & 29.1 \\
  & 3 & 0.15 &  & 100.0 & 100.0 & 99.8 & 100.0 & 100.0 & 98.6 & 99.7 & 99.7 & 84.7 \\
  & 3 & 0.2 &  & 100.0 & 100.0 & 100.0 & 100.0 & 100.0 & 100.0 & 100.0 & 100.0 & 99.6 \\
\addlinespace
D3 & 1 & 0.05 &  & 52.3 & 53.7 & 25.4 & 37.2 & 41.6 & 15.2 & 17.0 & 19.2 & 4.6 \\
  & 1 & 0.1 &  & 98.7 & 98.5 & 67.2 & 96.8 & 95.7 & 51.7 & 85.6 & 85.0 & 24.7 \\
  & 1 & 0.15 &  & 100.0 & 100.0 & 96.2 & 100.0 & 100.0 & 89.3 & 99.9 & 99.7 & 64.7 \\
  & 1 & 0.2 &  & 100.0 & 100.0 & 100.0 & 100.0 & 100.0 & 99.8 & 100.0 & 100.0 & 96.4 \\
  & 2 & 0.05 &  & 18.9 & 19.9 & 19.7 & 11.7 & 10.8 & 12.7 & 4.7 & 3.8 & 4.0 \\
  & 2 & 0.1 &  & 57.4 & 57.1 & 30.1 & 43.3 & 43.5 & 20.0 & 21.0 & 20.5 & 8.8 \\
  & 2 & 0.15 &  & 88.7 & 90.7 & 57.0 & 81.3 & 83.1 & 44.0 & 60.9 & 62.2 & 22.2 \\
  & 2 & 0.2 &  & 99.2 & 99.3 & 85.7 & 98.5 & 98.4 & 75.8 & 93.3 & 92.1 & 51.6 \\
  & 3 & 0.05 &  & 45.4 & 48.5 & 31.9 & 31.4 & 34.4 & 21.1 & 11.0 & 12.7 & 8.4 \\
  & 3 & 0.1 &  & 97.7 & 97.9 & 83.5 & 92.1 & 92.9 & 69.8 & 69.4 & 71.5 & 38.6 \\
  & 3 & 0.15 &  & 100.0 & 100.0 & 99.9 & 100.0 & 100.0 & 99.2 & 99.7 & 99.4 & 86.2 \\
  & 3 & 0.2 &  & 100.0 & 100.0 & 100.0 & 100.0 & 100.0 & 100.0 & 100.0 & 100.0 & 99.9 \\
\addlinespace
D4 & 1 & 0.05 &  & 48.0 & 58.3 & 25.5 & 35.2 & 43.6 & 15.7 & 17.2 & 20.7 & 5.0 \\
  & 1 & 0.1 &  & 97.6 & 97.6 & 63.7 & 95.8 & 94.8 & 47.9 & 86.6 & 83.9 & 22.8 \\
  & 1 & 0.15 &  & 100.0 & 100.0 & 95.5 & 100.0 & 100.0 & 88.9 & 99.8 & 99.9 & 62.4 \\
  & 1 & 0.2 &  & 100.0 & 100.0 & 99.9 & 100.0 & 100.0 & 99.7 & 100.0 & 100.0 & 93.9 \\
  & 2 & 0.05 &  & 20.5 & 20.6 & 17.9 & 11.5 & 10.9 & 10.6 & 3.3 & 2.8 & 2.5 \\
  & 2 & 0.1 &  & 53.3 & 55.2 & 31.1 & 40.8 & 40.6 & 21.0 & 19.1 & 19.4 & 7.5 \\
  & 2 & 0.15 &  & 91.8 & 88.5 & 52.9 & 84.7 & 81.2 & 42.6 & 66.0 & 61.6 & 21.8 \\
  & 2 & 0.2 &  & 99.2 & 99.8 & 81.3 & 98.4 & 98.9 & 71.9 & 94.2 & 94.0 & 46.7 \\
  & 3 & 0.05 &  & 46.9 & 46.9 & 30.8 & 33.4 & 31.8 & 19.0 & 13.8 & 11.4 & 5.4 \\
  & 3 & 0.1 &  & 97.5 & 97.2 & 81.6 & 93.8 & 91.8 & 69.5 & 69.6 & 69.7 & 39.5 \\
  & 3 & 0.15 &  & 100.0 & 100.0 & 99.6 & 100.0 & 100.0 & 98.3 & 99.9 & 99.4 & 84.6 \\
  & 3 & 0.2 &  & 100.0 & 100.0 & 100.0 & 100.0 & 100.0 & 100.0 & 100.0 & 100.0 & 99.6 \\
\bottomrule
\end{tabular}}
\caption{Empirical rejection rates (in \%) under $H_1$ for scenario (ii). Fixed: $n=1200$, $\rho=0.25$, $\varphi=0.3$ (D3--D4), $q=9$, $r=1$, $N=101$, $B=1000$, $M=1000$, $c=0.5$ for $f^{(1)}$ and $f^{(2)}$, and $c=0.1$ for $f^{(3)}$.}
\label{tab:sim_power}
\end{table}

In Table~\ref{tab:sim_power} we report the rejection rates under the alternatives
in scenario~(ii) for $n=1200$. In all designs, the power increases monotonically in $\delta$ and is similar across D1--D4. The slightly higher rates of D3 and D4 for small $\delta$ are in line with their higher rejection rates under $H_0$. Since $X_{i,1}$ and $X_{i,2}$ are both uniform on $[0,1]$, the centered contrast $d=-\delta\{g-\int_0^1 g(u)\,du\}$ is the same for every $f$. The differences between the columns therefore reflect the finite-sample behavior of the estimator and its tuning. In D1--D2, the overall higher power for $f^{(2)}$ than for $f^{(1)}$ matches its higher rejection rates  under $H_0$. The monotone deviation $g^{(1)}$ and the oscillating deviation $g^{(3)}$ are detected well: for $f^{(1)}$ and $f^{(2)}$, the power at the 5\% level is about 22\% to 44\% for $\delta=0.05$ and above 90\% for $\delta=0.10$. The localized bump $g^{(2)}$ is the most difficult to detect.  Its power at the 5\% level is only between 8.1\% and 11.7\% for $\delta=0.05$ and about 39\% to 44\% for $\delta=0.10$, for $f^{(1)}$ and $f^{(2)}$. 

\begin{table}[htbp]
\centering
\small
\begin{tabular}{@{}lll*{3}{c}@{}}
\toprule
Design & $\rho$ & $\varphi$ & $\alpha=10\%$ & $\alpha=5\%$ & $\alpha=1\%$ \\
\midrule
  D1 & -0.5 & -- & 6.4 & 3.4 & 0.8 \\
  & 0 & -- & 6.7 & 3.0 & 0.5 \\
  & 0.5 & -- & 4.9 & 2.4 & 0.4 \\
\addlinespace
D2 & -0.5 & -- & 6.7 & 3.0 & 0.5 \\
  & 0 & -- & 6.3 & 2.5 & 0.4 \\
  & 0.5 & -- & 5.4 & 2.2 & 0.2 \\
\addlinespace
D3 & -0.5 & 0.3 & 13.9 & 8.4 & 2.9 \\
  &  & 0.6 & 28.2 & 20.4 & 9.7 \\
  & 0 & 0.3 & 12.5 & 7.6 & 1.6 \\
  &  & 0.6 & 22.6 & 14.5 & 5.9 \\
  & 0.5 & 0.3 & 10.0 & 5.0 & 1.2 \\
  &  & 0.6 & 17.0 & 11.4 & 2.8 \\
\addlinespace
D4 & -0.5 & 0.3 & 12.1 & 7.6 & 2.1 \\
  &  & 0.6 & 27.2 & 18.7 & 7.3 \\
  & 0 & 0.3 & 10.4 & 5.5 & 1.5 \\
  &  & 0.6 & 22.6 & 15.5 & 5.2 \\
  & 0.5 & 0.3 & 9.8 & 4.4 & 1.1 \\
  &  & 0.6 & 18.3 & 10.7 & 3.2 \\
\bottomrule
\end{tabular}
\caption{	Empirical rejection rates (in \%) under $H_0$ for scenario (iii). Fixed: $n=1200$, $f=f^{(1)}$, $\delta=0$, $q=9$, $r=1$, $N=101$, $B=1000$, $M=1000$, and $c=0.5$. }
\label{tab:sim_stress}
\end{table}

Table \ref{tab:sim_stress} presents the results of scenario (iii), with settings for the correlation $\rho$ of the latent covariates, in D3--D4, their persistence $\varphi$, for $f=f^{(1)}$ and $n=1200$. In the independent designs D1 and D2, the rejection rates are below the nominal levels for all three values of $\rho$ (4.9\% to 6.7\% at $\alpha=10\%$ and 2.2\% to 3.4\% at $\alpha=5\%$), so dependence between the covariates has little effect.  In D3 and D4 with $\varphi=0.3$, the rates are at or moderately above the nominal levels (4.4\% to 8.4\% at $\alpha=5\%$). For $\varphi=0.6$, the test over-rejects, with rates of 10.7\% to 20.4\% at the 5\% level. The distortion is largest for negative correlation ($\rho=-0.5$) and smallest for $\rho=0.5$. Serial persistence of the covariates is thus the main source of size distortion in finite samples.

\section{Empirical applications}\label{sec:empirical}
\renewcommand{\theequation}{\thesection.\arabic{equation}}
\setcounter{equation}{0}

\newpage

\subsection{Application: Testing for Equal Price Effects in Day-Ahead Electricity Markets}

\subsubsection{Motivation: The Merit-Order Effect and Expert-Type Model}
In European day-ahead electricity markets, prices are determined by matching supply and demand in coupled auctions conducted each day for delivery on the following day. Supply bids largely reflect the merit-order principle: least-cost generators, e.g., renewable energy sources, are dispatched first, and increasingly costly units, e.g., natural gas and coal power plants, are added until demand is met, with the marginal unit determining the market-clearing price \citep{Ghelasi2025}.
Expert-type models \citep{Bille2023} such as \eqref{eq:expert} for the day-ahead price \(Y_{d,h}\) for day \(d\) and hour \(h\in\{0,\dots,23\}\) can reflect this price mechanism.  We consider the following specification, estimated separately by hour\footnote{Since 1 October 2025, the day-ahead auction clears quarter-hourly products; for these days, $Y_{d,h}$ is the average of the four quarter-hourly prices in hour $h$.}:
\begin{align}
Y_{d,h}
&=
\underbrace{
\beta_1 Y_{d-1,h}
+\beta_2 Y_{d-2,h}
+\beta_3 Y_{d-7,h}
}_{\text{autoregressive effects}}
+
\underbrace{
\beta_4 Y_{d-1,23}
+\beta_5 Y_{d-1}^{\min}
+\beta_6 Y_{d-1}^{\max}
}_{\text{recent price effects}}
\nonumber\\
&\quad+
\underbrace{
\beta_{\mathrm{Load}}\widetilde{\mathrm{Load}}_{d,h}
+f_{\mathrm{Wind},h}(\widetilde{\mathrm{Wind}}_{d,h})
+f_{\mathrm{Solar},h}(\widetilde{\mathrm{Solar}}_{d,h})
}_{\text{adjusted day-ahead load, wind and solar effects}}
\nonumber\\
&\quad+
\underbrace{
\beta_7\,\mathrm{Coal}_{d-2}^{\mathrm{close}}
+\beta_8\,\mathrm{Gas}_{d-2}^{\mathrm{close}}
+\beta_9\,\mathrm{Oil}_{d-2}^{\mathrm{close}}
+\beta_{10}\,\mathrm{Emission}_{d-2}^{\mathrm{close}}
}_{\text{commodity price effects}}
\nonumber\\
&\quad+
\sum_{i=1}^{7}\beta_{10+i}D_i(d)
+\sum_{k=1}^{11}\gamma_k M_k(d)
+\varepsilon_{d,h}.
\label{eq:expert}
\end{align}

The first three regressors \(Y_{d-1,h}\), \(Y_{d-2,h}\) and
\(Y_{d-7,h}\) capture the autoregressive effects at the same hour on the previous day, two days before and one week before. The regressor \(Y_{d-1,23}\)
provides information on the last known price of the previous day
(the price for hour 23, i.e.\ 11\,PM--12\,AM), while
\(Y_{d-1}^{\min}\) and \(Y_{d-1}^{\max}\) provide the daily minimum and maximum prices on day \(d-1\). The variables \(\widetilde{\mathrm{Load}}_{d,h}\),
\(\widetilde{\mathrm{Wind}}_{d,h}\) and
\(\widetilde{\mathrm{Solar}}_{d,h}\) denote the adjusted day-ahead
forecasts of system-wide load, wind generation and solar generation,
measured in GW. The adjustment is described below. Load enters linearly,
whereas the smooth functions \(f_{\mathrm{Wind},h}\) and
\(f_{\mathrm{Solar},h}\) allow for nonlinear price effects of the two
generation technologies. The terms 
$\mathrm{Coal}_{d-2}^{\mathrm{close}}$, $\mathrm{Gas}_{d-2}^{\mathrm{close}}$, 
$\mathrm{Oil}_{d-2}^{\mathrm{close}}$ and $\mathrm{Emission}_{d-2}^{\mathrm{close}}$ 
are the last observed closing market prices for coal, gas, oil and emission allowances. Finally, \(D_1,\dots,D_7\) and \(M_1,\dots,M_{11}\) are weekday and month indicators.

Within the merit-order framework, both solar and wind generation enter
the supply stack at almost zero marginal cost and thus displace more
expensive generation in a broadly similar way. This motivates the
expectation that their price effects should be comparable. We consider
delivery hours with positive solar forecasts on more than 90\% of the
sample days, corresponding to 07:00--16:00. For each of these hours, we
test
\[
H_{0,h}:
f_{\mathrm{Solar},h}=f_{\mathrm{Wind},h}
\]
on the comparison interval within the common support of the adjusted generation covariates. Since each effect is centered with respect to the distribution of its own covariate, \(H_{0,h}\) compares the two effects in shape and level (see footnote~\ref{fn:centering}).

\subsubsection{Applicability of Algorithm~\ref{alg:TECC}}

\begin{figure}[t]
  \centering
  \includegraphics[width=\textwidth]{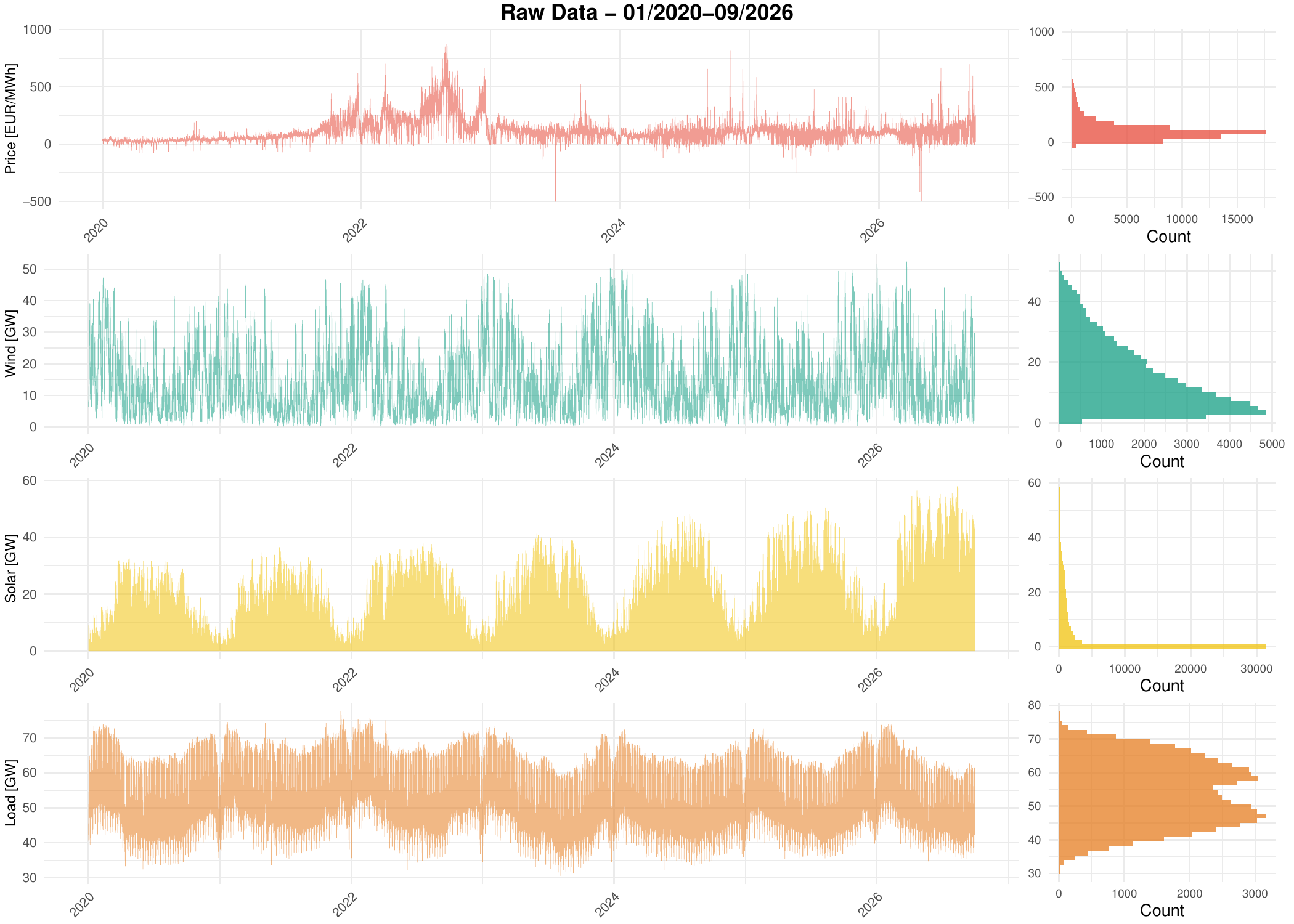}
  \caption{  Day-ahead prices, wind and solar generation and load over the analysis period 01/2020--09/2026 (left) with histograms of their values (right). Pronounced seasonalities and trends indicate nonstationarity.}
  \label{fig:raw_ts}
\end{figure}

\begin{figure}[t]
  \centering
  \includegraphics[width=\textwidth]{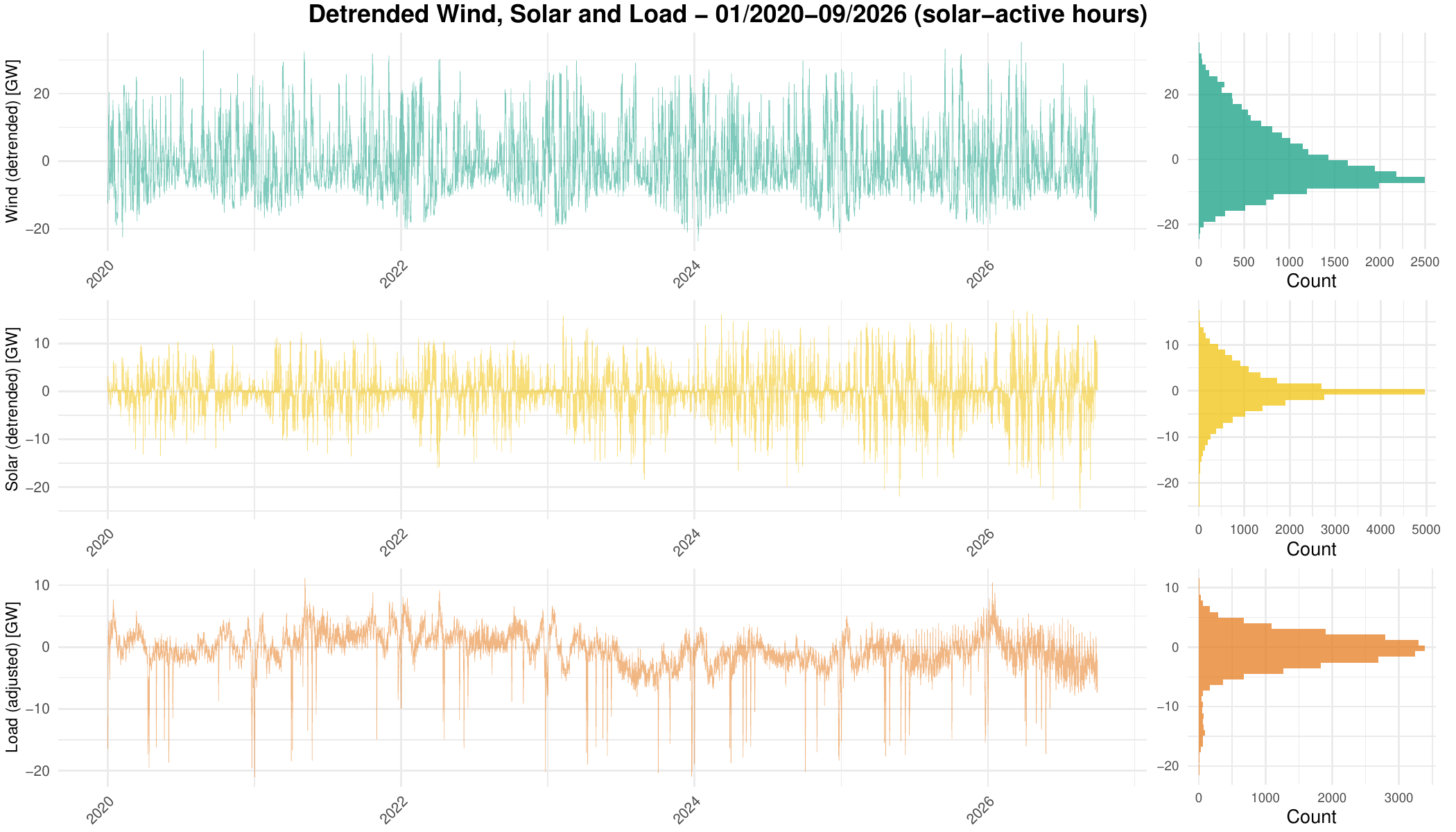}
  \caption{Adjusted wind and solar generation and adjusted load at the solar-active delivery hours after removing trend and seasonal components with GAMs (left), with histograms (right). Adjusted wind and solar generation enter the nonparametric part of model \eqref{eq:expert}, adjusted load enters linearly.}
  \label{fig:detrended_ts}
\end{figure}

Figure~\ref{fig:raw_ts} illustrates that the original day-ahead price and its fundamental drivers (day-ahead load, solar, wind) exhibit pronounced nonstationarities. Besides the clearly visible annual seasonality, daily cycles appear in load and renewables, and weekly cycles in the load. Additionally, the renewable series display an upward trend over time due to added wind and solar power installations. We therefore adjust the covariates for trend and seasonal variation before applying Algorithm~\ref{alg:TECC}. For each solar-active delivery hour, wind and solar forecasts are adjusted using Generalized Additive Models (GAMs) with smooth terms for the time trend and annual seasonality, together with their interaction. Load forecasts are adjusted for weekday and annual seasonality and their interaction. The resulting residuals enter model~\eqref{eq:expert}; month indicators additionally capture seasonal variation in prices. Figure~\ref{fig:detrended_ts} shows the adjusted series. 

For the adjusted generation series, augmented Dickey--Fuller tests reject the unit-root null at the 5\% level for every hour, supporting a stationarity assumption.

\subsubsection{Solar versus wind generation}

\begin{figure}[ht]
\centering
\includegraphics[width=\textwidth]
    {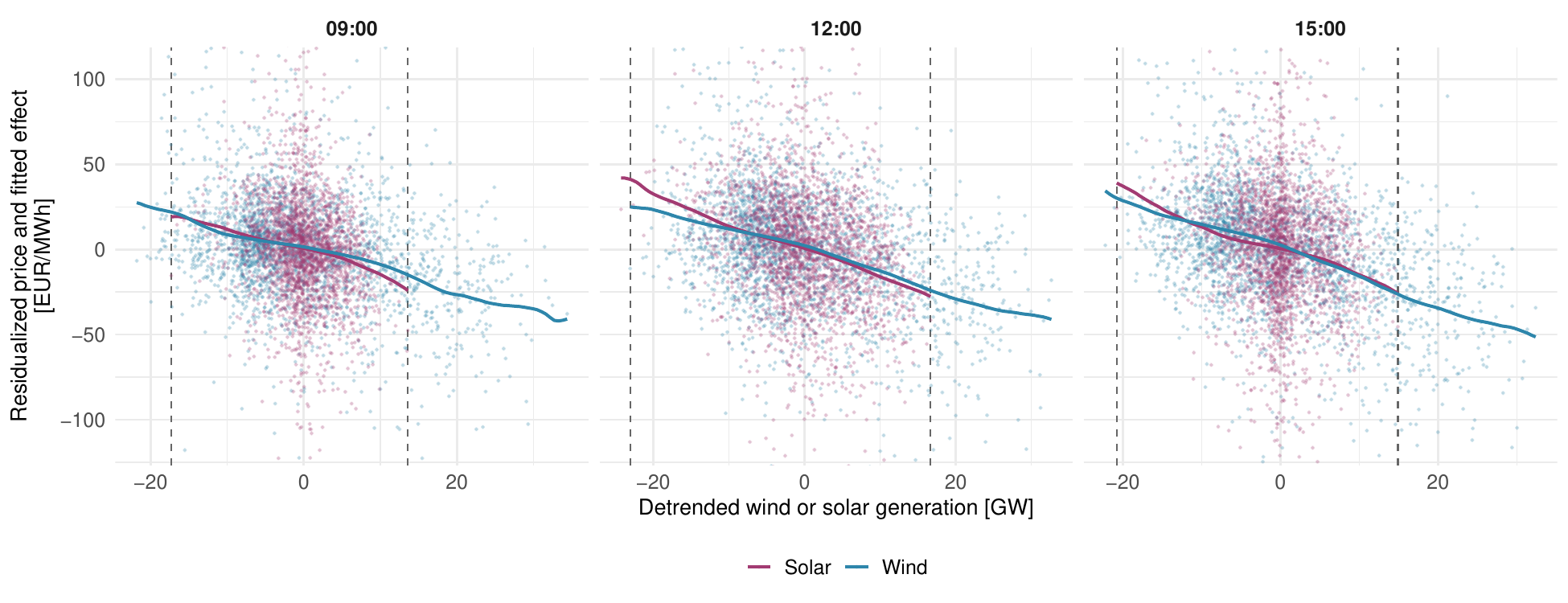}
\caption{Estimated wind and solar price effects in model~\eqref{eq:expert} at 09:00, 12:00 and 15:00, where other parametric effects have been profiled out as described in Algorithm \ref{alg:TECC}. Curves span their individual marginal supports; dashed vertical lines mark the boundaries of their common support. The scatter shows the price residuals after profiling out other parametric effects.}
\label{fig:wind_solar_motivating}
\end{figure}

Figure~\ref{fig:wind_solar_motivating} displays the estimated wind and
solar effects at 09:00, 12:00 and 15:00. Prices are first regressed on
the linear controls in model~\eqref{eq:expert}, including adjusted load,
by ordinary least squares. Smooth backfitting is then applied to the
resulting residuals using adjusted wind and solar generation, following
 Algorithm~\ref{alg:TECC}.

 The observation index \(i=1,\dots,n\) is distinct from the evaluation
index \(j=1,\dots,N\). Each component is fitted on its own marginal support. The test statistic and bootstrap process are evaluated on the equally spaced grid \(j=1,\dots,N\) for \(N=101\), obtained from the intersection of the marginal supports.
The two components use the same bandwidth, given by
\(c n^{-1/5}\) times the width of that intersection for \(c=1.2\). The block length is fixed at \(q=14\), so that each block covers two weekly cycles, with a gap of \(r=1\) day between blocks, and the number of bootstrap replications at \(B=1000\). The test was applied to German day-ahead prices (01/2020--09/2026).

\subsubsection{Results}
Table~\ref{tab:testresults_solar_wind} reports the resulting decisions
for the solar-active delivery hours. Under the implemented calibration, equality is rejected at the nominal 10\% level for 11:00 and 16:00. There are no rejections at the 5\% or 1\% level.

\begin{figure}[hbt]
  \centering

  \begin{minipage}{0.32\textwidth}
    \centering
    \includegraphics[width=\linewidth]
      {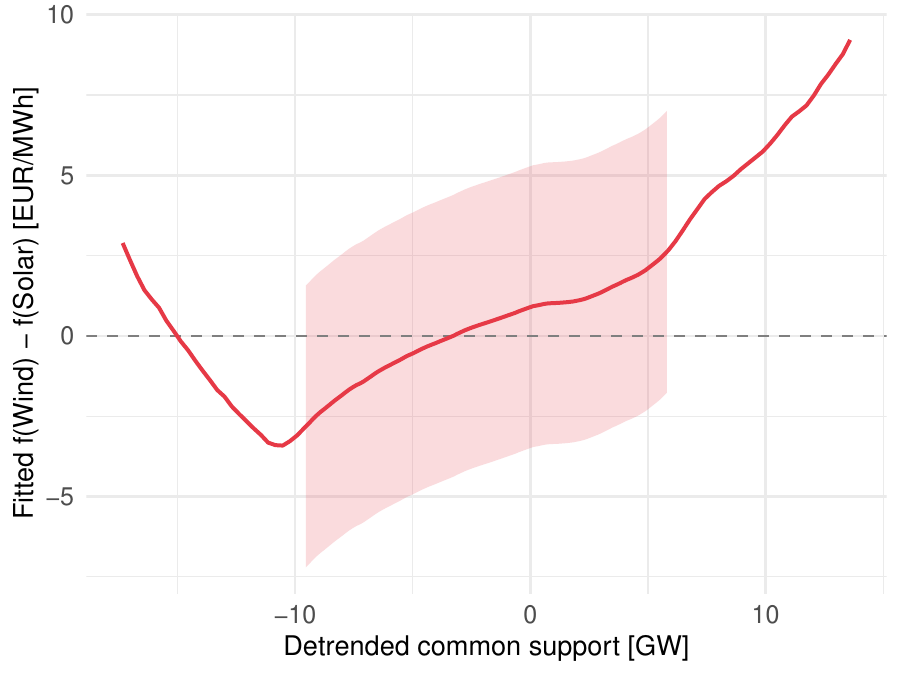}\\[-1mm]
    \scriptsize Wind vs.\ Solar (09:00)
  \end{minipage}\hfill
  \begin{minipage}{0.32\textwidth}
    \centering
    \includegraphics[width=\linewidth]
      {figures/wind_vs_solar/hour_12_functions.pdf}\\[-1mm]
    \scriptsize Wind vs.\ Solar (12:00)
  \end{minipage}\hfill
  \begin{minipage}{0.32\textwidth}
    \centering
    \includegraphics[width=\linewidth]
      {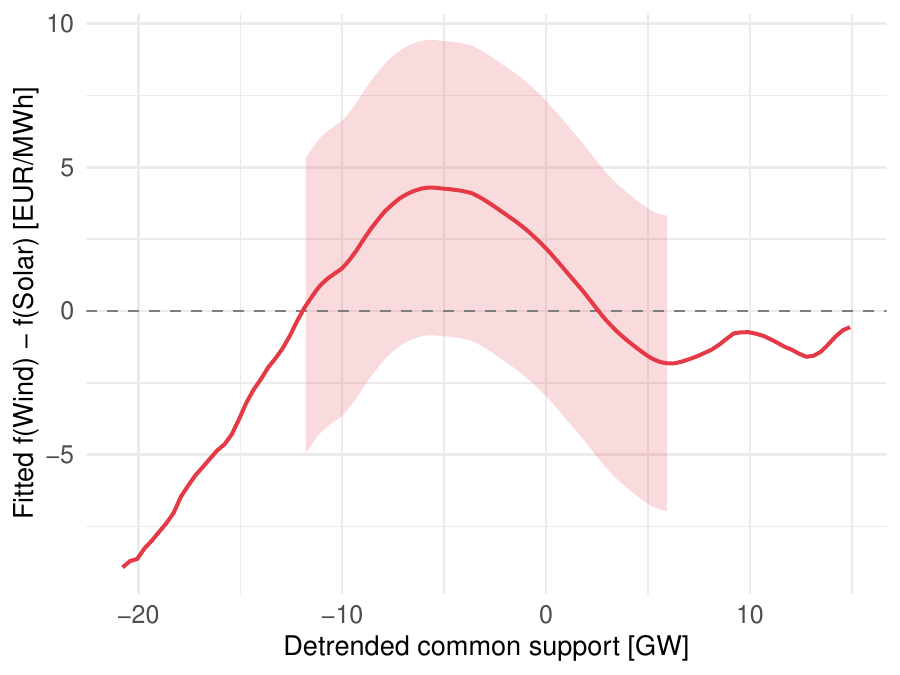}\\[-1mm]
    \scriptsize Wind vs.\ Solar (15:00)
  \end{minipage}

  \caption{Estimated Wind-minus-Solar price effects. The fitted difference spans the common support; the nominal 90\% simultaneous confidence band is restricted to the tested interval.}
  \label{fig:test_functions_combined}
\end{figure}

Figure~\ref{fig:test_functions_combined} displays the estimated
Wind-minus-Solar differences and nominal 90\% simultaneous confidence
bands for three selected hours.

\begin{table}[h]
  \centering
  \caption{Hypothesis test results for equality of the wind and solar
  price effects during solar-active delivery hours, with fixed
  bandwidth multiplier \(c=1.2\), block length \(q=14\), gap length \(r=1\), and \(B=1000\) bootstrap replications. R denotes rejection and
  -- denotes non-rejection at the stated nominal significance level.}
  \label{tab:testresults_solar_wind}
   \begin{tabular}{l|cccccccccc}
    \hline
    \textbf{Sig. Level}
    & \textbf{07} & \textbf{08} & \textbf{09} & \textbf{10}
    & \textbf{11} & \textbf{12} & \textbf{13}
    & \textbf{14} & \textbf{15} & \textbf{16} \\
    \hline
    10\% & -- & -- & -- & -- & R  & -- & -- & -- & -- & R  \\
    5\%  & -- & -- & -- & -- & -- & -- & -- & -- & -- & -- \\
    1\%  & -- & -- & -- & -- & -- & -- & -- & -- & -- & -- \\
    \hline
  \end{tabular}
\end{table}

\subsection{Application: Fetal size measures and birthweight}

\subsubsection{Motivation and data}
\begin{figure}[ht]
\centering
\includegraphics[width=8cm]{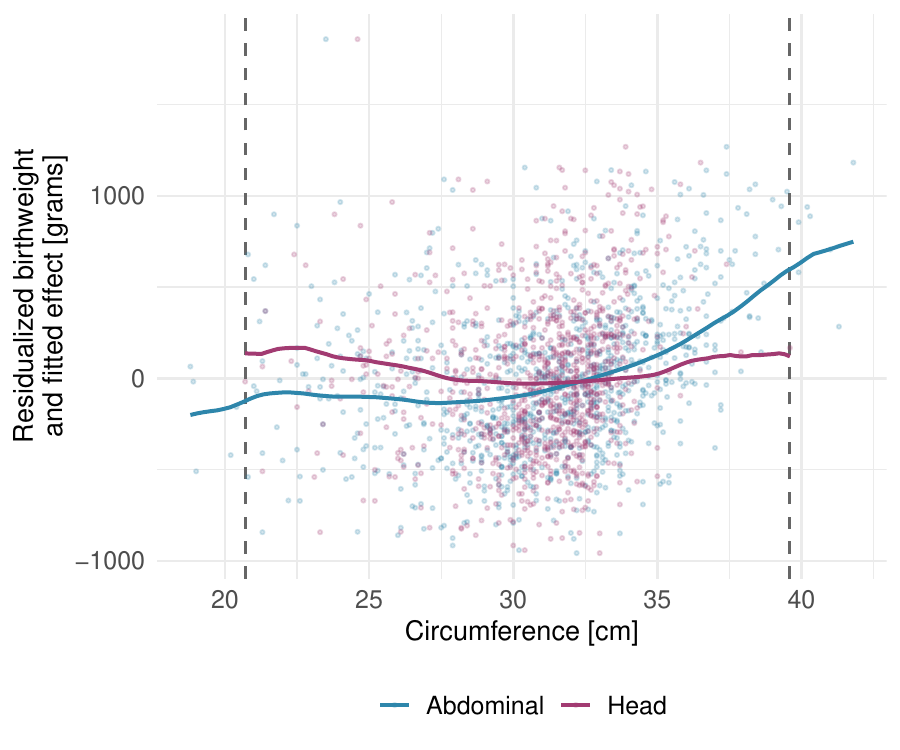}
\caption{Estimated effects of abdominal circumference (AC) and head circumference (HC) on birthweight on their individual support under model \eqref{eq:model_ultra} where other parametric effects have been profiled out as described in Algorithm \ref{alg:TECC}. Points show birthweight after effects have been profiled out, plotted against each circumference measure. Dashed vertical lines mark the boundaries of the observed common support.}
\label{fig:ultra_mot}
\end{figure}

Ultrasound biometry is important for predicting birthweight in late pregnancy.
A widely used linear prediction formula is the Spinnato equation 
\citep{Spinnato1988}, which models $\log_{10}(\mathrm{BW})$ as a linear combination of
head circumference (HC), abdominal circumference (AC), femur length (FL), their interaction,
and the number of days before delivery (DBD),
\begin{align}
   \log_{10}(\mathrm{BW})
   = &1.0009\!\left(1.326 + 0.0107\,\mathrm{HC} + 0.0438\,\mathrm{AC} + 0.158\,\mathrm{FL}
   - 0.00326\,\mathrm{AC}\times\mathrm{FL}\right) \\
   &+ 0.0043\,\mathrm{DBD}.
\end{align}
This formula, and subsequent variants, treat all biometric effects as linear or bilinear.
However, scatterplots in Figure \ref{fig:ultra_mot} of the \texttt{ultra} dataset\footnote{available in the 
\texttt{gamlss.data} package and originating from ultrasound
measurements of 1,038 births at the Royal Hospital for Women in Sydney, Australia
(2008--2013)} show potential nonlinearities across biometric ranges. Similar figures and assessments of non-linear effects in models of the type \eqref{eq:model_ultra} can be found in \citet{Stasinopoulos2024}.

Among the key fetal measurements AC, HC and FL available in the \texttt{ultra} dataset, the two circumference measures AC and HC are most conceptually similar, each serving as a proxy for overall fetal size. We therefore compare their centered associations with birthweight over the common range of circumference measurements.   As both effects are centered with respect to the distribution of their own measurement, the test compares them in shape and level (see footnote~\ref{fn:centering}).

\subsubsection{Model}

Let $Y_i$ denote the birthweight of fetus $i$.
Adapting the Spinnato-type specification and following the linear model proposed in \cite{Stasinopoulos2024}, but allowing for nonlinear effects in
abdominal and head circumference, we consider the Gaussian model
\begin{align}\label{eq:model_ultra}
  Y_i 
  = \beta_0
  &+ f_{\mathrm{AC}}(\mathrm{AC}_i)
  + f_{\mathrm{HC}}(\mathrm{HC}_i)
  + \beta_{\mathrm{FL}}\,\mathrm{FL}_i
  + \beta_{\mathrm{age}}\,\mathrm{age}_i
  + \beta_{\mathrm{DBD}}\,\mathrm{DBD}_i \\
  & + \beta_{1} z_{1i}
  + \beta_{2} z_{2i}
  + \beta_{3} z_{3i}
  + \varepsilon_i, \qquad
\varepsilon_i \sim N(0,\sigma^2).
\end{align}

Here $\mathrm{age}_i$ denotes maternal age, and $z_{1i},z_{2i},z_{3i}$ indicate one, two, and three or more previous births, respectively.

Birthweight is first regressed on FL, maternal age, DBD and the parity indicators, including an intercept, by ordinary least squares. Smooth backfitting is then applied to the resulting residuals using
AC and HC, both measured in centimeters. Each component is fitted on its individual observed marginal support. 

For the comparison, we restrict to the interior of the common support via the evaluation grid for the test statistic and bootstrap process.

The bandwidth multiplier is fixed at $c=0.7$. Treating births as independent cross-sectional observations, we use observation-level multipliers instead of the blocks of Algorithm~\ref{alg:TEC}, i.e.\ blocks of length $q=1$ without gaps ($r=0$), and $B=1000$ bootstrap replications.

\subsubsection{Results}
\begin{figure}[ht]
\centering
\includegraphics[width=8cm]{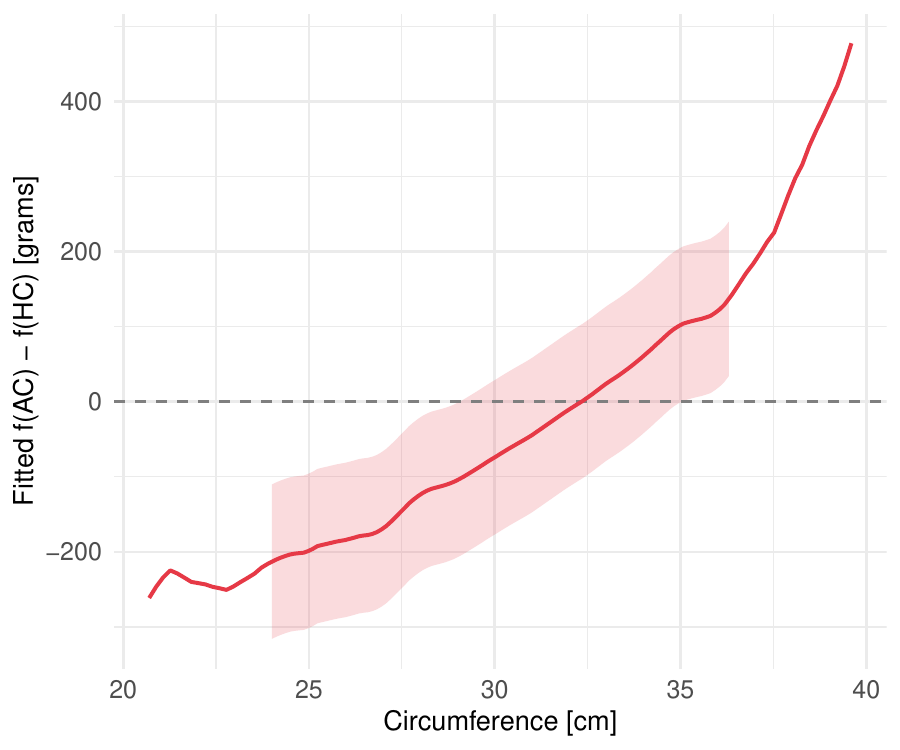}
\caption{Estimated AC-minus-HC association with birthweight in grams.
The fitted difference spans the common support; the nominal 90\% simultaneous confidence band is restricted to the tested interval.}
\label{fig:birth_weight}
\end{figure}

The null hypothesis of equal smooth effects for AC and HC is rejected at all three nominal significance
levels (10\%, 5\%, and 1\%). Additionally, Figure~\ref{fig:birth_weight} shows the estimated AC-minus-HC difference on the common support, together with a nominal 90\% simultaneous confidence band on the tested interior. The difference is significant mainly for small circumferences, between about 24 and 29\,cm, where the AC effect lies below the HC effect.

\section{Discussion and Conclusion}


Although we focus on the equality of two functions, the framework naturally extends to simultaneous confidence bands and tests for equality of weighted contrasts of multiple unknown functions. Such contrasts could, for example, compare one renewable energy source with a weighted combination of other generation technologies, or test scientifically specified linear restrictions among several dose-response functions. Further work could 
extend the framework to higher-dimensional contrast families. 

An important direction for further research is to establish comparable theoretical guarantees for generalized additive models. Such an extension would permit functional comparisons for non-Gaussian responses, including binary, count, and duration outcomes, and would considerably broaden the range of applications.

\bigskip

{\bf Acknowledgments.}  This work has been supported by the Deutsche Forschungsgemeinschaft
(DFG) TRR 391 Spatio-temporal Statistics for the Transition of Energy and Transport, project
number 520388526 (DFG).

\putbib[references]
\end{bibunit}

\newpage 
\appendix
\begin{bibunit}[spr-ims-nameyear]
\renewcommand{\thetheorem}{\Alph{section}.\arabic{theorem}}


\section{Proof of Theorem \ref{thm:IEC}}
\label{ap:ass}
\setcounter{equation}{0}
\renewcommand{\theassumption}{\Alph{section}.\arabic{assumption}}
\setcounter{assumption}{0}

We start stating five high level,  assumptions which are required in a proof of Theorem \ref{thm:IEC}. The first one is a precise formulation of \eqref{hol1a}.

\begin{assumption}
 There exists an increasing sequence of intervals ${A_n=[a_n, b_n]} \subset [0,1]$  with $a_n\to0$
and $b_n\to1$, 
    and  a sequence of functions $g_n: [0,1]\times[0,1]^2 \times\mathbb{R} \to \mathbb{R} $ such that the estimators defined by \eqref{eq:min}  satisfy 
\begin{align}
\label{hol1}
  &  \max_{j/N \in  A_n} \Big | \hat {f}_1(j/N) -   \hat {f}_2(j/N) -  ({f}_1(j/N) -    {f}_2(j/N))-n^{-1}\sum_{i=1}^n g_n(j/N, X_{i},   \varepsilon_i)\Big | = o_p\Big (\frac{Q_n}{\sqrt{\log N}} \Big ), 
\end{align}
where $N$ is the number of grid points $\{1/N, \ldots, (N-1)/N,1\}$, which  diverges to infinity as $n \to \infty$,  and  $Q_n$ is the stochastic scale with the following property: there exists   constants $0 < c_1 \leq c_2$ such that 
\begin{align}
 c_1 \leq  \min_{j/N\in A_n} \left|\mathrm{var} \Big  ({1 \over n} \sum_{i=1}^n g_n(j/N, X_{i},   \varepsilon_i) \Big )/Q_n^2\right|\leq \max_{j/N\in A_n} \left|\mathrm{var} \Big  ({1 \over n} \sum_{i=1}^n g_n(j/N, X_{i},   \varepsilon_i) \Big )/Q_n^2\right|\leq c_2 .
\end{align}
\label{ass:gn}
\end{assumption}

We continue  denoting the terms in the linear expansion 
 \eqref{hol1}  by 
 $Z_{i,j} = g_n(j/N, X_i, \varepsilon_i)$ as in Algorithm \ref{alg:IEC} and define for $q_n\in \mathbb N $,
\begin{align}
  \underline{\sigma}^2 (q) =  \min_{0\leq j \leq N, j/N \in A_n} \min_{1 \leq l \leq n-q} \mathrm{var} \Big (q^{-1/2} \sum_{i=l+1}^{l+q} Z_{ij} \Big ), \\ \bar{\sigma}^2(q) =  \max_{1\leq j \leq N, j/N \in A_n} \max_{1 \leq l \leq n-q} \mathrm{var} \Big (q^{-1/2} \sum_{i=l+1}^{l+q} Z_{ij} \Big ).
\end{align}
\begin{assumption}
    There exist   positive constants $c_1, C_1$ such that  for all $n \in \mathbb N$  
    \begin{align}
        c_1<\frac{\underline{\sigma}^2 (\lfloor n^{1/3}\rfloor)}{nQ_n^2}  \leq \frac{\bar{\sigma}^2 (\lfloor n^{1/3}\rfloor) \vee \bar{\sigma}^2 (\lfloor n^{1/6}\rfloor)}{nQ_n^2} < C_1.
    \end{align}
    \label{ass:var}
\end{assumption}
Assumption \ref{ass:var} ensures that every big block contains stochastic variation of the same order as the estimation error \(Q_n\), while neither the big nor the separating blocks have excessively large variance. The conditions \(r_n=o(q_n)\) and \(q_n=o(n)\) make the separating blocks asymptotically negligible while allowing the number of big blocks to diverge. 

\begin{assumption}[Dependence, centering, and envelope conditions]\label{ass:cck}
Let  
\[
 \mathbf Z_{i}=(Z_{i,1},\ldots,Z_{i,N})^\top,
 \qquad
 Z_{i,j}=g_n(j/N,X_i,\varepsilon_i),
\]
For each $n$, the triangular array $(\mathbf Z_{i,n})_{i=1}^n$ is strictly
stationary and satisfies the following conditions.
\begin{itemize}
\item[(1)] \emph{Centering:} $\E[Z_{i,j}]=0$ for every $i,j,n$.
\item[(2)] \emph{Envelope:} there is a positive constant $D_n \ge 1 $
such that
\[
 \max_{1\leq i\leq n,j/N\in A_n}|Z_{i,j}/(\sqrt{n}Q_n)| \leq {D_n}
 \qquad\text{almost surely}.
\]
\item[(3)] \emph{Absolute regularity:} writing
\[
 \beta(k):=\max_{1\leq \ell\leq n-k}
 \beta\!\left(
 \sigma(\mathbf Z_{1},\ldots, \mathbf Z_{\ell}),
 \sigma(\mathbf Z_{\ell+k},\ldots,\mathbf Z_{n})
 \right),
\]
the array is $\beta$-mixing and, there exist constants
$C>0$ and $c\in(0,1/4)$ such that
\[
 \max\left\{n^{2/3} \beta(\lfloor n^{1/6} \rfloor),
 n^{-1/6} \log^2(N)\right\}\leq Cn^{-c}.
\]
\item[(4)] \emph{High-dimensional moment/envelope rates:}
\[{D_n}
 \max\left\{
  n^{1/6} (\log (N n))^{7/2},
 n^{1/3}  \log^{5/2}N
 \right\}
 \leq Cn^{1/2-c}.
\]
\end{itemize}
\end{assumption}
Together with the normalized block-variance bounds in
Assumption~\ref{ass:var}, these are the high-level conditions used to apply
Theorems~E.1 and E.2 of \citet{chernozhukov2018} to the coordinatewise
maximum. No augmentation is required in Algorithm~\ref{alg:IEC}: only in the
proof, the identity
\[
 \max_{1\leq j\leq N}|v_j|
 =\max_{1\leq k\leq2N}(v_1,\ldots,v_N,-v_1,\ldots,-v_N)_k
\]
allows the one-sided theorem to be applied with $p_n=2N$. 
\begin{assumption}\label{ass:A4}
For a fixed \(a\ge2\), there exists a deterministic sequence \(\lambda_n>0\) and a sequence of events \(\mathcal E_n\in \mathcal F_n \). such that
\[
\max_{j/N\in A_n}
\mathbb E\!\left[
\left\{
\frac1n\sum_{i=1}^n
(\hat  Z_{i,j}-Z_{i,j})^2
\right\}^{a/2} \mathbf 1( \mathcal E_n)
\right]
\le \lambda_n^a,
\]
$ P( \mathcal E_n) \to 1$ and  $ N^{1/a}Q_n^{-1}n^{-1/3}\,
\lambda_n\log N\to0.$
\label{ass:esti}
\end{assumption}
Assumption \ref{ass:esti} ensures that replacing the unknown influence function $g_n$ and regression errors by their estimates does not affect the first-order bootstrap approximation.
\begin{assumption}[Stochastic equicontinuity between grid points]
\label{ass:equicontinuity}
Let
\[
 \mathcal G_n:=\{j/N:1\leq j\leq N,\ j/N\in A_n\}
\]
be the retained evaluation grid, and suppose that $\mathcal G_n$ is nonempty. \\
(i) Assume
\begin{align}
 \omega_n
 &:={}\sup_{x\in A_n}\min_{u\in\mathcal G_n}
 \left|\{\hat d(x)-d(x)\}-\{\hat d(u)-d(u)\}\right|,
\label{eq:stochastic-equicontinuity}\\
&Q_n^{-1}\omega_n\sqrt{\log N}\longrightarrow_p0.\notag
\end{align}
(ii) Under the fixed alternative, assume additionally that
$d=f_1-f_2$ is Lipschitz continuous on $[0,1]$ with a Lipschitz  constant $ L_d 
:= L_{d,n}:= \sup_{ t_1\neq t_2,t_1, t_2 \in [0,1]} |d(t_1) - d(t_2)|/|t_1 - t_2 | <\infty$ which  is bounded uniformly in  $n$,  and that $Q_n\sqrt{\log N}\longrightarrow0.
$ 
\end{assumption}
 In particular, $\omega_n=o_p(Q_n)$.  The stronger displayed rate makes the discretization error negligible after applying Gaussian anti-concentration to
the maximum over the grid.

\subsection{Proof of Theorem \ref{thm:IEC}}
\textbf{Proof of part (i):} 
Throughout the proof, we let \(B=B_n\to\infty\) as \(n\to\infty\).
In the rest of the proof, we will show that 

(a) under the null hypothesis, $
\mathbb P(T_n>c_{\alpha,B}^*)\to\alpha$ as $n\to \infty$,  \(B=B_n\to\infty\) as \(n\to\infty\).

(b) under every fixed alternative,
$\mathbb P(T_n>c_{\alpha,B}^*)\to 1 $  as $n\to \infty$,  \(B=B_n\to\infty\) as \(n\to\infty\).

\textbf{Proof of (a)}:
Define \begin{align}
{\mathbf Z}_i =  (Z_{ij}, j/N\in A_n)^{\top} = \left( g_n(j/N, X_i, \varepsilon_i), j/N\in A_n \right)^{\top}.\notag
\end{align}
According to Assumption \ref{ass:gn}, under the null hypothesis, we have
\begin{align}
      T_n = \max_{1 \leq j \leq N, j/N \in A_n}|  n^{-1} \sum_{i=1}^n Z_{i,j}| + o_p(\frac{Q_n}{\sqrt{\log N}}). \label{eq:approach1}
\end{align}
The Gaussian approximation can be derived by  considering the maximum of the mean of the high-dimensional vector ${\mathbf Z}_i$.

By Assumptions \ref{ass:gn} -- \ref{ass:cck} and  Theorem E.1 of \cite{chernozhukov2018} (Theorem E.1 is not for absolute values of the high-dimensional maximum, but we can augment the $\mathbf Z_i$ using $\mathbf U_i = (\mathbf Z_i^{\top}, -\mathbf Z_i^{\top})^{\top} $ and apply Theorem E.1, the result is equivalent to the form of \eqref{eq:GA0}), take $q \asymp n^{1/3}$, and $r \asymp n^{1/6}$, and  $m = \lfloor n/(q+r) \rfloor \asymp n^{2/3}$, therein 
 
there exists $C$ and $c$ only depending on $c_1$, $C_1$ and the constant \(c\) in Assumption \ref{ass:cck}  such that 
\begin{align}
   \sup_{t \in \mathbb R} |\P \Big (\max_{1 \leq j \leq N, j/N \in A_n}| Q_n^{-1} n^{-1} \sum_{i=1}^n Z_{i,j}| > t  \Big  ) - \P \Big  ( \max_{1 \leq j \leq N , j/N \in A_n } |\check Y_j|> t \Big  )| < C n^{-c},\label{eq:GA0}
\end{align}
where $\check{\mathbf Y} = (\check Y_1, \ldots, \check Y_N)^{\top}$ is centered normal random vector with covariance matrix $\E(\check{\mathbf Y}\check{\mathbf Y}^{\top}) = \frac{1}{nmqQ_n^2}\sum_{l=1}^m \E(\mathbf S_l \mathbf S_l^{\top})$, $\mathbf S_l = \sum_{i \in I_l} {\mathbf Z}_i$, $I_l = \{(l-1)(q+r)+1, \ldots, (l-1)(q+r)+q\}$, $l=1, \cdots, m$, $m = \lfloor n/(q+r) \rfloor $. 
We now use equation (S8.2) in Lemma~S1 of the
supplementary material of
\citet{Dette2021ConfidenceSF} to transfer \eqref{eq:GA0} from the maximum of the
leading term to the maximum of the estimation error. 
The variance bounds in Assumption~\ref{ass:var} verify the variance condition
of (S8.2).  Assumption~\ref{ass:gn} implies
\[
 \frac1{Q_n}\max_{j/N\in A_n}\left|
 \hat d(j/N)-d(j/N)-\frac1n\sum_{i=1}^nZ_{i,j}
 \right|=o_p\!\left(\frac1{\sqrt{\log N}}\right).
\]
Consequently, there exists a deterministic sequence $\eta_{1,n}\downarrow0$ such
that, on setting 
\[
 \delta_{1,n}:=\frac{\eta_{1,n}}{\sqrt{\log N}},
\]
we have
\[
 \P\!\left(\frac1{Q_n}\max_{j/N\in A_n}\left|
 \hat d(j/N)-d(j/N)-\frac1n\sum_{i=1}^nZ_{i,j}
 \right|>\delta_{1,n}\right)\to0,
 \qquad \delta_{1,n}\sqrt{\log N}=\eta_{1,n}\to0.
\]
Thus $\delta_{1,n}$ is only an auxiliary deterministic tolerance, not an
additional tuning parameter. Since the dimension is at most $N$, (S8.2) and
\eqref{eq:GA0} give
\begin{align}
 &\sup_{t\in\mathbb R}\left|
 \P\!\left(
 Q_n^{-1}T_n>t\right)
 -\P\!\left(\max_{1 \leq j \leq N, j/N\in A_n}|\check Y_j|>t\right)
 \right|\\
 &\quad\leq
 \sup_{t\in\mathbb R}\left|
 \P\!\left(
 Q_n^{-1}\max_{1 \leq j \leq N, j/N\in A_n}\left|\frac1n\sum_{i=1}^nZ_{i,j}\right|>t\right)
 -\P\!\left(\max_{1 \leq j \leq N, j/N\in A_n}|\check Y_j|>t\right)
 \right|
 \\&+\P\!\left(\frac1{Q_n}\max_{1 \leq j \leq N, j/N\in A_n}\left|
 \hat d(j/N)-d(j/N)-\frac1n\sum_{i=1}^nZ_{i,j}
 \right|>\delta_{1,n}\right)
 +C\delta_{1,n}\sqrt{1\vee\log(N/\delta_{1,n})}=o(1). \label{eq:gaussian_approximation_Tn}
\end{align}
Let $S_{l,j}$ denote the $j$-th element in $\mathbf S_{l}$. 
By Theorem E.2 of  \cite{chernozhukov2018}, there exist constants $C^{\prime}$ and $c^{\prime}$ such that with probability tending to one,
\begin{align}
     \sup_{t \in \mathbb R} \Big |\P \Big (\max_{1 \leq j \leq N, {j/N \in A_n}} \Big |Q_n^{-1}\sqrt\frac{1}{nmq}\sum_{l=1}^mR_l S_{l,j}\Big | > t \Big |\FF_n \Big ) - \P\Big ( \max_{1 \leq j \leq N, {j/N \in A_n}} \Big |\check Y_j\Big |> t\Big ) \Big | < C^{\prime} n^{-c^{\prime}}\label{eq:bootstrap0}
\end{align}

Using the inequality $\max_{j/N\in A_n} |Z_j|^l \leq \sum_{j/N\in A_n} |Z_j|^l$ and Assumption \ref{ass:esti}, we have

\begin{align}
&\mathbb E\!\left[
\max_{j/N\in A_n}
\left\{\frac1n\sum_{i=1}^n
(\hat  Z_{i,j}-Z_{i,j})^2\right\}^{a/2} \mathbf 1(\mathcal E_n)
\right] \le
\sum_{j/N\in A_n}
\mathbb E\!\left[
\left\{\frac1n\sum_{i=1}^n
(\hat  Z_{i,j}-Z_{i,j})^2\mathbf 1(\mathcal E_n) \right\}^{a/2}
\right]
\le N 
\lambda_n^a. ~~~~~~~~
\label{eq:A17}
\end{align}
 
Since $R_l$'s are $i.i.d.$ Gaussian, for $a \geq 2$, by the (conditional) Jensen inequality and conditional inequality for the concentration of the maximum of a Gaussian process (see Section 5.5 of \cite{boucheron2013concentration}), we have 
\[
\begin{aligned}
&  \E\left(\max_{1 \leq j \leq N , j/N \in A_n}  \left.|Q_n^{-1}\sqrt\frac{1}{nmq}\sum_{l=1}^mR_l (S_{l,j}-\hat S_{l,j})|^a \mathbf 1(\mathcal E_n) \right|\FF_n\right) \\&\leq \left|C_a Q_n^{-1}\sqrt\frac{\log N}{nmq}   \max_{1 \leq j \leq N, j/N \in A_n} \left[\sum_{l=1}^m (S_{l,j} - \hat S_{l,j})^2\right]^{1/2}\mathbf 1(\mathcal E_n) \right|^a. \\
&\leq
C_a
\left\{
    \frac{\sqrt{\log N}}{Q_n\sqrt m}
\right\}^{a}
\max_{j/N\in A_n}
\left\{
    \frac1n\sum_{i=1}^n
    |\hat  Z_{i,j}-Z_{i,j}|^2\mathbf 1(\mathcal E_n) 
\right\}^{a/2}\\
& = O_p\left(
C_aN
\left\{
Q_n^{-1}\sqrt{\frac{q}{n}}\,
\lambda_n\sqrt{\log N}
\right\}^{a} \right),\label{eq:A14}
\end{aligned}
\]
where the second inequality follows from Cauchy-–Schwarz within each block, and the last bound follows from \eqref{eq:A17}, Markov’s inequality, and \(m\asymp n/q_n\).
Combining Lemma S1 of \cite{Dette2021ConfidenceSF} with \eqref{eq:bootstrap0} and \eqref{eq:A17}, we obtain, with probability tending to one,
\begin{align}
\nonumber
     &\sup_{t \in \mathbb R}  \Big |\P \Big  (\max_{1 \leq j \leq N, j/N \in A_n}  \Big  |Q_n^{-1}\sqrt\frac{1}{nmq}\sum_{l=1}^mR_l S_{l,j}  \Big | > t  \Big  |\FF_n \Big  )  \\
     &  \nonumber  ~~~~~~~~~~~~~~~~~~~~~~~~~~~~~~~~~~~~~~~~~~~~- \P  \Big  (\max_{1 \leq j \leq N, j/N \in A_n} Q_n^{-1}\sqrt\frac{1}{nmq}\sum_{l=1}^m R_l \hat S_{l,j} > t \Big  |\FF_n  \Big  )|\\ 
     \nonumber
     & \leq \P  \Big  (\max_{1 \leq j \leq N,  j/N \in A_n}|Q_n^{-1}\sqrt\frac{1}{nmq}\sum_{l=1}^mR_l (S_{l,j}-\hat S_{l,j})  \Big  | \mathbf 1(\mathcal E_n) > \delta |\FF_n  \Big  )  \\
     &  \nonumber  ~~~~~~~~~~~~~~~~~~~~~~~~~~~~~~~~~~~~~~~~~~~~- + 2C^{\prime} n^{-c^{\prime}}+\mathbf 1(\mathcal E_n^c) + C\delta \sqrt{1 \vee \log(N/\delta)}\\
     \nonumber
     & = O_p(\delta^{-a} N \{ \sqrt{\log N} Q_n^{-1} n^{-1/2} q^{1/2} \lambda_{n}\}^a) + o_p(1) + O(\delta \sqrt{1 \vee \log(N/\delta)})\\ 
     & = O_p((\alpha_n \log N)^{a/2}+(\alpha_n \log N)^{1/2}+ (\alpha_n |\log \alpha_n|)^{1/2})+o_p(1)\label{eq:bootstrapres0}, 
\end{align}
where $\alpha_n = N^{1/a}Q_n^{-1} n^{-1/2} q^{1/2} \lambda_{n} $, $C$ is a positive constant that is sufficiently large. In the second inequality, the $o_p(1)$ term does not depend on $\delta$; in the last equality, we take $\delta = \alpha_n^{1/2}$.

Since \(B=B_n\to\infty\), conditional on \(\mathcal F_n\) the bootstrap
replicates are i.i.d., and the conditional Dvoretzky--Kiefer--Wolfowitz
inequality yields
\[
\sup_{t\in\mathbb R}
\left|
\frac1{B_n}\sum_{r=1}^{B_n}
\mathbf 1\{Q_n^{-1}T_{\mathrm{boot}}^{(r)}\le t\}
-
\mathbb P(Q_n^{-1}T_{\mathrm{boot}}\le t\mid\mathcal F_n)
\right|
=o_p(1).
\]
Combining this with \eqref{eq:bootstrap0} and \eqref{eq:bootstrapres0}, there exists a deterministic
sequence \(\eta_{2,n}\downarrow0\) such that
\[
\mathbb P\left(
\sup_{t\in\mathbb R}
\left|
\frac{1}{B}\sum_{r=1}^{B}
\mathbf 1\{Q_n^{-1}T_{\mathrm{boot}}^{(r)}\le t\}
-
\mathbb P\left(\max_{j/N\in A_n}|\check Y_j|\le t\right)
\right|>\eta_{2,n}
\right)\longrightarrow0.
\]
Define the deterministic Gaussian quantiles
\[
q_n^\pm
:=
\inf\left\{
t\in\mathbb R:
\mathbb P\left(\max_{j/N\in A_n}|\check Y_j|\le t\right)
\ge 1-\alpha\pm2\eta_{2,n}
\right\}.
\]
The Gaussian maximum has a continuous distribution by the
coordinate variance lower bound in Assumption \ref{ass:var}. Thus, by the
definition of the empirical bootstrap quantile,
\begin{align}
    \mathbb P\left(
q_n^-\le Q_n^{-1}c_{\alpha,B}^{*}\le q_n^+
\right)\longrightarrow 1. \label{eq:quantilebound}
\end{align}
Consequently,
\begin{align*}
\mathbb P(Q_n^{-1}T_n>q_n^+)-o(1)
&\le \mathbb P(T_n>c_{\alpha,B}^{*})\le \mathbb P(Q_n^{-1}T_n>q_n^-)+o(1).
\end{align*}
The uniform Gaussian approximation \eqref{eq:gaussian_approximation_Tn} implies
\[
\mathbb P(Q_n^{-1}T_n>q_n^\pm)
=
\mathbb P\left(
\max_{j/N\in A_n}|\check Y_j|>q_n^\pm
\right)+o(1)
=
\alpha\mp2\eta_{2,n}+o(1).
\]
Since $\eta_{2,n}\to0$, we obtain $
\mathbb P(T_n>c_{\alpha,B}^{*}) \to  \alpha $
as ${n\to \infty} $ and ${B=B_n\to \infty}$
\medskip


\textbf{Proof of part (b).}
Under a fixed alternative, let
\[
\Delta:=\|d\|_\infty
=\sup_{x\in[0,1]}|f_1(x)-f_2(x)|>0.
\]
Since $A_n=[a_n,b_n]$ expands to $[0,1]$ and $d$ is continuous,
\[
\sup_{x\in A_n}|d(x)|\longrightarrow\Delta.
\]
Moreover, the Lipschitz continuity of $d$ and $N\to\infty$ imply
\[
0\le
\sup_{x\in A_n}|d(x)|
-\max_{j/N\in A_n}|d(j/N)|
\le\frac{L_d}{N}\longrightarrow0.
\]

The Gaussian approximation for the centered estimation error \eqref{eq:GA0},
together with the Gaussian maximal bound and Assumption \ref{ass:equicontinuity}(ii),
gives
\[
\max_{j/N\in A_n}
|\hat  d(j/N)-d(j/N)|
=
O_p\left(Q_n\sqrt{\log N}\right)
=o_p(1).
\]
Consequently, by the reverse triangle inequality,
\[
\left|
T_n-\max_{j/N\in A_n}|d(j/N)|
\right|
\le
\max_{j/N\in A_n}
|\hat  d(j/N)-d(j/N)|
=o_p(1),
\]
and hence $T_n\to_p\Delta$.

The derivation of \eqref{eq:quantilebound}  does not use the null hypothesis and therefore remains valid under a fixed alternative.
This gives 
\[
\mathbb P\left(
q_n^-\le Q_n^{-1}c_{\alpha,B}^{*}\le q_n^+
\right)\longrightarrow1.
\]
Since $\eta_{2,n}\to0$, the probability level
$1-\alpha+2\eta_{2,n}$ is bounded away from one.
The Gaussian maximal bound and the coordinate variance upper
bound in Assumption \ref{ass:var} therefore imply
\[
q_n^+=O\left(\sqrt{\log N}\right).
\]
Thus, by Assumption \ref{ass:equicontinuity}(ii),
\[
Q_nq_n^+
=O\left(Q_n\sqrt{\log N}\right)\longrightarrow0,
\]
which, together with the quantile brackets \eqref{eq:quantilebound}, yields
$c_{\alpha,B}^{*}\to_p0$.

Finally,
\[
\mathbb P(T_n>c_{\alpha,B}^{*})
\ge
1-
\mathbb P\left(|T_n-\Delta|\ge\frac{\Delta}{2}\right)
-
\mathbb P\left(c_{\alpha,B}^{*}\ge\frac{\Delta}{2}\right)
\longrightarrow1.
\]
This proves consistency against every fixed alternative satisfying
the stated assumptions.
 \medskip 
 
\textbf{Proof of part (ii).}

Applying the Gaussian approximation to the centered estimation
error as in \eqref{eq:GA0} gives
\[
\sup_{t\in\mathbb R}
\left|
\mathbb P\left(
Q_n^{-1}\max_{j/N\in A_n}
|\hat  d(j/N)-d(j/N)|\le t
\right)
-
\mathbb P\left(
\max_{j/N\in A_n}|\check Y_j|\le t
\right)
\right|=o(1).
\]
This approximation does not require the null hypothesis.
Recall $\eta_{2,n}$ and $q_n^\pm$ in the proof of part (i).
By Assumption ~\ref{ass:equicontinuity} and the reverse triangle inequality,
\[
0\le
\sup_{x\in A_n}|\hat  d(x)-d(x)|
-
\max_{j/N\in A_n}|\hat  d(j/N)-d(j/N)|
\le\omega_n.
\]
Choose a deterministic sequence $\delta_{2,n}\downarrow0$ such that
\begin{align}
    \delta_{2,n}\sqrt{\log N}\longrightarrow0,
\qquad
\mathbb P(\omega_n>\delta_{2,n}Q_n)\longrightarrow0. \label{eq:contibound}
\end{align}
Combining \eqref{eq:quantilebound} and \eqref{eq:contibound} gives
\begin{align*}
&\mathbb P\left(
Q_n^{-1}\max_{j/N\in A_n}
|\hat  d(j/N)-d(j/N)|
\le q_n^--\delta_{2,n}
\right)-o(1)\\
&\qquad\le
\mathbb P\left(
\sup_{x\in A_n}|\hat  d(x)-d(x)|
\le c_{\alpha,B}^{*}
\right)\\
&\qquad\le
\mathbb P\left(
Q_n^{-1}\max_{j/N\in A_n}
|\hat  d(j/N)-d(j/N)|
\le q_n^+
\right)+o(1).
\end{align*}
Since $q_n^\pm$ and $\delta_{2,n}$ are deterministic, the uniform
Gaussian approximation applies to both bounding probabilities.
Moreover, Gaussian anti-concentration and the coordinate variance
bounds in Assumption \ref{ass:var} imply
\[
\mathbb P\left(
q_n^--\delta_{2,n}
<
\max_{j/N\in A_n}|\check Y_j|
\le q_n^-
\right)
\le C\delta_{2,n}\sqrt{\log(2N)}
=o(1).
\]
Therefore,
\begin{align*}
\mathbb P\left(
Q_n^{-1}\max_{j/N\in A_n}
|\hat  d(j/N)-d(j/N)|
\le q_n^--\delta_{2,n}
\right)
&=1-\alpha-2\eta_{2,n}+o(1),\\
\mathbb P\left(
Q_n^{-1}\max_{j/N\in A_n}
|\hat  d(j/N)-d(j/N)|
\le q_n^+
\right)
&=1-\alpha+2\eta_{2,n}+o(1).
\end{align*}
As $\eta_{2,n}\to0$, the preceding inequalities yield
\[
\mathbb P(d\in C_{n,1-\alpha})
=   
\mathbb P\Big (
\sup_{x\in A_n}|\hat  d(x)-d(x)|
\le c_{\alpha,B}^{*}
\Big)
 \to  1-\alpha,
\]
as  $n \to \infty$, $B=B_n \to \infty$.

\section{Proof of Theorem \ref{thm:TEC}} 
\setcounter{equation}{0}
\renewcommand{\theassumption}{\Alph{section}.\arabic{assumption}}
\setcounter{assumption}{0}
It suffices to verify Assumptions \ref{ass:gn} - \ref{ass:equicontinuity} of Theorem \ref{thm:IEC}. For a real-valued function $g$ defined on a set $A$, write $\|g\|_{\infty,A}:=\sup_{x\in A}|g(x)|$. When the domain is clear, we abbreviate this as $\|g\|_\infty$.

\textbf{Proof of Assumption \ref{ass:gn} with $Q_n \asymp n^{-2/5}$.}

Under Assumption \ref{ass:sbf}, $\alpha(i) \leq \beta(i) \leq A \chi^{i}$, then  for $k=1,2$, $\delta \in (0,1)$, we have 
    \begin{eqnarray*}
       \sum_{i=1}^{\infty} i^{\alpha} \{\alpha(i)\}^{1-2/v} < \infty,& \ \text{for some} \ 2 < v \leq \theta, a > 1-2/v&\\
        c_n = \{n \log n (\log \log n)^{1+\delta}\}^{1/\theta},   r_1(n)=\{nh^k/(c_j \log n)\}^{1/2} \to \infty,&  \ r_2(n)=(nh^k/\log n)^{1/2} \to \infty&\\
        \sum_{j=1}^{\infty }(jL_1(j)/r_1(j))\{jc_j^2/(h^k \log j)\}^{1/4} \alpha\{r_1(j)\}<\infty,& L_1(j) = \{j c_j^2/(h^{k+2} \log j)\}^{k/2} &\\
        \sum_{j=1}^{\infty }(jL_2(j)/r_2(j))\{j/(h^k \log j)\}^{1/4} \alpha\{r_2(j)\}<\infty,& L_2(j) = \{j/(h^{k+2} \log j)\}^{k/2}. &
    \end{eqnarray*}
Therefore, (B6) and (B7) of  Theorem 4 of \cite{mammen1999} can be satisfied. Assumption \ref{ass:sbf} also makes sure that (1)-(B5) of Theorem 4 of \cite{mammen1999} are satisfied. 
Then, after a careful investigation of the proof of Theorem 4 of \cite{mammen1999} (see also \ref{sec:note}) , uniformly for $x \in A_n$, from the result (23) of Theorem 4 of \cite{mammen1999}, 
 we have \begin{align}
\hat f_j\left(x\right)= & f_j\left(x\right)+h^2  \phi_2 \Delta_j +\left[\frac{1}{n} \sum_{i=1}^n K_{h}\left(x, X_{i,j}\right)\right]^{-1} \frac{1}{n} \sum_{i=1}^n K_{h}\left(x, X_{i,j}\right) \varepsilon_i+O_p\left({n^{-1/2}\log n}\right), \label{eq:backfitf}
\end{align}
where $\phi_2 = \int u^2K(u) du=0$, $\Delta_j = p_j^{-1}(x)\sum_{i=1}^2 \int \left[\frac{\partial p(x)}{\partial x_i} m^{\prime}_i(x_i) + \frac{1}{2} p(x)m^{\prime \prime}_i(x_i)\right]  d x_{-j}$, where $x_i$ denotes the value for the $i$-th coordinate, $x_{-j}$ denote the coordinates excluding $j$, $p(x)$ is the joint density of $(X_{i,1}, X_{i,2})^{\top}$, and $p_j(x) = \int p(x) d x_{-j}$ are the marginal densities of $X_{i,j}$, $j=1,2$.  Recall that  $$\hat p_k(j/N) = \frac{1}{n}\sum_{i=1}^n K_h(j/N, X_{i,k} ),\ k = 1,2. $$
Then, it follows from \eqref{eq:backfitf} that 
\begin{align}
   & \max_{j/N \in A_n} |\hat f_1(j/N) - \hat f_2(j/N)- (f_1(j/N) -  f_2(j/N))\\&-n^{-1} \sum_{i=1}^n \left\{\hat p_1^{-1}(j/N) K_h(j/N, X_{i,1}) -\hat p_2^{-1}(j/N) K_h(j/N, X_{i,2}) \right\} \varepsilon_i |=
 O_p(\LJ{n^{-1/2}\log n}).\label{eq:suprema}
\end{align}

Define \begin{align}
{\mathbf Z}_i =  (Z_{ij}, j/N\in A_n)^{\top} = \left( \left[ p_1^{-1}(j/N)  K_h(j/N, X_{i,1}) - p_2^{-1}(j/N) K_h(j/N, X_{i,2}) \right]  \varepsilon_i, j/N\in A_n \right)^{\top}.\notag
\end{align}

 By (104) of \cite{mammen1999} and Lemma 3 of \cite{masryuniform1996}, under the condition of $|\varepsilon_i| < D$ we have 
\begin{align}
    &\sup_{x \in A_n}  \left| n^{-1} \sum_{i=1}^n \left\{(\hat p_1^{-1}(x) -  p_1^{-1}(x) ) K_h(x, X_{i,1}) - (\hat p_2^{-1}(x) -  p_2^{-1}(x) )  K_h(x, X_{i,2}) \right\} \varepsilon_i \right|\\ 
    & \leq \sup_{x \in A_n}  |\hat p_1^{-1}(x) -  p_1^{-1}(x) | \left| n^{-1} \sum_{i=1}^n  K_h(x, X_{i,1})\varepsilon_i \right|+\sup_{x \in A_n}  |\hat p_2^{-1}(x) -  p_2^{-1}(x) | \left| n^{-1} \sum_{i=1}^n  K_h(x, X_{i,2})\varepsilon_i \right|\\
    & = O_p((\log n)  n^{-4/5}).\label{eq:suprema1}
\end{align}
 Combining \eqref{eq:suprema} and \eqref{eq:suprema1}, under the condition $h = c n^{-1/5}$ for a positive constant $c$, we have
\begin{align}
 & \max_{j/N \in A_n} |\hat f_1(j/N) - \hat f_2(j/N)- (f_1(j/N) -  f_2(j/N))- n^{-1}\sum_{i=1}^n Z_{ij} | = o_p(n^{-2/5}/\sqrt{\log N}) .\label{eq:approach}
\end{align}
For the variance condition, note that for every integer block length $q$, $q \to \infty$ as $n \to \infty$, 
\begin{align}
    & \mathrm{var} \Big (q^{-1/2} \sum_{i =l+1}^{l+q}  Z_{ij}  \Big) \\ &=   \mathrm{var} \Big (q^{-1/2}  \sum_{i =l+1}^{l+q} p_1^{-1}(j/N)  K_h(j/N, X_{i,1})\varepsilon_i  \Big ) + \mathrm{var} \Big (q^{-1/2} \sum_{i =l+1}^{l+q}   p_2^{-1}(j/N)  K_h(j/N, X_{i,2})\varepsilon_i  \Big)\\ &-2\mathrm{cov} \Big (q^{-1/2} \sum_{i =l+1}^{l+q}   p_1^{-1}(j/N)  K_h(j/N, X_{i,1})\varepsilon_i, q^{-1/2}   \sum_{i =l+1}^{l+q}  p_2^{-1}(j/N)  K_h(j/N, X_{i,2})\varepsilon_i  \Big). \label{eq:decompose}
\end{align}
Following the proof of Theorem~2 and the argument leading
to equation~(3.16) of \cite{MASRY199681}, and using the
uniform continuity of $p_k$ and $\sigma_{kk}$ together
with the covariance bound \eqref{eq:covbound} established
below, we obtain
\begin{align}
   h \mathrm{var}  \Big (q^{-1/2} \sum_{i =l+1}^{l+q}  p_k^{-1}(j/N)  K_h(j/N, X_{i,k})\varepsilon_i  \Big) \to p_k^{-1}(j/N) \sigma_{kk}(j/N) \int_{-1}^1  K^2(u) du \label{eq:cov1}
\end{align}
uniformly over $j/N\in A_n$, $1\leq q\leq n$ and
$0\leq l\leq n-q$.
We next investigate the covariance term in \eqref{eq:decompose}. By Assumption \ref{ass:GA}(3),
\[
\mathbb E\{K_h(j/N,X_{i,k})\varepsilon_i\}=0,
\qquad k=1,2.
\]
Boundedness of the errors, of the joint density of
$(X_{i,1},X_{i,2})$,   and of the  absolute kernel function therefore gives
\[
\begin{aligned}
&\sup_{j/N\in A_n}
\left|
\mathrm{cov}\left(
K_h(j/N,X_{i,1})\varepsilon_i,\,
K_h(j/N,X_{i,2})\varepsilon_i
\right)
\right|\le
C\sup_{j/N\in A_n}
\int_0^1\int_0^1
|K_h(j/N,u)K_h(j/N,v)|\,du\,dv
\le C.
\end{aligned}
\]
Here we use the uniformly bounded absolute kernel mass.
The same argument, using the uniformly bounded joint
densities at nonzero time lags, gives, for $s\ge1$ and
$k,m\in\{1,2\}$,
\[
\sup_{j/N\in A_n}
\left|
\mathrm{cov}\left(
K_h(j/N,X_{i,k})\varepsilon_i,\,
K_h(j/N,X_{i+s,m})\varepsilon_{i+s}
\right)
\right|
\le C. \label{eq:bd}
\]

Moreover, By  Theorem 1.1 of \cite{Rio1993} 
together with $\alpha(s)\le\beta(s)$ and
\[
\sup_{j/N\in A_n}
|K_h(j/N,X_{i,k})\varepsilon_i|
\le Ch^{-1}, 
\]
yields
\begin{align}
  \sup_{j/N\in A_n}
\left|
\mathrm{cov}\left(
K_h(j/N,X_{i,k})\varepsilon_i,\,
K_h(j/N,X_{i+s,m})\varepsilon_{i+s}
\right)
\right|
\le Ch^{-2}\beta(s).\label{eq:geo}  
\end{align}
Combining the preceding bound and \eqref{eq:geo} gives
\begin{align}
\sup_{j/N\in A_n}
\left|
\mathrm{cov}\left(
K_h(j/N,X_{i,k})\varepsilon_i,\,
K_h(j/N,X_{i+s,m})\varepsilon_{i+s}
\right)
\right|
\le C\min\{1,h^{-2}\beta(s)\}. \label{eq:covbound}
\end{align}

By stationarity and bilinearity of covariance,
\begin{align}
&h\,\mathrm{cov}\left(
q^{-1/2}\sum_{i=l+1}^{l+q}
p_1^{-1}(j/N)K_h(j/N,X_{i,1})\varepsilon_i,\,
q^{-1/2}\sum_{i=l+1}^{l+q}
p_2^{-1}(j/N)K_h(j/N,X_{i,2})\varepsilon_i
\right)\\
&=\frac{h}{p_1(j/N)p_2(j/N)}
\Bigg[
\mathrm{cov}\left(
K_h(j/N,X_{1,1})\varepsilon_1,\,
K_h(j/N,X_{1,2})\varepsilon_1
\right)\\
&\qquad+
\sum_{s=1}^{q-1}\left(1-\frac{s}{q}\right)
\Big\{
\mathrm{cov}\left(
K_h(j/N,X_{1,1})\varepsilon_1,\,
K_h(j/N,X_{1+s,2})\varepsilon_{1+s}
\right)\\
&\hspace{45mm}+
\mathrm{cov}\left(
K_h(j/N,X_{1,2})\varepsilon_1,\,
K_h(j/N,X_{1+s,1})\varepsilon_{1+s}
\right)
\Big\}
\Bigg].
\end{align}
Consequently, together with \eqref{eq:covbound}
\begin{align}
&\max_{j/N\in A_n}\max_{0\le l\le n-q}
h\Bigg|
\mathrm{cov}\left(
q^{-1/2}\sum_{i=l+1}^{l+q}
p_1^{-1}(j/N)K_h(j/N,X_{i,1})\varepsilon_i,\,
q^{-1/2}\sum_{i=l+1}^{l+q}
p_2^{-1}(j/N)K_h(j/N,X_{i,2})\varepsilon_i
\right)
\Bigg| \notag\\
&\qquad=
O\!\left[h\{1+\log(1/h)\}\right]
=o(1).
\label{eq:cov2}
\end{align}
Combining \eqref{eq:decompose}, \eqref{eq:cov1} and \eqref{eq:cov2},  we have 
\begin{align}
    &\max_{j /N \in A_n} \max_{0 \leq l \leq n-q} |\mathrm{var}(h^{1/2} q^{-1/2}\sum_{i=l+1}^{l+q} Z_{ij}) \notag \\ &- (p_1^{-1}(j/N) \sigma_{11}(j/N) \int K^2(u) du + p_2^{-1}(j/N) \sigma_{22}(j/N) \int K^2(u) du) | = o(1).\label{eq:varbig}
\end{align}
Similarly, applying to the case where the block size is $n$, \begin{align}
    &\max_{j /N \in A_n} |\mathrm{var}(h^{1/2} n^{-1/2}\sum_{i =1}^n Z_{ij}) \notag \\ &- (p_1^{-1}(j/N) \sigma_{11}(j/N) \int K^2(u) du + p_2^{-1}(j/N) \sigma_{22}(j/N) \int K^2(u) du) | = o(1).\label{eq:varbig1}
\end{align} 
Therefore, by  \eqref{eq:varbig1} and (2) of Assumption \ref{ass:GA}, there exists positive constants $c_0$ and $C_0$ such that 
\begin{align}
    c_0 \leq \min_{j /N \in A_n} \mathrm{var}(h^{1/2} n^{-1/2}\sum_{i =1}^{n} Z_{ij}) \leq \max_{j /N \in A_n} \mathrm{var}(h^{1/2} n^{-1/2}\sum_{i =1}^{n} Z_{ij})  \leq C_0. \label{eq:varianceg}
\end{align}
Finally, Assumption \ref{ass:gn} is proved by $Q_n \asymp h^2 \asymp (nh)^{-1/2}$ and  \eqref{eq:varianceg}. 
\medskip

\textbf{Proof of Assumption \ref{ass:var}.}
Therefore, by \eqref{eq:varbig} and similar arguments, along with (2) of Assumption \ref{ass:GA}, there exists positive constants $c_1$ and $C_1$ such that 
\begin{align}
    c_1 \leq \min_{j /N \in A_n} \min_{0 \leq l \leq n-q}\mathrm{var}(h^{1/2} q^{-1/2}\sum_{i =l+1}^{l+q} Z_{ij}) \leq \max_{j /N \in A_n} \max_{0 \leq l \leq n-q}\mathrm{var}(h^{1/2} q^{-1/2}\sum_{i =l+1}^{l+q} Z_{ij})  \leq C_1, \notag
\end{align}
and 
\begin{align}
    \max_{j /N \in A_n} \max_{0 \leq l \leq n-r}\mathrm{var}(h^{1/2} r^{-1/2}\sum_{i =l+1}^{l+r} Z_{ij})  \leq C_1.\notag
\end{align}
\textbf{Proof of Assumption \ref{ass:cck}}: Condition (1) follows directly from Assumption~\ref{ass:GA}(3).  For condition (2), recall that $
Z_{i,j}=\left\{p_1^{-1}(j/N)K_h(j/N,X_{i,1})
-p_2^{-1}(j/N)K_h(j/N,X_{i,2})
\right\}\varepsilon_i . $
Since the marginal densities are bounded away from zero, 
$\varepsilon_i$ is bounded by Assumption~\ref{ass:GA}(1), and $K$ is bounded,
\[
\max_{1\le i\le n,\,j/N\in A_n}|Z_{i,j}|
\le C h^{-1}.
\]
Moreover, $Q_n\asymp n^{-2/5}$ and $h\asymp n^{-1/5}$, which implies $ \frac{h^{-1}}{\sqrt n\,Q_n}\asymp n^{1/10}.$
Thus condition (2) of Assumption \ref{ass:cck} holds with
$D_n=Cn^{1/10}.$
\\
For conditions (3) and (4), fix any constant $c\in(0,1/15)$.
Since $Z_i$ is a measurable function of $(Y_i,X_{i,1},X_{i,2})$,
its absolute-regularity coefficients are bounded by those of the
underlying process. Hence, by Assumption~\ref{ass:sbf}(6), $
\beta_Z(k)\le \beta(k)\le A\chi^k$,  
which, together with $r_n=\lfloor n^{1/6} \rfloor$, gives
\[
n^{2/3}\beta_Z(r_n)=o(n^{-c}).
\]
Furthermore, the first rate condition in Assumption \ref{ass:grid}  implies $\log N=O(\log n)$, which gives 
\[
n^{-1/6}\log^2N= O\!\left(n^{-1/6}\log^2 n\right) = o(n^{-c}),
\]
and  proves condition (3). 
Finally, using $D_n=O(n^{1/10})$ and $\log N=O(\log n)$, yields
\begin{align*}
D_n n^{1/6}\{\log(Nn)\}^{7/2} &= O\!\left( n^{4/15}(\log n)^{7/2} \right) =
o(n^{1/2-c}),
\\
D_n n^{1/3}(\log N)^{5/2}
& = O\!\left( n^{13/30}(\log n)^{5/2} \right) = o(n^{1/2-c}),
\end{align*}
where the last relation uses $c<1/15$. Hence condition (4) of
Assumption \ref{ass:cck} is satisfied.

\medskip

\textbf{Proof of Assumption \ref{ass:esti}}
 We establish the residual bounds separately in the interior
and boundary regions. Recall that $A_n=[2h,1-2h]$ and
$h\asymp n^{-1/5}$.

By \eqref{eq:backfitf}, the vanishing second moment of $K$, and the uniform
bound for the stochastic kernel term,
\begin{align*}
\max_{k=1,2}\sup_{x\in A_n}
|\hat f_k(x)-f_k(x)|
&=
O_p(n^{-2/5}\sqrt{\log n}).
\end{align*}
Recall the the defintion of the  normalized kernel in (58) of \cite{mammen1999}, 
\begin{align}
    K^{\text{nor}}_h(u,v) = \mathbf 1(u, v \in [0,1])\frac{K_h(u-v)}{\int_0^1 K_h(w - v) dw}.\label{eq:normalk}
\end{align}
Note that on $u \in A_n=[2h,1-2h]$, $ K^{\text{nor}}(u,v)=K_h(v,u)$ in our notation.
Near the boundary, the first-moment correction retained in \ref{sec:note} will not vanish. Compact kernel support and the
normalization bounds give
\[
\sup_{x\in[0,1]}
\left|
\frac{
\int_0^1 K_h^{\mathrm{nor}}(x,u)(u-x)\,du
}{
\int_0^1 K_h^{\mathrm{nor}}(x,u)\,du
}
\right|
\leq Ch.
\]
Thus the deterministic boundary contribution is $O(h)$.
Combining the boundary remainder bounds in  \ref{sec:note}
with the full-domain stochastic bound and the bounded
backfitting inverse yields
\begin{align*}
\max_{k=1,2}\sup_{x\in A_n^c}
|\hat f_k(x)-f_k(x)|
&=
O_p\left(
h+\sqrt{\frac{\log n}{nh}}+n^{-1/2}\log n
\right)=O_p(h),
\end{align*}
where $A_n^c=[0,1]\setminus A_n$.
In particular,
\[
\max_{k=1,2}\sup_{x\in[0,1]}
|\hat f_k(x)-f_k(x)|=O_p(h).
\]

Under the usual centering constraints,
$\hat  c=n^{-1}\sum_{i=1}^nY_i$, and boundedness and
geometric mixing imply
$|\hat  c-c|=O_p(n^{-1/2})$.
Since
\[
\hat \varepsilon_i-\varepsilon_i
=
c-\hat  c
+\sum_{k=1}^2
\{f_k(X_{i,k})-\hat f_k(X_{i,k})\},
\]
we obtain
\begin{align}
\max_{i:\,\mathbf X_i\in A_n^2}
|\hat \varepsilon_i-\varepsilon_i|
&\leq
|\hat  c-c|
+\sum_{k=1}^2
\sup_{x\in A_n}|\hat f_k(x)-f_k(x)|=O_p(n^{-2/5}\sqrt{\log n}), \label{eq:epsilon1}
\end{align}
whereas
\begin{align}
\max_{i:\,\mathbf X_i\notin A_n^2}
|\hat \varepsilon_i-\varepsilon_i|
&\leq
|\hat  c-c|
+\sum_{k=1}^2
\sup_{x\in[0,1]}|\hat f_k(x)-f_k(x)|=O_p(n^{-1/5}). \label{eq:epsilon2}
\end{align}
Consequently, for any deterministic sequence $\eta_n\to\infty$,
the event
\begin{align}
\mathcal B_n=
\left\{\max_{i:\,\mathbf X_i\in A_n^2}
|\hat \varepsilon_i-\varepsilon_i|
\leq \eta_n n^{-2/5}\sqrt{\log n}, \max_{i:\,\mathbf X_i\notin A_n^2}
|\hat \varepsilon_i-\varepsilon_i|
\leq \eta_n n^{-1/5}\right\} \label{eq:defBn}
\end{align}

satisfies $\mathbb P(\mathcal B_n)\to1$. 
The preceding residual bounds \eqref{eq:epsilon1} and \eqref{eq:epsilon2} imply
\begin{align}
    \max_{1\leq i\leq n}
|\hat \varepsilon_i-\varepsilon_i|=O_p(h). \label{eq:epsbound}
\end{align}

Moreover, by equation (104) of \cite{mammen1999}, invoked in \ref{sec:note} and
the positive lower bounds on $p_1$ and $p_2$ give
\begin{align}
\max_{k=1,2}\sup_{x\in A_n}
|\hat  p_k^{-1}(x)-p_k^{-1}(x)|
&=
O_p\left(
h^2+\sqrt{\frac{\log n}{nh}}
\right)
=o_p(h),                                           \label{eq:A4-density}\\
\max_{k=1,2}\sup_{x\in A_n}
|\hat  p_k^{-1}(x)|
&=O_p(1).                                          \label{eq:A4-density-bounded}
\end{align}

Since $|K|$ is bounded, Lipschitz continuous, and compactly
supported, equation (104) of \cite{mammen1999} invoked in
Appendix B.1 also applies to $|K|$.
Together with boundedness of the marginal densities,
this yields
\begin{align}
\max_{k=1,2}\sup_{x\in A_n}
\frac1n\sum_{i=1}^n|K_h(x,X_{i,k})|=O_p(1). \label{eq:Ksum}
\end{align}
Indeed, the expectations in the left hand side of \eqref{eq:Ksum} are bounded by
$\max_k\|p_k\|_{\infty}\int |K(u)|\,du$.
Using
\[
K_h(x,u)^2
\leq \frac{\|K\|_{\infty}}{h}|K_h(x,u)|,
\]
we therefore obtain
\begin{align}
\max_{k=1,2}\sup_{x\in A_n}
\frac1n\sum_{i=1}^nK_h(x,X_{i,k})^2
=O_p(h^{-1}).
\label{eq:A4-kernel-second-moment}
\end{align}

For $x=j/N\in A_n$, recall that
\begin{align}
\hat  Z_{i,j}-Z_{i,j}
=
\sum_{k=1}^2(-1)^{k+1}K_h(x,X_{i,k})
\Big[
&\hat  p_k^{-1}(x)
  (\hat \varepsilon_i-\varepsilon_i)+
\{\hat  p_k^{-1}(x)-p_k^{-1}(x)\}\varepsilon_i
\Big]. \label{eq:Zdecomp}
\end{align}
Since $|\varepsilon_i|\leq D$, combining \eqref{eq:Zdecomp}, \eqref{eq:epsbound}, \eqref{eq:A4-density} and \eqref{eq:A4-density-bounded}, we have
\begin{align*}
\max_{j/N\in A_n}
\left\{
\frac1n\sum_{i=1}^n
|\hat  Z_{i,j}-Z_{i,j}|^2
\right\}^{1/2}
&\leq
\left[
\left\{
\max_{k=1,2}\sup_{x\in A_n}
|\hat  p_k^{-1}(x)|
\right\}
\max_{1\leq i\leq n}
|\hat \varepsilon_i-\varepsilon_i|
+
D\max_{k=1,2}\sup_{x\in A_n}
|\hat  p_k^{-1}(x)-p_k^{-1}(x)|
\right]\\
&\times
\left\{
2\sum_{k=1}^2\sup_{x\in A_n}
\frac1n\sum_{i=1}^nK_h(x,X_{i,k})^2
\right\}^{1/2}\\
&=
O_p(h)\,O_p(h^{-1/2})
=
O_p(h^{1/2})
=
O_p(n^{-1/10}).
\end{align*}

By Assumption \ref{ass:grid}, choose a deterministic
sequence $\eta_n\to\infty$ sufficiently slowly that
$\eta_nN^{1/a}n^{-1/30}\log N\to0$ and we use the same $\eta_n$ in \eqref{eq:defBn}.
Set
$\lambda_n=\eta_n n^{-1/10}$
and define
\[
\mathcal E_n
=
\mathcal B_n\cap
\left\{
\max_{j/N\in A_n}
\left(
\frac1n\sum_{i=1}^n
|\hat  Z_{i,j}-Z_{i,j}|^2
\right)^{1/2}
\leq\lambda_n
\right\}.
\]
Then $\mathcal E_n\in\sigma(\mathcal F_n)$ and
$\mathbb P(\mathcal E_n)\to1$.
By construction, we have
\[
\max_{j/N\in A_n}
\mathbb E\left[
\left\{
\frac1n\sum_{i=1}^n
|\hat  Z_{i,j}-Z_{i,j}|^2
\right\}^{a/2}
\mathbf1_{\mathcal E_n}
\right]
\leq\lambda_n^a.
\]
Finally, since $Q_n\asymp n^{-2/5}$,
\[
N^{1/a}Q_n^{-1}n^{-1/3}\lambda_n\log N
\asymp
\eta_nN^{1/a}n^{-1/30}\log N
\longrightarrow0.
\]
Thus, Assumption \ref{ass:esti} is satisfied.

\textbf{Proof of Assumption \ref{ass:equicontinuity}}
For any $x\in A_n=[2h, 1-2h]$, choose a grid point $j/N\in\mathcal G_n$
such that
\[
\left|x-\frac{j}{N}\right|\leq \frac{1}{N}.
\]
By the uniform expansion \eqref{eq:backfitf},  the triangle inequality and the continuity of $f_1$  and $f_2$ ,  we have
\begin{align}
\omega_n
&\leq
\sum_{k=1}^2
\sup_{\substack{x\in A_n,\ j/N\in\mathcal G_n\\
|x-j/N|\leq N^{-1}}}
\left|
\frac1n\sum_{i=1}^n
\varepsilon_i
\left\{
\frac{K_h(x,X_{i,k})}{p_k(x)}
-
\frac{K_h(j/N,X_{i,k})}{p_k(j/N)}
\right\}
\right|
+
O_p( n^{-1/2}\log n + N^{-1}).
\label{eq:omega-bound}
\end{align}
In the following, let $C$ be a large positive constant.
Since the marginal densities are continuously differentiable and
bounded away from zero on $A_n$ (Assumption \ref{ass:sbf}),
\[
\left|
p_k^{-1}(x)-p_k^{-1}\left(\frac{j}{N}\right)
\right|
\leq
\frac{C}{N}.
\]
Moreover, by the Lipschitz continuity and compact support of $K$, we have  for
$x\in A_n$ and $j/N\in G_n$ with$|x-j/N|\le N^{-1}$,
\[
\left| K_h(x,z)-K_h(j/N,z) \right|
\le
\frac{C}{Nh^2} \mathbf 1\left\{ |z-x|\le 2h \right\}
\]
for all sufficiently large $n$. Here we use that $N^{-1}=o(h)$, which
follows from Assumption~\ref{ass:grid}. Hence, it follows that 
\[
\sup_{\substack{x\in A_n,\ j/N\in G_n\\ |x-j/N|\le N^{-1}}}
\frac{1}{n}\sum_{i=1}^n \left|
K_h(x,X_{i,k})-K_h(j/N,X_{i,k}) \right|
= O_p\left(\frac{1}{Nh}\right).
\]
On the other hand, since the marginal densities are continuously
differentiable and bounded away from zero on $A_n$, which gives 
\[
\sup_{\substack{x\in A_n,\ j/N\in G_n\\ |x-j/N|\le N^{-1}}}
\left|
p_k^{-1}(x)-p_k^{-1}(j/N)
\right| \le \frac{C}{N}.
\]
Together with \eqref{eq:Ksum}, boundedness of the errors, and the
decomposition
\[
\begin{aligned}
&\frac{K_h(x,X_{i,k})}{p_k(x)}-\frac{K_h(j/N,X_{i,k})}{p_k(j/N)}
\\
&\qquad =
\frac{K_h(x,X_{i,k})-K_h(j/N,X_{i,k})}{p_k(x)}
+
K_h(j/N,X_{i,k})
\left\{p_k^{-1}(x)-p_k^{-1}(j/N)
\right\},
\end{aligned}
\]
we obtain
\[
\sup_{\substack{x\in A_n,\ j/N\in G_n\\ |x-j/N|\le N^{-1}}}
\left|
\frac1n\sum_{i=1}^n
\varepsilon_i
\left\{
\frac{K_h(x,X_{i,k})}{p_k(x)}-\frac{K_h(j/N,X_{i,k})}{p_k(j/N)}
\right\}
\right|
=
O_p\left(\frac1{Nh}+\frac1N\right)=O_p\left(\frac1{Nh}\right).
\]
Consequently, \eqref{eq:omega-bound} yields
\[
\omega_n
=
O_p\left(
\frac1{Nh}
+
n^{-1/2}\log n
+
N^{-1}
\right)
=
O_p\left(
\frac1{Nh}
+
n^{-1/2}\log n
\right).
\tag{B.23}
\]
Since $Q_n\asymp n^{-2/5}$ and $h\asymp n^{-1/5}$,
\[
\begin{aligned}
Q_n^{-1}\omega_n\sqrt{\log N}
&=
O_p\left(
Q_n^{-1}\frac{\sqrt{\log N}}{Nh}
+
Q_n^{-1}n^{-1/2}(\log n)\sqrt{\log N}
\right)
\\
&=
O_p\left(
\frac{n^{3/5}\sqrt{\log N}}{N}
+
n^{-1/10}(\log n)\sqrt{\log N}
\right)
=o_p(1),
\end{aligned}
\]
where the last relation follows from the rate
conditions in Assumption~\ref{ass:grid}. This verifies condition~(i) of
Assumption~\ref{ass:equicontinuity}. Condition~(ii) of Assumption~\ref{ass:equicontinuity} follows from Assumption~\ref{ass:sbf}(4), which implies that
$d=f_1-f_2$ is Lipschitz continuous on the interval $[0,1]$, together with $Q_n\asymp n^{-2/5}$ and Assumption~ \ref{ass:grid}, which yield
$Q_n\sqrt{\log N}\to0$.

\subsection{A note for Theorem 4 of \cite{mammen1999}} \label{sec:note}

We establish the remainder rate $O_p(n^{-1/2}\log n)$ by
tracking the bounds in the proof of Theorem 4 of
\cite{mammen1999}. Throughout, we use the boundary-normalized
kernel in their equation (58): 
\begin{align}
    K^{\text{nor}}_h(u,v) = \mathbf 1(u, v \in [0,1])\frac{K_h(u-v)}{\int_0^1 K_h(w - v) dw}. 
\end{align}
Note that on $u \in A_n=[2h,1-2h]$, $ K^{\text{nor}}(u,v)=K_h(v,u)$ in our notation. For brevity, throughout the remainder of this subsection we write
$K_h(x,u)$ for $K_h^{\mathrm{nor}}(x,u)$, including in integrals
over the full interval $[0,1]$. By \eqref{knorm} and
Assumption~\ref{ass:sbf}(2), for all sufficiently small $h$,
\begin{align}
\int_0^1 K_h(x,u)\,dx &= 1 \quad (u\in[0,1]),
\qquad
\inf_{x\in[0,1]}\int_0^1 K_h(x,u)\,du \geq c_K.
\end{align}
The integral with respect to $u$ need not equal one near the
boundary, so we retain it in the denominator in \eqref{eq:Eumain}.
Under Assumptions \ref{ass:sbf} and \ref{ass:GA}, the boundary-normalized kernel \eqref{eq:normalk}
satisfies the density bounds required for conditions
(1)-(4) of \cite{mammen1999}. Their Lemmas 2 and 3
therefore apply. In particular, the empirical backfitting
operator is a contraction with probability tending to one,
and the uniform bound in their equation (82) holds with
$S_j=A_n=[2h,1-2h]$, with constants independent of $n$.
Recall that $h\asymp n^{-1/5}$ and
$\int u^2K(u)\,du=0$.

First consider the stochastic component. In the verification
of condition (6) on pages 1485--1486 of \cite{mammen1999},
the leading weighted average of the errors is uniformly
$O_p(n^{-1/2}\log n)$. 
\medskip

\textbf{Improve Equation (20) of (6) of \cite{mammen1999}}.
To bound the error from replacing the estimated density
ratios by their population counterparts, note that
\[
\frac{\hat  p_{jk}(x_j,x_k)}{\hat  p_k(x_k)}
-\frac{p_{jk}(x_j,x_k)}{p_k(x_k)}
=
\frac{\hat  p_{jk}(x_j,x_k)-p_{jk}(x_j,x_k)}
     {\hat  p_k(x_k)}
+
\frac{p_{jk}(x_j,x_k)\{p_k(x_k)-\hat  p_k(x_k)\}}
     {\hat  p_k(x_k)p_k(x_k)}.
\]
Since $p_k$ is bounded away from zero, $p_{jk}$ is bounded,
and $\inf_{x_k\in A_n}\hat  p_k(x_k)$ is bounded away
from zero with probability tending to one, equations
(103)--(104) of \cite{mammen1999} imply
\[
\sup_{x_j,x_k\in A_n}
\left|
\frac{\hat  p_{jk}(x_j,x_k)}{\hat  p_k(x_k)}
-\frac{p_{jk}(x_j,x_k)}{p_k(x_k)}
\right|
=
O_p\!\left(
\sqrt{\frac{\log n}{nh^2}}
+\sqrt{\frac{\log n}{nh}}
\right)
=
O_p\!\left(\sqrt{\frac{\log n}{nh^2}}\right).
\]
Consequently, using their equation (110) and $|A_n|\le1$,
\begin{align}
&\sup_{x_k\in A_n}
\left|
\int_{A_n}
\left\{
\frac{\hat  p_{jk}(x_j,x_k)}{\hat  p_k(x_k)}
-\frac{p_{jk}(x_j,x_k)}{p_k(x_k)}
\right\}
\hat  m_j^A(x_j)\,dx_j
\right|\\
&\quad\le
\sup_{x_j,x_k\in A_n}
\left|
\frac{\hat  p_{jk}(x_j,x_k)}{\hat  p_k(x_k)}
-\frac{p_{jk}(x_j,x_k)}{p_k(x_k)}
\right|
\sup_{x_j\in A_n}|\hat  m_j^A(x_j)|\\
&\quad=
O_p\!\left(
\sqrt{\frac{\log n}{nh^2}}
\sqrt{\frac{\log n}{nh}}
\right)
=
O_p(n^{-7/10}\log n), \label{eq:interp}
\end{align}
where the last equality uses $h\asymp n^{-1/5}$.

For the boundary contribution, boundedness of the density
ratios gives
\[
\sup_{\substack{x_k\in A_n\\x_j\in[0,1]}}
\left|
\frac{\hat  p_{jk}(x_j,x_k)}{\hat  p_k(x_k)}
-\frac{p_{jk}(x_j,x_k)}{p_k(x_k)}
\right|=O_p(1).
\]
Since $|[0,1]\setminus A_n|=4h$, equation (110) of
Mammen et al.\ (1999) yields
\begin{align}
&\sup_{x_k\in A_n}
\left|
\int_{[0,1]\setminus A_n}
\left\{
\frac{\hat  p_{jk}(x_j,x_k)}{\hat  p_k(x_k)}
-\frac{p_{jk}(x_j,x_k)}{p_k(x_k)}
\right\}
\hat  m_j^A(x_j)\,dx_j
\right|\\
&\quad\le
4h\,
\sup_{\substack{x_k\in A_n\\x_j\in[0,1]}}
\left|
\frac{\hat  p_{jk}(x_j,x_k)}{\hat  p_k(x_k)}
-\frac{p_{jk}(x_j,x_k)}{p_k(x_k)}
\right|
\sup_{x_j\in[0,1]}|\hat  m_j^A(x_j)|\\
&\quad=
O_p\!\left(h\sqrt{\frac{\log n}{nh}}\right)
=
O_p(n^{-3/5}\sqrt{\log n}).\label{eq:boundp}
\end{align}
Both terms in \eqref{eq:boundp} and \eqref{eq:interp} are $o_p(n^{-1/2}\log n)$. Consequently, the
left-hand side of their condition (20) is
$O_p(n^{-1/2}\log n)$.

\textbf{Improve Equation (21) of (6) of \cite{mammen1999}}
For condition (21), split the outer integration domain into
$A_n=[2h,1-2h]$ and its complement. The bound already
established for condition (20) gives

\begin{align}
&\left[
\int_{A_n}
\left|
\int_0^1
\frac{\hat  p_{jk}(x_j,x_k)}{\hat  p_k(x_k)}
\hat  m_j^A(x_j)\,dx_j
\right|^2p_k(x_k)\,dx_k
\right]^{1/2}\\
&\qquad\le
\sup_{x_k\in A_n}
\left|
\int_0^1
\frac{\hat  p_{jk}(x_j,x_k)}{\hat  p_k(x_k)}
\hat  m_j^A(x_j)\,dx_j
\right|
=O_p(n^{-1/2}\log n). \label{eq:intint}
\end{align}

For the boundary part, boundedness of $p_k$ and the density
ratios, together with equation (110) of Mammen et al.\ (1999),
implies
\begin{align}
&\left[
\int_{[0,1]\setminus A_n}
\left|
\int_0^1
\frac{\hat  p_{jk}(x_j,x_k)}{\hat  p_k(x_k)}
\hat  m_j^A(x_j)\,dx_j
\right|^2p_k(x_k)\,dx_k
\right]^{1/2}\\
&\qquad\le
\left\{\int_{[0,1]\setminus A_n}p_k(x_k)\,dx_k\right\}^{1/2}
\sup_{x_j,x_k\in[0,1]}
\left|
\frac{\hat  p_{jk}(x_j,x_k)}{\hat  p_k(x_k)}
\right|
\sup_{x_j\in[0,1]}|\hat  m_j^A(x_j)|\\
&\qquad=
O_p\!\left(
h^{1/2}\sqrt{\frac{\log n}{nh}}
\right)
=
O_p(n^{-1/2}\sqrt{\log n}),\label{eq:intbound}
\end{align}
where we used
$\int_{[0,1]\setminus A_n}p_k(x_k)\,dx_k
\le 4h\|p_k\|_\infty$.
Combining the interior \eqref{eq:intint} and boundary \eqref{eq:intbound}  yields
\[
\left\|
\int_0^1
\frac{\hat  p_{jk}(x_j,\cdot)}{\hat  p_k(\cdot)}
\hat  m_j^A(x_j)\,dx_j
\right\|_{L^2(p_k)}
=
O_p(n^{-1/2}\log n).
\]

Next consider the conditional expectation component for equation (25) and (26) of (A9) of \cite{mammen1999}. It suffices to investigate (112) and (113) of \cite{mammen1999}, which reduce to (115) and (116) of \cite{mammen1999}.

\textbf{Improve the bound for the remainder of  Equation (115) of \cite{mammen1999}.}
For $x\in A_n=[2h,1-2h]$, the deterministic first-moment
correction in (115) vanishes. Since
$\int u^2K(u)\,du=0$, the remainder in (115) can therefore
be written as

\begin{align}
R_{n,j}(x_j)
={}&\frac{1}{\hat  p_j(x_j)}
\Bigg\{
m_j'(x_j)\frac1n\sum_{i=1}^n
K_h(x_j,X_j^i)(X_j^i-x_j)\\
&\qquad+\frac12m_j''(x_j)\frac1n\sum_{i=1}^n
K_h(x_j,X_j^i)(X_j^i-x_j)^2\\
&\qquad+\frac1n\sum_{i=1}^n
K_h(x_j,X_j^i)R_{i,j}(x_j)
\Bigg\},
\label{eq:Rnk}
\end{align}
where the Taylor remainder is
\[
\begin{aligned}
R_{i,j}(x_j)
={}&m_j(X_j^i)-m_j(x_j)
-m_j'(x_j)(X_j^i-x_j)-\frac12m_j''(x_j)(X_j^i-x_j)^2,
\qquad
|R_{i,j}(x_j)|\le C|X_j^i-x_j|^3.
\end{aligned}
\]
We proceed to control the first two terms of $R_{n,k}(x)$ in \eqref{eq:Rnk}. For $r=1,2$, define $K_r(u)=u^rK(u)$.
Both functions are bounded, Lipschitz continuous
and compactly supported. Since the
boundary normalization is inactive for $x\in A_n$,
\[
K_h(x,X_{ik})(X_{ik}-x)^r
=
h^r\frac1hK_r\!\left(\frac{X_{ik}-x}h\right).
\]
Applying Theorem 2 of \cite{masryuniform1996} to
$K_r$ consequently gives
\[
\begin{aligned}
&\sup_{x\in A_n}
\left|
\frac1n\sum_{i=1}^n
\left[
K_h(x,X_{ik})(X_{ik}-x)^r
-\mathbb E\{K_h(x,X_{ik})(X_{ik}-x)^r\}
\right]
\right|=
O_p\!\left(h^r\sqrt{\frac{\log n}{nh}}\right),
\qquad r=1,2.
\end{aligned}
\]
The density Taylor expansion, symmetry of $K$, and
$\int u^2K(u)\,du=0$ also imply
\[
\sup_{x\in A_n}
\left|
\mathbb E\{K_h(x,X_{ik})(X_{ik}-x)^r\}
\right|
=O(h^3),
\qquad r=1,2.
\]
Together with the previously established bound
\[
\sup_{x\in A_n}
\left|
\frac1n\sum_{i=1}^nK_h(x,X_{ik})R_{i,k}(x)
\right|
=O_p(h^3),
\]
boundedness of $m_k'$ and $m_k''$, and
$\sup_{x\in A_n}\hat  p_k(x)^{-1}=O_p(1)$, this yields
\begin{align}
\sup_{x\in A_n}|R_{n,j}(x)|
=
O_p\!\left(h^3+h\sqrt{\frac{\log n}{nh}}\right)
=
O_p(n^{-3/5}\sqrt{\log n}), \label{eq:115}
\end{align}
where the last equality uses $h\asymp n^{-1/5}$.

\textbf{Improve the bound for the remainder of  Equation (116) of \cite{mammen1999}.}
We start with the cross-component terms in equation (117) in \cite{mammen1999}, recall that
\[
\begin{aligned}
U_i(x_j)
&=K_h(x_j,X_{ij})
  \int_0^1K_h(x_k,X_{ik})(X_{ik}-x_k)
        f_k'(x_k)\,dx_k,\\
V_i(x_j)
&=\frac12K_h(x_j,X_{ij})
  \int_0^1K_h(x_k,X_{ik})(X_{ik}-x_k)^2
        f_k''(x_k)\,dx_k.
\end{aligned}
\]
Compact kernel support and the uniform bound
$\sup_u\int_0^1|K_h(x,u)|\,dx\le C$ imply
\[
\begin{aligned}
|U_i(x_j)|
&\le
Ch|K_h(x_j,X_{ij})|
\int_0^1|K_h(x_k,X_{ik})|\,dx_k
\le Ch|K_h(x_j,X_{ij})|,\\
|V_i(x_j)|
&\le
Ch^2|K_h(x_j,X_{ij})|
\int_0^1|K_h(x_k,X_{ik})|\,dx_k
\le Ch^2|K_h(x_j,X_{ij})|.
\end{aligned}
\]
These inequalities hold also when $X_{ik}$ is near the
boundary. Since the additional weights in $U_i(x_j)/h$ and
$V_i(x_j)/h^2$ are uniformly bounded functions of
$X_{ik}$ and do not depend on $x_j$, the arguments
in the proof of Theorem~2 of \cite{masryuniform1996}
apply directly and yield, 
\begin{align}
\sup_{x_j\in A_n}
\left|\frac1n\sum_{i=1}^n
\{U_i(x_j)-\mathbb EU_i(x_j)\}\right|
&=O_p\!\left(h\sqrt{\frac{\log n}{nh}}\right),\label{eq:sumU} \\
\sup_{x_j\in A_n}
\left|\frac1n\sum_{i=1}^n
\{V_i(x_j)-\mathbb EV_i(x_j)\}\right|
&=O_p\!\left(h^2\sqrt{\frac{\log n}{nh}}\right).\label{eq:sumV}
\end{align}

To bound their expectations, we apply the density Taylor
expansion. In the $x_k$-interior, the second-moment
terms vanish. On $[0,1]\setminus A_n$, they are bounded
by $Ch^2$ and are integrated over a set of length $4h$.
Consequently, equations (118)--(119) of \cite{mammen1999} sharpen to
\begin{align}
\sup_{x_j\in A_n}\Bigg|
\mathbb EU_i(x_j)
-&\int_0^1 m _k'(x_k)p_{jk}(x_j,x_k)
  \left\{\int_0^1K_h(x_k,u)(u-x_k)\,du\right\}dx_k
\Bigg|=O(h^3), \label{eq:Eu}\\
\sup_{x_j\in A_n}|\mathbb EV_i(x_j)|
&=O(h^3).\label{eq:Ev}
\end{align}
Here the integral in \eqref{eq:Eu} vanishes for $x_k\in A_n$
but must be retained on the boundary strips.

Finally, the density bounds underlying (105)--(106) of \cite{mammen1999} give
\[
\sup_{\substack{x_j\in A_n\\x_k\in[0,1]\setminus A_n}}
\left|
\frac{\hat  p_{jk}(x_j,x_k)}
     {\int_0^1K_h(x_k,v)\,dv}
-p_{jk}(x_j,x_k)
\right|
=
O_p\!\left(h+\sqrt{\frac{\log n}{nh^2}}\right).
\]
Since the first-moment integral is $O(h)$ and is supported
on boundary strips of total length $4h$, the left-hand
side of equation (120) is bounded by
\begin{align}
&\sup_{x_j\in A_n}
\left|
\int_0^1m_k'(x_k)
\left\{
\frac{\hat  p_{j,k}(x_j,x_k)}{\int_0^1K_h(x_k,v)\,dv}
-p_{j,k}(x_j,x_k)
\right\}
\left\{\int_0^1K_h(x_k,u)(u-x_k)\,du\right\}dx_k
\right|\\
&\quad\le
Ch^2
\sup_{\substack{x_j\in A_n\\x_k\in [0,1]\setminus A_n}}
\left|
\frac{\hat  p_{j,k}(x_j,x_k)}{\int_0^1K_h(x_k,v)\,dv}
-p_{j,k}(x_j,x_k)
\right|=
O_p\!\left(h^3+h\sqrt{\frac{\log n}{n}}\right). \label{eq:Eumain}
\end{align}

where the last equality uses $h\asymp n^{-1/5}$.
Thus, combining \eqref{eq:sumU}, \eqref{eq:sumV}, \eqref{eq:Eu}, \eqref{eq:Eumain} and \eqref{eq:Ev} the remainder in (116) of \cite{mammen1999} is
\begin{align}
\sup_{x_j\in A_n}|R_{n,j,k}(x_j)|
&= 
\sup_{x_j\in A_n}\left|\frac{1}{n\hat  p_j(x_j)}
\sum_{i=1}^n\{U_i(x_j)+V_i(x_j) -\E U_i(x_j) - \E V_i(x_j) \}\right|
+O_p(h^3)\\
&=
O_p\!\left(
h^3+h\sqrt{\frac{\log n}{nh}}
\right)
=
O_p\!\left(n^{-3/5}\sqrt{\log n}\right),\label{eq:116}
\end{align}
uniformly on $A_n$.

\textbf{Specifically for (25) of (A9) of \cite{mammen1999}.}, the strengthened interior bound gives
\[
\sup_{x_j\in A_n}
|\hat  m_j^B(x_j)-\hat \mu_{n,j}(x_j)|
=
O_p\!\left(h^3+\sqrt{\frac{h\log n}{n}}\right). 
\]
Write $A_n^c: =  [0,1]\setminus A_n$.
Similar arguments for the proof of \eqref{eq:115} and \eqref{eq:116} show that 
\[
\sup_{x\in A_n^c}|R_{n,j}(x)|
=
O_p\!\left(h^2+\sqrt{\frac{h\log n}{n}}\right), \quad \sup_{x_j\in A_n^c}|R_{n,j,k}(x_j)| =
O_p\!\left(h^2+\sqrt{\frac{h\log n}{n}}\right). 
\]
Together with \eqref{eq:115} and \eqref{eq:116}, we have 
\[
\left[
\int_0^1
|\hat  m_j^B(x_j)-\hat \mu_{n,j}(x_j)|^2
p_j(x_j)\,dx_j
\right]^{1/2}
=O_p\!\left(
h^3+\sqrt{\frac{h\log n}{n}}+h^{5/2}
\right)
=
O_p(n^{-1/2}).
\]

\textbf{Improve Equation (114) of \cite{mammen1999}.}

By Theorem 1.1 of \cite{Rio1993}, the empirical centering terms in their equation (114)
\begin{align}
&\int\alpha_{n,j}(x_j)
\left[
\hat  p_j(x_j)
-\int K_h(x_j,u)p_j(u)\,du
\right]dx_j\\
 &= \frac1n\sum_{i=1}^n
\left[
\int\alpha_{n,j}(x_j)K_h(x_j,X_j^i)\,dx_j
-
\mathbb E\!\left\{
\int\alpha_{n,j}(x_j)K_h(x_j,X_j^i)\,dx_j
\right\}
\right]=O_p(n^{-1/2}),
\end{align}
since 
\[
\sup_u\left|
\int\alpha_{n,j}(x_j)K_h(x_j,u)\,dx_j
\right|\le C,
\]
and $X_j$'s are $\beta$-mixing. 
Therefore,  by the further expansion of  $m_j(\cdot)$ and $p_j(\cdot)$,  we have 
\[
\begin{aligned}
\int\alpha_{n,j}(x_j)\hat  p_j(x_j)\,dx_j
= &
\iint m_j(x_j)K_h(x_j,u)p_j(u)\,du\,dx_j\\
&+\int m_j'(x_j)
\frac{\int K_h(x_j,u)(u-x_j)\,du}
{\int K_h(x_j,v)\,dv}
\left\{\int K_h(x_j,w)p_j(w)\,dw\right\}dx_j\\
&+O_p(n^{-1/2}).
 \\
={}&
\int m_j'(x_j)p_j'(x_j)
\left[
\frac{\left\{\int K_h(x_j,u)(u-x_j)\,du\right\}^{2}}
{\int K_h(x_j,v)\,dv}
-\int K_h(x_j,u)(u-x_j)^2\,du
\right]dx_j\\
&-\frac12\int m_j''(x_j)p_j(x_j)
\left\{\int K_h(x_j,u)(u-x_j)^2\,du\right\}dx_j+O_p(n^{-1/2}+h^3)\\
& = O_p(n^{-1/2}+h^3).
\end{aligned}
\]
Therefore, the approximation error is negligible relative
to $n^{-1/2}\log n$.

Repeating the proofs of Lemma 4 and Theorem 3 of \cite{mammen1999}, with the quantitative bounds established above, yields a uniform remainder of order \(O_p(n^{-1/2}\log n)\). Consequently, for $j=1,2$,
\[
\sup_{x\in A_n}
\left|
\hat f_j(x)-f_j(x)
-
\frac{1}{n\hat  p_j(x)}
\sum_{i=1}^n K_h(x,X_{ij})\varepsilon_i
\right|
=
O_p(n^{-1/2}\log n).
\]

\section{Proof of Theorem  \ref{cor:profiled_inference}}
\setcounter{equation}{0}
\renewcommand{\theassumption}{\Alph{section}.\arabic{assumption}}
\setcounter{assumption}{0}
   
The assertion  of Theorem  \ref{cor:profiled_inference}  follows directly from following proposition and Theorem \ref{thm:IEC}.

\begin{proposition} \label{thm:TECC}

Suppose that the oracle process $
\bigl\{(Y_i^\circ,X_{i,1},X_{i,2})^\top\bigr\}_{i=1}^n $
satisfies  Assumptions \ref{ass:sbf} and \ref{ass:GA}, and  that Assumptions  \ref{ass:grid} and  \ref{ass:parametric}  for  model \eqref{eq_model3} hold.
Then the smooth-backfitting estimator and the corresponding bootstrap
procedure based on the profiled responses $\{
\tilde Y_i \}_{i=1}^n$
satisfy Assumptions \ref{ass:gn} --\ref{ass:equicontinuity} in  Appendix 
 \ref{ap:ass}.
\end{proposition}

 \begin{proof}[Proof of  Proposition \ref{thm:TECC}]
Recall that for a real-valued function $g$ defined on a set $A$, write $\|g\|_{\infty,A}:=\sup_{x\in A}|g(x)|$. Throughout this proof, we use the enlarged $\sigma$-field
\[
\mathcal F_n
= \sigma\bigl\{(Y_i,X_{i,1},X_{i,2},
(W_i^k)_{k\in D\cup S}):1\le i\le n\bigr\},
\]
where $W_i^k$ is defined in Assumption~3.4.
In particular, the coefficient estimators $\widehat\beta_k$
and the profiled responses $\widetilde Y_i$ are
$\mathcal F_n$-measurable.
The Gaussian multipliers are independent of $\mathcal F_n$. When the domain is clear, we abbreviate this as $\|g\|_\infty$.
For a response vector $W=(W_i)_{i=1}^n$, let
$\hat  c(W)$ and $\hat  m_j(W)$ denote the fitted
intercept and the two centered smooth-backfitting components.

\emph{Linearity and uniform stability.}
Following similar arguments to those in Proposition~1 of
\cite{park2023}, on the event that the centered backfitting
solution is unique, we have
\begin{align}
\hat  m_j(aW+bV)
=
a\hat  m_j(W)+b\hat  m_j(V),
\qquad j=1,2.
\label{eq:linear}
\end{align}
This event has probability tending to one, and the identity
holds samplewise for every $a,b\in\mathbb R$, hence also
for data-dependent coefficients.

We establish uniform stability using the backfitting
equations \eqref{backfit} and the normalized kernel
\eqref{eq:normalk}. For clarity, the density estimates and
density ratio appearing in \eqref{backfit} are
\[
\hat  p_j(x)
=
\frac1n\sum_{i=1}^nK_h^{\mathrm{nor}}(x,X_{i,j}),
\]
\[
\hat  p_{j\ell}(x,u)
=
\frac1n\sum_{i=1}^n
K_h^{\mathrm{nor}}(x,X_{i,j})
K_h^{\mathrm{nor}}(u,X_{i,\ell}),
\qquad
\hat \pi_{j\ell}(x,u)
=
\frac{\hat  p_{j\ell}(x,u)}{\hat  p_j(x)}.
\]
For a response vector $W=(W_i)_{i=1}^n$,
equation~\eqref{backfit} therefore takes the form
\begin{align}
\hat  m_j(W)(x)
={}&
\frac{n^{-1}\sum_{i=1}^n
K_h^{\mathrm{nor}}(x,X_{i,j})W_i}
{\hat  p_j(x)}
-\frac1n\sum_{i=1}^nW_i
\nonumber\\
&-
\int_0^1
\hat  m_\ell(W)(u)\hat \pi_{j\ell}(x,u)\,du,
\qquad j\ne\ell,
\label{eq:sbf-response-equations}
\end{align}
with the centering constraints \eqref{det1}, namely
\[
\int_0^1
\hat  m_j(W)(x)\hat  p_j(x)\,dx=0,
\qquad j=1,2;
\]
see also equation~(12) of \cite{mammen1999}.

The argument establishing \eqref{eq:Ksum} in the proof of
Theorem~\ref{thm:TEC}, applied on $[0,1]$ and using the
bounded normalization factors in \eqref{eq:normalk}, gives
\begin{align}
\max_{j=1,2}\sup_{x\in[0,1]}
\frac1n\sum_{i=1}^n
|K_h^{\mathrm{nor}}(x,X_{i,j})|
=O_p(1).
\label{eq:Knor}
\end{align}
Combining \eqref{eq:A4-density-bounded} with the boundary
inverse-density bound in equation~(108) of
\cite{mammen1999}, invoked in ~\ref{sec:note}, yields
\begin{align}
\max_{k=1,2}\sup_{x\in[0,1]}
|\hat  p_k(x)^{-1}|=O_p(1).
\label{eq:pkhat}
\end{align}

For every response vector $W$, we have
\begin{align}
&\max_{j=1,2}\sup_{x\in[0,1]}
\left|
\frac{n^{-1}\sum_{i=1}^n
K_h^{\mathrm{nor}}(x,X_{i,j})W_i}
{\hat  p_j(x)}
-\frac1n\sum_{i=1}^nW_i
\right|
\nonumber\\
&\quad\le
\left\{
1+
\max_{j=1,2}\sup_{x\in[0,1]}
\frac{n^{-1}\sum_{i=1}^n
|K_h^{\mathrm{nor}}(x,X_{i,j})|}
{|\hat  p_j(x)|}
\right\}
\max_{i\le n}|W_i|.
\label{eq:sbf-centered-pilot-bound}
\end{align}
The expression in braces is $O_p(1)$ by
\eqref{eq:Knor} and \eqref{eq:pkhat}.

Let
\[
\hat  m(W)(x_1,x_2)
=
\hat  m_1(W)(x_1)+\hat  m_2(W)(x_2),
\]
and let $\hat  T$ denote the homogeneous backfitting
iteration operator defined before Lemma~2 of
\cite{mammen1999}. The fixed-point representation in their
equation~(84), applied to
\eqref{eq:sbf-response-equations}, reads
\begin{align*}
\hat  m(W)(x_1,x_2)
={}&(\hat  T\hat  m(W))(x_1,x_2)\\
&+
\frac{n^{-1}\sum_{i=1}^n
K_h^{\mathrm{nor}}(x_1,X_{i,1})W_i}
{\hat  p_1(x_1)}
-\frac1n\sum_{i=1}^nW_i\\
&+
\frac{n^{-1}\sum_{i=1}^n
K_h^{\mathrm{nor}}(x_2,X_{i,2})W_i}
{\hat  p_2(x_2)}
-\frac1n\sum_{i=1}^nW_i\\
&-
\int_0^1\hat \pi_{21}(x_2,u)
\left\{
\frac{n^{-1}\sum_{i=1}^n
K_h^{\mathrm{nor}}(u,X_{i,1})W_i}
{\hat  p_1(u)}
-\frac1n\sum_{i=1}^nW_i
\right\}du.
\end{align*}

Here
\[
\hat \pi_{21}(x_2,u)
=
\frac{\hat  p_{21}(x_2,u)}{\hat  p_2(x_2)}.
\]
Equations~(103) and (107) of \cite{mammen1999}, together
with boundedness of the joint density, give
\[
\max_{j\ne\ell}\sup_{x,u\in[0,1]}
|\hat  p_{j\ell}(x,u)|=O_p(1).
\]
Consequently, by \eqref{eq:pkhat},
\[
\max_{j\ne\ell}\sup_{x,u\in[0,1]}
|\hat \pi_{j\ell}(x,u)|
\le
\left\{\max_j\sup_{x\in[0,1]}
|\hat  p_j(x)^{-1}|\right\}
\left\{\max_{j\ne\ell}\sup_{x,u\in[0,1]}
|\hat  p_{j\ell}(x,u)|\right\}
=O_p(1).
\]
Since the marginal densities are bounded away from zero
under Assumption~\ref{ass:sbf}, it follows that
\begin{align}
R_n
&:=
\max_{j\ne\ell}\sup_{x\in[0,1]}
\left\{
\int_0^1
\frac{\hat \pi_{j\ell}(x,u)^2}{p_\ell(u)}\,du
\right\}^{1/2}
\nonumber \\&\le
\left\{\min_{\ell=1,2}\inf_{u\in[0,1]}p_\ell(u)\right\}^{-1/2}
\max_{j\ne\ell}\sup_{x,u\in[0,1]}
|\hat \pi_{j\ell}(x,u)|
=O_p(1).
\label{eq:sbf-row-bound}
\end{align}

Write $\|\cdot\|_{L^2(q_0)}$ for the norm with respect
to the joint density $q_0$ of $(X_{i,1},X_{i,2})$, and
$\|\cdot\|_{L^2(p_j)}$ for the corresponding marginal norm.
By the contraction bound in equation~(76) of
\cite{mammen1999}, the triangle inequality, and
Cauchy--Schwarz using \eqref{eq:sbf-row-bound},
\begin{align*}
\|\hat  m(W)\|_{L^2(q_0)}
\le{}&
\gamma\|\hat  m(W)\|_{L^2(q_0)}\\
&+(2+R_n)
\max_{j=1,2}\sup_{x\in[0,1]}
\left|
\frac{n^{-1}\sum_{i=1}^n
K_h^{\mathrm{nor}}(x,X_{i,j})W_i}
{\hat  p_j(x)}
-\frac1n\sum_{i=1}^nW_i
\right|,
\end{align*}
where $\gamma\in(0,1)$ is fixed.
The factor $2+R_n$ accounts for the two marginal
terms and the integral term.

Equation~(77) of \cite{mammen1999} provides a deterministic
constant $c>0$, independent of $n$ and $W$, such that,
with probability tending to one,
\[
c\max_{j=1,2}\|\hat  m_j(W)\|_{L^2(p_j)}
\le \|\hat  m(W)\|_{L^2(q_0)}.
\]
Therefore, by \eqref{eq:sbf-row-bound}, \eqref{eq:sbf-centered-pilot-bound}, \eqref{eq:Knor} and \eqref{eq:pkhat}, we have
\begin{align}
\max_{j=1,2}\|\hat  m_j(W)\|_{L^2(p_j)}
&\le
\frac{1}{c}\|\hat  m(W)\|_{L^2(q_0)}
\nonumber\\
&\le
\frac{2+R_n}{c(1-\gamma)}
\max_{j=1,2}\sup_{x\in[0,1]}
\left|
\frac{n^{-1}\sum_{i=1}^n
K_h^{\mathrm{nor}}(x,X_{i,j})W_i}
{\hat  p_j(x)}
-\frac1n\sum_{i=1}^nW_i
\right|
\nonumber\\
&\le C_n\max_{i\le n}|W_i|,
\qquad C_n=O_p(1),
\label{eq:sbf-component-L2-bound}
\end{align}
where the last inequality follows from
\eqref{eq:sbf-centered-pilot-bound}.
These inequalities hold on a common covariate-measurable
event whose probability tends to one, uniformly over $W$.

To obtain the uniform bound, Cauchy--Schwarz gives
\[
\sup_{x\in[0,1]}
\left|
\int_0^1
\hat  m_\ell(W)(u)\hat \pi_{j\ell}(x,u)\,du
\right|
\le
R_n\|\hat  m_\ell(W)\|_{L^2(p_\ell)}.
\]
Combining this inequality with
\eqref{eq:sbf-response-equations},
\eqref{eq:sbf-centered-pilot-bound}, and
\eqref{eq:sbf-component-L2-bound}, we obtain
\begin{align}
\max_{j=1,2}\|\hat  m_j(W)\|_\infty
&\le
\left\{
1+
\max_{j=1,2}\sup_{x\in[0,1]}
\frac{n^{-1}\sum_{i=1}^n
|K_h^{\mathrm{nor}}(x,X_{i,j})|}
{|\hat  p_j(x)|}
+R_nC_n
\right\}
\max_{i\le n}|W_i|
\nonumber\\
&=:L_n\max_{i\le n}|W_i|,
\qquad L_n=O_p(1).
\label{eq:sbf-uniform-stability}
\end{align}
The bound is uniform over $W$ and applies on the full
interval $[0,1]$, including the boundary regions.

\emph{Profiling perturbation.}
Write $W_i^k=x_i^k$ for $k\in D$ and $W_i^k=X_i^k$ for
$k\in S$. Define
\[
\widetilde Y_i
=
Y_i-\sum_{k\in D\cup S}\hat\beta_kW_i^k,
\qquad
Y_i^\circ
=
Y_i-\sum_{k\in D\cup S}\beta_kW_i^k
=
f_1(X_{i,1})+f_2(X_{i,2})+\varepsilon_i.
\]
Set
\[
\widetilde Y_i-Y_i^\circ
=
-\sum_{k\in D\cup S}
(\hat\beta_k-\beta_k)W_i^k.
\]
By the  Assumption \ref{ass:parametric} and the fixed number of
additional regressors,
\[
\max_{i\le n}|\widetilde Y_i-Y_i^\circ|
\le
\sum_{k\in D\cup S}
|\hat\beta_k-\beta_k|\max_{i\le n}|W_i^k|
=O_p(n^{-1/2}).
\]

Let $\widetilde f_j$ and $\hat f_j$ denote the components
fitted to $\widetilde Y$ and $Y^\circ$, respectively.

By linearity and uniqueness of the centered components (see also Lemma 3 of \cite{park2023}),
\[
\widetilde f_j-\hat f_j
=
\hat  m_j\bigl(
(\widetilde Y_i-Y_i^\circ)_{i=1}^n
\bigr),
\qquad j=1,2.
\]
Therefore, by \eqref{eq:sbf-uniform-stability}, we have
\[
\begin{aligned}
\|\widetilde f_j-\hat f_j\|_\infty
&\le
\sum_{k\in D\cup S}
|\hat\beta_k-\beta_k|
\|\hat  m_j(W^k)\|_\infty\le
L_n\sum_{k\in D\cup S}
|\hat\beta_k-\beta_k|\max_{i\le n}|W_i^k|.
\end{aligned}
\]
Consequently, under Assumption \ref{ass:parametric}, we have
\begin{align}
    \max_{j=1,2}\|\widetilde f_j-\hat f_j\|_\infty=O_p(n^{-1/2}).
\label{eq:component}
\end{align}

\emph{Residual perturbation.}
Let $\widetilde c$ and $\hat  c$ denote the intercepts fitted
to $\widetilde Y$ and $Y^\circ$. Since the fitted intercept
is the sample mean of the response,
\[
\widetilde c-\hat  c
=
\frac1n\sum_{i=1}^n(\widetilde Y_i-Y_i^\circ),
\qquad
|\widetilde c-\hat  c|
\le
\max_{1\le i\le n}|\widetilde Y_i-Y_i^\circ|.
\]
Define the corresponding residuals by
\[
\widetilde\varepsilon_i
=
\widetilde Y_i-\widetilde c
-\widetilde f_1(X_{i,1})-\widetilde f_2(X_{i,2}),
\]
\[
\hat \varepsilon_i^\circ
=
Y_i^\circ-\hat  c
-\hat f_1(X_{i,1})-\hat f_2(X_{i,2}).
\]

The full-domain bound \eqref{eq:component}
and Assumption~\ref{ass:parametric} imply
\begin{align}
\max_{i\le n}
|\widetilde\varepsilon_i-\hat \varepsilon_i^\circ|
&\le
\max_{i\le n}|\widetilde Y_i-Y_i^\circ|
+
\left|
\frac1n\sum_{i=1}^n(\widetilde Y_i-Y_i^\circ)
\right|
\nonumber\\
&\quad+
\sum_{j=1}^2\|\widetilde f_j-\hat f_j\|_\infty
=O_p(n^{-1/2}).
\label{eq:profile-residual-bound}
\end{align}

By \eqref{eq:component} and triangle inequality,
\begin{equation}
\sup_{x\in A_n}
\left|
\{\widetilde f_1(x)-\widetilde f_2(x)\}
-\{\hat f_1(x)-\hat f_2(x)\}
\right|
=O_p(n^{-1/2}).
\label{eq:profile-contrast-bound}
\end{equation}
Moreover, \eqref{eq:profile-residual-bound}, together with
\eqref{eq:A4-density-bounded} and
\eqref{eq:A4-kernel-second-moment}, gives
\begin{equation}
\max_{j/N\in A_n}
\left\{
\frac1n\sum_{i=1}^n
|\widetilde Z_{i,j}-\hat  Z_{i,j}^{\,\circ}|^2
\right\}^{1/2}
=O_p(n^{-1/2}h^{-1/2}),
\label{eq:profile-influence-bound}
\end{equation}
where $\widetilde Z_{i,j}$ and $\hat  Z_{i,j}^{\,\circ}$
use the profiled and oracle fitted residuals, respectively,
with the same estimated marginal densities.
The  perturbations in \eqref{eq:profile-contrast-bound}
and \eqref{eq:profile-influence-bound} are negligible
at the respective rates required by
Assumptions~\ref{ass:gn}, \ref{ass:A4},
and \ref{ass:equicontinuity}, so their verification follows
as in the proof of Theorem~\ref{thm:TEC}.
 Assumptions~\ref{ass:var} and~\ref{ass:cck} concern
the oracle leading process \(Z_i\), which is unchanged by the profiling
step, and hence remain valid by Theorem~\ref{thm:TEC}. This completes the
verification of Assumptions~\ref{ass:gn} -- \ref{ass:equicontinuity}  and the proof of Proposition~\ref{thm:TECC}.
\end{proof} 

Theorem \ref{cor:profiled_inference} now follows directly from Proposition \ref{thm:TECC}  and Theorem \ref{thm:IEC}.

\putbib[references]
\end{bibunit}


\begin{thebibliography}{44}

\bibitem[\protect\citeauthoryear{Antonczyk et~al.}{2020}]{ANTONCZYK202096}
\begin{barticle}
\bauthor{\bsnm{Antonczyk}, \binits{D.}},
\bauthor{\bsnm{Fitzenberger}, \binits{B.}},
\bauthor{\bsnm{Mammen}, \binits{E.}} and
\bauthor{\bsnm{Yu}, \binits{K.}}
(\byear{2020}).
\batitle{A nonparametric approach to identify age, time, and cohort effects}.
\bjtitle{Journal of Statistical Planning and Inference}
\bvolume{204}
\bfpage{96}--\blpage{115}.
\bdoi{https://doi.org/10.1016/j.jspi.2019.04.009}.
\url{https://www.sciencedirect.com/science/article/pii/S037837581930045X}
\end{barticle}
\endbibitem

\bibitem[\protect\citeauthoryear{Behseta and Kass}{2005}]{behseta2005testing}
\begin{barticle}
\bauthor{\bsnm{Behseta}, \binits{S.}} and
\bauthor{\bsnm{Kass}, \binits{R. E.}}
(\byear{2005}).
\batitle{Testing equality of two functions using BARS}.
\bjtitle{Statistics in medicine}
\bvolume{24}
\bfpage{3523}--\blpage{3534}.
\end{barticle}
\endbibitem

\bibitem[\protect\citeauthoryear{Billé et~al.}{2023}]{Bille2023}
\begin{barticle}
\bauthor{\bsnm{Billé}, \binits{A. G.}},
\bauthor{\bsnm{Gianfreda}, \binits{A.}},
\bauthor{\bsnm{Del~Grosso}, \binits{F.}} and
\bauthor{\bsnm{Ravazzolo}, \binits{F.}}
(\byear{2023}).
\batitle{Forecasting electricity prices with expert, linear, and nonlinear
  models}.
\bjtitle{International Journal of Forecasting}
\bvolume{39}
\bfpage{570}--\blpage{586}.
\bdoi{10.1016/j.ijforecast.2022.01.003}
\end{barticle}
\endbibitem

\bibitem[\protect\citeauthoryear{Breiman
  et~al.}{1984}]{breiman1984classification}
\begin{bbook}
\bauthor{\bsnm{Breiman}, \binits{L.}},
\bauthor{\bsnm{Friedman}, \binits{J. H.}},
\bauthor{\bsnm{Olshen}, \binits{R. A.}} and
\bauthor{\bsnm{Stone}, \binits{C. J.}}
(\byear{1984}).
\bbtitle{Classification and Regression Trees}.
\blocation{Belmont, CA}: \bpublisher{Wadsworth International Group}.
\end{bbook}
\endbibitem

\bibitem[\protect\citeauthoryear{Caruana
  et~al.}{2015}]{caruana2015intelligible}
\begin{bchapter}
\bauthor{\bsnm{Caruana}, \binits{R.}},
\bauthor{\bsnm{Lou}, \binits{Y.}},
\bauthor{\bsnm{Gehrke}, \binits{J.}},
\bauthor{\bsnm{Koch}, \binits{P.}},
\bauthor{\bsnm{Sturm}, \binits{M.}} and
\bauthor{\bsnm{Elhadad}, \binits{N.}}
(\byear{2015}).
\bctitle{Intelligible Models for HealthCare: Predicting Pneumonia Risk and
  Hospital 30-Day Readmission}.
In \bbtitle{Proceedings of the 21st ACM SIGKDD International Conference on
  Knowledge Discovery and Data Mining}
\bfpage{1721}--\blpage{1730}.
\bpublisher{ACM}.
\bdoi{10.1145/2783258.2788613}
\end{bchapter}
\endbibitem

\bibitem[\protect\citeauthoryear{Cavazzutti et~al.}{2024}]{Cavazzutti2024}
\begin{barticle}
\bauthor{\bsnm{Cavazzutti}, \binits{M.}},
\bauthor{\bsnm{Arnone}, \binits{E.}},
\bauthor{\bsnm{Ferraccioli}, \binits{F.}},
\bauthor{\bsnm{Galimberti}, \binits{C.}},
\bauthor{\bsnm{Finos}, \binits{L.}} and
\bauthor{\bsnm{Sangalli}, \binits{L. M.}}
(\byear{2024}).
\batitle{Sign-flip inference for spatial regression with differential
  regularisation}.
\bjtitle{Stat}
\bvolume{13}.
\bdoi{10.1002/sta4.711}
\end{barticle}
\endbibitem

\bibitem[\protect\citeauthoryear{Crainiceanu et~al.}{2005}]{Crainiceanu2005}
\begin{barticle}
\bauthor{\bsnm{Crainiceanu}, \binits{C.}},
\bauthor{\bsnm{Ruppert}, \binits{D.}},
\bauthor{\bsnm{Claeskens}, \binits{G.}} and
\bauthor{\bsnm{Wand}, \binits{M. P.}}
(\byear{2005}).
\batitle{Exact likelihood ratio tests for penalised splines}.
\bjtitle{Biometrika}
\bvolume{92}
\bfpage{91}--\blpage{103}.
\bdoi{10.1093/biomet/92.1.91}
\end{barticle}
\endbibitem

\bibitem[\protect\citeauthoryear{de~Boor}{1978}]{Boor1978}
\begin{bbook}
\bauthor{\bparticle{de} \bsnm{Boor}, \binits{C.}}
(\byear{1978}).
\bbtitle{A Practical Guide to Splines}.
\bpublisher{Springer New York}.
\bdoi{10.1007/978-1-4612-6333-3}
\end{bbook}
\endbibitem

\bibitem[\protect\citeauthoryear{Fan and Lin}{1998}]{fan1998test}
\begin{barticle}
\bauthor{\bsnm{Fan}, \binits{J.}} and
\bauthor{\bsnm{Lin}, \binits{S. K.}}
(\byear{1998}).
\batitle{Test of significance when data are curves}.
\bjtitle{Journal of the American Statistical Association}
\bvolume{93}
\bfpage{1007}--\blpage{1021}.
\end{barticle}
\endbibitem

\bibitem[\protect\citeauthoryear{Ferraccioli, Sangalli and
  Finos}{2023}]{Ferraccioli2023}
\begin{barticle}
\bauthor{\bsnm{Ferraccioli}, \binits{F.}},
\bauthor{\bsnm{Sangalli}, \binits{L. M.}} and
\bauthor{\bsnm{Finos}, \binits{L.}}
(\byear{2023}).
\batitle{Nonparametric tests for semiparametric regression models}.
\bjtitle{TEST}
\bvolume{32}
\bfpage{1106}--\blpage{1130}.
\bdoi{10.1007/s11749-023-00868-9}
\end{barticle}
\endbibitem

\bibitem[\protect\citeauthoryear{Ghelasi and Ziel}{2025}]{Ghelasi2025}
\begin{botherref}
\oauthor{\bsnm{Ghelasi}, \binits{P.}} and
\oauthor{\bsnm{Ziel}, \binits{F.}}
(\byear{2025}).
A data-driven merit order: Learning a fundamental electricity price model.
\bdoi{10.48550/ARXIV.2501.02963}
\end{botherref}
\endbibitem

\bibitem[\protect\citeauthoryear{Green and Silverman}{1993}]{Green1993}
\begin{bbook}
\bauthor{\bsnm{Green}, \binits{P. J.}} and
\bauthor{\bsnm{Silverman}, \binits{B. W.}}
(\byear{1993}).
\bbtitle{Nonparametric Regression and Generalized Linear Models: A roughness
  penalty approach}.
\bpublisher{Chapman and Hall/CRC}.
\bdoi{10.1201/b15710}
\end{bbook}
\endbibitem

\bibitem[\protect\citeauthoryear{Greven et~al.}{2008}]{Greven2008}
\begin{barticle}
\bauthor{\bsnm{Greven}, \binits{S.}},
\bauthor{\bsnm{Crainiceanu}, \binits{C. M.}},
\bauthor{\bsnm{Küchenhoff}, \binits{H.}} and
\bauthor{\bsnm{Peters}, \binits{A.}}
(\byear{2008}).
\batitle{Restricted Likelihood Ratio Testing for Zero Variance Components in
  Linear Mixed Models}.
\bjtitle{Journal of Computational and Graphical Statistics}
\bvolume{17}
\bfpage{870}--\blpage{891}.
\bdoi{10.1198/106186008X386599}
\end{barticle}
\endbibitem

\bibitem[\protect\citeauthoryear{Han, Mammen and Park}{2018}]{han2018errors}
\begin{barticle}
\bauthor{\bsnm{Han}, \binits{K.}},
\bauthor{\bsnm{Mammen}, \binits{E.}} and
\bauthor{\bsnm{Park}, \binits{B. U.}}
(\byear{2018}).
\batitle{Smooth Backfitting for Errors-in-Variables Additive Models}.
\bjtitle{The Annals of Statistics}
\bvolume{46}
\bfpage{2216}--\blpage{2250}.
\bdoi{10.1214/17-AOS1617}
\end{barticle}
\endbibitem

\bibitem[\protect\citeauthoryear{Hirth}{2026}]{hirth2026wind}
\begin{botherref}
\oauthor{\bsnm{Hirth}, \binits{L.}}
(\byear{2026}).
Do wind and solar curtail at negative electricity prices? Incentives and
  evidence across two decades of German renewable support schemes.
\textit{arXiv preprint arXiv:2609.10053}.
\end{botherref}
\endbibitem

\bibitem[\protect\citeauthoryear{Hong, Lee and Park}{2023}]{park2023}
\begin{barticle}
\bauthor{\bsnm{Hong}, \binits{H.}},
\bauthor{\bsnm{Lee}, \binits{Y. K.}} and
\bauthor{\bsnm{Park}, \binits{B. U.}}
(\byear{2023}).
\batitle{{Additive regression with parametric help}}.
\bjtitle{Bernoulli}
\bvolume{29}
\bfpage{3059}--\blpage{3092}.
\bdoi{10.3150/22-BEJ1575}
\end{barticle}
\endbibitem

\bibitem[\protect\citeauthoryear{Kim and Choi}{2026}]{KimChoi2026}
\begin{botherref}
\oauthor{\bsnm{Kim}, \binits{D.}} and
\oauthor{\bsnm{Choi}, \binits{C.}}
(\byear{2026}).
Simultaneous inference for additive regression.
{arXiv} preprint {arXiv:2610.41442}.
\end{botherref}
\endbibitem

\bibitem[\protect\citeauthoryear{Kolb et~al.}{2020}]{kolb2020impact}
\begin{barticle}
\bauthor{\bsnm{Kolb}, \binits{S.}},
\bauthor{\bsnm{Dillig}, \binits{M.}},
\bauthor{\bsnm{Plankenb{\"u}hler}, \binits{T.}} and
\bauthor{\bsnm{Karl}, \binits{J.}}
(\byear{2020}).
\batitle{The impact of renewables on electricity prices in Germany-An update
  for the years 2014--2018}.
\bjtitle{Renewable and Sustainable Energy Reviews}
\bvolume{134}
\bfpage{110307}.
\end{barticle}
\endbibitem

\bibitem[\protect\citeauthoryear{Lai and Wei}{1982}]{LaiWei1982}
\begin{barticle}
\bauthor{\bsnm{Lai}, \binits{T. L.}} and
\bauthor{\bsnm{Wei}, \binits{C. Z.}}
(\byear{1982}).
\batitle{Least Squares Estimates in Stochastic Regression Models with
  Applications to Identification and Control of Dynamic Systems}.
\bjtitle{The Annals of Statistics}
\bvolume{10}
\bfpage{154}--\blpage{166}.
\bdoi{10.1214/aos/1176345697}
\end{barticle}
\endbibitem

\bibitem[\protect\citeauthoryear{Liebl}{2013}]{liebl2013modeling}
\begin{botherref}
\oauthor{\bsnm{Liebl}, \binits{D.}}
(\byear{2013}).
Modeling and forecasting electricity spot prices: A functional data
  perspective.
\textit{The Annals of Applied Statistics}
1562--1592.
\end{botherref}
\endbibitem

\bibitem[\protect\citeauthoryear{Mammen, Linton and Nielsen}{1999}]{mammen1999}
\begin{barticle}
\bauthor{\bsnm{Mammen}, \binits{E.}},
\bauthor{\bsnm{Linton}, \binits{O.}} and
\bauthor{\bsnm{Nielsen}, \binits{J.}}
(\byear{1999}).
\batitle{{The existence and asymptotic properties of a backfitting projection
  algorithm under weak conditions}}.
\bjtitle{The Annals of Statistics}
\bvolume{27}
\bfpage{1443}--\blpage{1490}.
\bdoi{10.1214/aos/1017939138}
\end{barticle}
\endbibitem

\bibitem[\protect\citeauthoryear{Mammen and Park}{2006}]{mammenpark2006}
\begin{barticle}
\bauthor{\bsnm{Mammen}, \binits{E.}} and
\bauthor{\bsnm{Park}, \binits{B. U.}}
(\byear{2006}).
\batitle{{A simple smooth backfitting method for additive models}}.
\bjtitle{The Annals of Statistics}
\bvolume{34}
\bfpage{2252}--\blpage{2271}.
\bdoi{10.1214/009053606000000696}
\end{barticle}
\endbibitem

\bibitem[\protect\citeauthoryear{Masry}{1996}]{masryuniform1996}
\begin{barticle}
\bauthor{\bsnm{Masry}, \binits{E.}}
(\byear{1996}).
\batitle{{Multivariate Local Polynomial Regression For Time Series:Uniform
  Strong Consistency And Rates}}.
\bjtitle{Journal of Time Series Analysis}
\bvolume{17}
\bfpage{571}--\blpage{599}.
\bdoi{10.1111/j.1467-9892.1996.tb00294.x}.
\url{https://ideas.repec.org/a/bla/jtsera/v17y1996i6p571-599.html}
\end{barticle}
\endbibitem

\bibitem[\protect\citeauthoryear{Melas et~al.}{2015}]{melas2015optimal}
\begin{barticle}
\bauthor{\bsnm{Melas}, \binits{V. B.}},
\bauthor{\bsnm{Pepelyshev}, \binits{A.}},
\bauthor{\bsnm{Shpilev}, \binits{P.}},
\bauthor{\bsnm{Salmaso}, \binits{L.}},
\bauthor{\bsnm{Corain}, \binits{L.}} and
\bauthor{\bsnm{Arboretti}, \binits{R.}}
(\byear{2015}).
\batitle{On the optimal choice of the number of empirical Fourier coefficients
  for comparison of regression curves}.
\bjtitle{Statistical Papers}
\bvolume{56}
\bfpage{981}--\blpage{997}.
\end{barticle}
\endbibitem

\bibitem[\protect\citeauthoryear{Neufeld, Gao and
  Witten}{2022}]{NeufeldGaoWitten2022}
\begin{barticle}
\bauthor{\bsnm{Neufeld}, \binits{A. C.}},
\bauthor{\bsnm{Gao}, \binits{L. L.}} and
\bauthor{\bsnm{Witten}, \binits{D. M.}}
(\byear{2022}).
\batitle{Tree-Values: Selective Inference for Regression Trees}.
\bjtitle{Journal of Machine Learning Research}
\bvolume{23}
\bfpage{1}--\blpage{43}.
\url{https://www.jmlr.org/papers/v23/21-0722.html}
\end{barticle}
\endbibitem

\bibitem[\protect\citeauthoryear{Neumeyer and
  Dette}{2003}]{neumeyer2003nonparametric}
\begin{barticle}
\bauthor{\bsnm{Neumeyer}, \binits{N.}} and
\bauthor{\bsnm{Dette}, \binits{H.}}
(\byear{2003}).
\batitle{Nonparametric comparison of regression curves: an empirical process
  approach}.
\bjtitle{The Annals of Statistics}
\bvolume{31}
\bfpage{880}--\blpage{920}.
\end{barticle}
\endbibitem

\bibitem[\protect\citeauthoryear{Nores and Díaz}{2016}]{Nores2016}
\begin{barticle}
\bauthor{\bsnm{Nores}, \binits{M. L.}} and
\bauthor{\bsnm{Díaz}, \binits{M. P.}}
(\byear{2016}).
\batitle{Bootstrap hypothesis testing in generalized additive models for
  comparing curves of treatments in longitudinal studies}.
\bjtitle{Journal of Applied Statistics}
\bvolume{43}
\bfpage{810}--\blpage{826}.
\bdoi{10.1080/02664763.2015.1078301}
\end{barticle}
\endbibitem

\bibitem[\protect\citeauthoryear{Rinne}{2024}]{rinne2024estimating}
\begin{barticle}
\bauthor{\bsnm{Rinne}, \binits{S.}}
(\byear{2024}).
\batitle{Estimating the merit-order effect using coarsened exact matching:
  Reconciling theory with the empirical results to improve policy
  implications}.
\bjtitle{Energy Policy}
\bvolume{185}
\bfpage{113931}.
\bdoi{10.1016/j.enpol.2023.113931}
\end{barticle}
\endbibitem

\bibitem[\protect\citeauthoryear{Ruppert, Wand and Carroll}{2003}]{Ruppert2003}
\begin{bbook}
\bauthor{\bsnm{Ruppert}, \binits{D.}},
\bauthor{\bsnm{Wand}, \binits{M. P.}} and
\bauthor{\bsnm{Carroll}, \binits{R. J.}}
(\byear{2003}).
\bbtitle{Semiparametric Regression}.
\bpublisher{Cambridge University Press}.
\bdoi{10.1017/cbo9780511755453}
\end{bbook}
\endbibitem

\bibitem[\protect\citeauthoryear{Salomon et~al.}{2019}]{Salomon2019}
\begin{barticle}
\bauthor{\bsnm{Salomon}, \binits{L. J.}},
\bauthor{\bsnm{Alfirevic}, \binits{Z.}},
\bauthor{\bparticle{da} \bsnm{Silva~Costa}, \binits{F.}},
\bauthor{\bsnm{Deter}, \binits{R. L.}},
\bauthor{\bsnm{Figueras}, \binits{F.}},
\bauthor{\bsnm{Ghi}, \binits{T.}},
\bauthor{\bsnm{Glanc}, \binits{P.}},
\bauthor{\bsnm{Khalil}, \binits{A.}},
\bauthor{\bsnm{Lee}, \binits{W.}}, \betal\
(\byear{2019}).
\batitle{{ISUOG} Practice Guidelines: Ultrasound Assessment of Fetal Biometry
  and Growth}.
\bjtitle{Ultrasound in Obstetrics \& Gynecology}
\bvolume{53}
\bfpage{715}--\blpage{723}.
\bdoi{10.1002/uog.20272}
\end{barticle}
\endbibitem

\bibitem[\protect\citeauthoryear{Song and Yang}{2010}]{SongYang2010}
\begin{barticle}
\bauthor{\bsnm{Song}, \binits{Q.}} and
\bauthor{\bsnm{Yang}, \binits{L.}}
(\byear{2010}).
\batitle{Oracally efficient spline smoothing of nonlinear additive
  autoregression models with simultaneous confidence band}.
\bjtitle{Journal of Multivariate Analysis}
\bvolume{101}
\bfpage{2008}--\blpage{2025}.
\bdoi{10.1016/j.jmva.2010.04.004}
\end{barticle}
\endbibitem

\bibitem[\protect\citeauthoryear{Spinnato, Allen and
  Mendenhall}{1988}]{Spinnato1988}
\begin{barticle}
\bauthor{\bsnm{Spinnato}, \binits{J. A.}},
\bauthor{\bsnm{Allen}, \binits{R. D.}} and
\bauthor{\bsnm{Mendenhall}, \binits{H. W.}}
(\byear{1988}).
\batitle{Birth weight prediction from remote ultrasound examination.}
\bjtitle{Obstetrics and gynecology}
\bvolume{71}
\bfpage{893}--\blpage{8}.
\end{barticle}
\endbibitem

\bibitem[\protect\citeauthoryear{Stasinopoulos
  et~al.}{2024}]{Stasinopoulos2024}
\begin{bbook}
\bauthor{\bsnm{Stasinopoulos}, \binits{M. D.}},
\bauthor{\bsnm{Kneib}, \binits{T.}},
\bauthor{\bsnm{Klein}, \binits{N.}},
\bauthor{\bsnm{Mayr}, \binits{A.}} and
\bauthor{\bsnm{Heller}, \binits{G. Z.}}
(\byear{2024}).
\bbtitle{Generalized Additive Models for Location, Scale and Shape: A
  Distributional Regression Approach, with Applications}.
\bpublisher{Cambridge University Press}.
\bdoi{10.1017/9781009410076}
\end{bbook}
\endbibitem

\bibitem[\protect\citeauthoryear{Stirnemann et~al.}{2017}]{Stirnemann2017}
\begin{barticle}
\bauthor{\bsnm{Stirnemann}, \binits{J.}},
\bauthor{\bsnm{Villar}, \binits{J.}},
\bauthor{\bsnm{Salomon}, \binits{L. J.}},
\bauthor{\bsnm{Ohuma}, \binits{E.}},
\bauthor{\bsnm{Ruyan}, \binits{P.}},
\bauthor{\bsnm{Altman}, \binits{D. G.}}
\betal{et~al.}
(\byear{2017}).
\batitle{International estimated fetal weight standards of the
  {INTERGROWTH-21st} Project}.
\bjtitle{Ultrasound in Obstetrics \& Gynecology}
\bvolume{49}
\bfpage{478}--\blpage{486}.
\bdoi{10.1002/uog.17347}
\end{barticle}
\endbibitem

\bibitem[\protect\citeauthoryear{Stock}{1987}]{stock1987}
\begin{barticle}
\bauthor{\bsnm{Stock}, \binits{J. H.}}
(\byear{1987}).
\batitle{Asymptotic Properties of Least Squares Estimators of Cointegrating
  Vectors}.
\bjtitle{Econometrica}
\bvolume{55}
\bfpage{1035}--\blpage{1056}.
\bdoi{10.2307/1911260}
\end{barticle}
\endbibitem

\bibitem[\protect\citeauthoryear{Trebbien
  et~al.}{2023}]{trebbien2023understanding}
\begin{barticle}
\bauthor{\bsnm{Trebbien}, \binits{J.}},
\bauthor{\bsnm{Rydin~Gorj{\~a}o}, \binits{L.}},
\bauthor{\bsnm{Praktiknjo}, \binits{A.}},
\bauthor{\bsnm{Sch{\"a}fer}, \binits{B.}} and
\bauthor{\bsnm{Witthaut}, \binits{D.}}
(\byear{2023}).
\batitle{Understanding electricity prices beyond the merit order principle
  using explainable {AI}}.
\bjtitle{Energy and AI}
\bvolume{13}
\bfpage{100250}.
\bdoi{10.1016/j.egyai.2023.100250}
\end{barticle}
\endbibitem

\bibitem[\protect\citeauthoryear{Uniejewski and
  Ziel}{2026}]{uniejewski2026role}
\begin{barticle}
\bauthor{\bsnm{Uniejewski}, \binits{B.}} and
\bauthor{\bsnm{Ziel}, \binits{F.}}
(\byear{2026}).
\batitle{The role of probabilistic load and renewable prediction in enhancing
  day-ahead electricity price forecasts}.
\bjtitle{Renewable Energy}
\bvolume{269}
\bfpage{125844}.
\bdoi{10.1016/j.renene.2026.125844}
\end{barticle}
\endbibitem

\bibitem[\protect\citeauthoryear{Vogt}{2012}]{Vogt2012}
\begin{barticle}
\bauthor{\bsnm{Vogt}, \binits{M.}}
(\byear{2012}).
\batitle{{Nonparametric regression for locally stationary time series}}.
\bjtitle{The Annals of Statistics}
\bvolume{40}
\bfpage{2601}--\blpage{2633}.
\bdoi{10.1214/12-AOS1043}
\end{barticle}
\endbibitem

\bibitem[\protect\citeauthoryear{Wahba}{1990}]{Wahba1990}
\begin{bbook}
\bauthor{\bsnm{Wahba}, \binits{G.}}
(\byear{1990}).
\bbtitle{Spline Models for Observational Data}.
\bpublisher{Society for Industrial and Applied Mathematics}.
\bdoi{10.1137/1.9781611970128}
\end{bbook}
\endbibitem

\bibitem[\protect\citeauthoryear{Wand and Ormerod}{2008}]{Wand2008}
\begin{barticle}
\bauthor{\bsnm{Wand}, \binits{M. P.}} and
\bauthor{\bsnm{Ormerod}, \binits{J. T.}}
(\byear{2008}).
\batitle{ON SEMIPARAMETRIC REGRESSION WITH O’SULLIVAN PENALIZED SPLINES}.
\bjtitle{Australian \& New Zealand Journal of Statistics}
\bvolume{50}
\bfpage{179}--\blpage{198}.
\bdoi{10.1111/j.1467-842x.2008.00507.x}
\end{barticle}
\endbibitem

\bibitem[\protect\citeauthoryear{Wood}{2013}]{Wood2013}
\begin{barticle}
\bauthor{\bsnm{Wood}, \binits{S. N.}}
(\byear{2013}).
\batitle{On p-values for smooth components of an extended generalized additive
  model}.
\bjtitle{Biometrika}
\bvolume{100}
\bfpage{221}--\blpage{228}.
\bdoi{10.1093/biomet/ass048}
\end{barticle}
\endbibitem

\bibitem[\protect\citeauthoryear{Wood}{2017}]{wood2017generalized}
\begin{bbook}
\bauthor{\bsnm{Wood}, \binits{S. N.}}
(\byear{2017}).
\bbtitle{Generalized additive models: an introduction with R}.
\bpublisher{chapman and hall/CRC}.
\end{bbook}
\endbibitem

\bibitem[\protect\citeauthoryear{Yang, Yao and Zhao}{2024}]{yang2024online}
\begin{barticle}
\bauthor{\bsnm{Yang}, \binits{Y.}},
\bauthor{\bsnm{Yao}, \binits{F.}} and
\bauthor{\bsnm{Zhao}, \binits{P.}}
(\byear{2024}).
\batitle{Online Smooth Backfitting for Generalized Additive Models}.
\bjtitle{Journal of the American Statistical Association}
\bvolume{119}
\bfpage{1215}--\blpage{1228}.
\bdoi{10.1080/01621459.2023.2182213}
\end{barticle}
\endbibitem

\bibitem[\protect\citeauthoryear{Zhang, Lin and Sowers}{2000}]{Zhang2000}
\begin{barticle}
\bauthor{\bsnm{Zhang}, \binits{D.}},
\bauthor{\bsnm{Lin}, \binits{X.}} and
\bauthor{\bsnm{Sowers}, \binits{M.}}
(\byear{2000}).
\batitle{Semiparametric Regression for Periodic Longitudinal Hormone Data from
  Multiple Menstrual Cycles}.
\bjtitle{Biometrics}
\bvolume{56}
\bfpage{31}--\blpage{39}.
\url{http://www.jstor.org/stable/2677100}
\end{barticle}
\endbibitem

\end{thebibliography}


\begin{thebibliography}{8}

\bibitem[\protect\citeauthoryear{Boucheron, Lugosi and
  Massart}{2013}]{boucheron2013concentration}
\begin{bbook}
\bauthor{\bsnm{Boucheron}, \binits{S.}},
\bauthor{\bsnm{Lugosi}, \binits{G.}} and
\bauthor{\bsnm{Massart}, \binits{P.}}
(\byear{2013}).
\bbtitle{Concentration Inequalities: A Nonasymptotic Theory of Independence}.
\blocation{Oxford}: \bpublisher{Oxford University Press}.
\end{bbook}
\endbibitem

\bibitem[\protect\citeauthoryear{Chernozhukov, Chetverikov and
  Kato}{2018}]{chernozhukov2018}
\begin{barticle}
\bauthor{\bsnm{Chernozhukov}, \binits{V.}},
\bauthor{\bsnm{Chetverikov}, \binits{D.}} and
\bauthor{\bsnm{Kato}, \binits{K.}}
(\byear{2018}).
\batitle{Inference on Causal and Structural Parameters using Many Moment
  Inequalities}.
\bjtitle{The Review of Economic Studies}
\bvolume{86}
\bfpage{1867}--\blpage{1900}.
\bdoi{10.1093/restud/rdy065}
\end{barticle}
\endbibitem

\bibitem[\protect\citeauthoryear{Dette and Wu}{2026}]{Dette2021ConfidenceSF}
\begin{barticle}
\bauthor{\bsnm{Dette}, \binits{H.}} and
\bauthor{\bsnm{Wu}, \binits{W.}}
(\byear{2026}).
\batitle{Confidence Surfaces for the Mean of Locally Stationary Functional Time
  Series}.
\bjtitle{Statistica Sinica}
\bvolume{36}
\bfpage{1}--\blpage{22}.
\bdoi{10.5705/ss.202023.0150}
\end{barticle}
\endbibitem

\bibitem[\protect\citeauthoryear{Hong, Lee and Park}{2023}]{park2023}
\begin{barticle}
\bauthor{\bsnm{Hong}, \binits{H.}},
\bauthor{\bsnm{Lee}, \binits{Y. K.}} and
\bauthor{\bsnm{Park}, \binits{B. U.}}
(\byear{2023}).
\batitle{{Additive regression with parametric help}}.
\bjtitle{Bernoulli}
\bvolume{29}
\bfpage{3059}--\blpage{3092}.
\bdoi{10.3150/22-BEJ1575}
\end{barticle}
\endbibitem

\bibitem[\protect\citeauthoryear{Mammen, Linton and Nielsen}{1999}]{mammen1999}
\begin{barticle}
\bauthor{\bsnm{Mammen}, \binits{E.}},
\bauthor{\bsnm{Linton}, \binits{O.}} and
\bauthor{\bsnm{Nielsen}, \binits{J.}}
(\byear{1999}).
\batitle{{The existence and asymptotic properties of a backfitting projection
  algorithm under weak conditions}}.
\bjtitle{The Annals of Statistics}
\bvolume{27}
\bfpage{1443}--\blpage{1490}.
\bdoi{10.1214/aos/1017939138}
\end{barticle}
\endbibitem

\bibitem[\protect\citeauthoryear{Masry}{1996a}]{masryuniform1996}
\begin{barticle}
\bauthor{\bsnm{Masry}, \binits{E.}}
(\byear{1996}a).
\batitle{{Multivariate Local Polynomial Regression For Time Series:Uniform
  Strong Consistency And Rates}}.
\bjtitle{Journal of Time Series Analysis}
\bvolume{17}
\bfpage{571}--\blpage{599}.
\bdoi{10.1111/j.1467-9892.1996.tb00294.x}.
\url{https://ideas.repec.org/a/bla/jtsera/v17y1996i6p571-599.html}
\end{barticle}
\endbibitem

\bibitem[\protect\citeauthoryear{Masry}{1996b}]{MASRY199681}
\begin{barticle}
\bauthor{\bsnm{Masry}, \binits{E.}}
(\byear{1996}b).
\batitle{Multivariate regression estimation local polynomial fitting for time
  series}.
\bjtitle{Stochastic Processes and their Applications}
\bvolume{65}
\bfpage{81}--\blpage{101}.
\bdoi{https://doi.org/10.1016/S0304-4149(96)00095-6}.
\url{https://www.sciencedirect.com/science/article/pii/S0304414996000956}
\end{barticle}
\endbibitem

\bibitem[\protect\citeauthoryear{Rio}{1993}]{Rio1993}
\begin{barticle}
\bauthor{\bsnm{Rio}, \binits{E.}}
(\byear{1993}).
\batitle{Covariance inequalities for strongly mixing processes}.
\bjtitle{Annales de l'I.H.P. Probabilités et statistiques}
\bvolume{29}
\bfpage{587}--\blpage{597}.
\url{http://eudml.org/doc/77471}
\end{barticle}
\endbibitem

\end{thebibliography}
\end{document}